\documentclass[final,nopreprintline,sort,5p,times,twocolumn]{elsarticle}

\usepackage{amssymb}
\usepackage{amsmath}
\usepackage{multirow}
\usepackage{subcaption}

\usepackage{booktabs}
\usepackage{xcolor}

\usepackage[most]{tcolorbox}
\usepackage{fvextra}
\usepackage{fontawesome}
\usepackage{adjustbox}
\usepackage{xurl}
\usepackage[hidelinks]{hyperref}
\tcbset{
  logbox/.style={
    colback=white,
    colframe=black!70,
    boxrule=0.5pt,
    arc=2pt,
    outer arc=2pt,
    top=2pt,
    bottom=2pt,
    left=4pt,
    right=4pt,
    width=\linewidth,
    before skip=2pt,
    after skip=2pt
  }
}

\newcounter{issueexample}

\newcommand{\issuecaption}[3][]{
  \refstepcounter{issueexample}
  {\centering\footnotesize
  Issue Example~\theissueexample: \texttt{#2} --- Issue \##3\par}
  \vspace{6pt}
  \if\relax\detokenize{#1}\relax\else\label{#1}\fi
}

\newcommand{\revchanges}[1]{#1}

\begin{document}

\begin{frontmatter}

\title{Few-Shot Design Matters: Understanding the Impact on LLM Performance and Cost -- A Case Study on GitHub Issue Classification}

\makeatletter
\renewcommand\theaffn{\arabic{affn}}
\makeatother

\author[1]{Syrine Khelifi}
\ead{syrine.khelifi.1@ens.etsmtl.ca}
\author[1]{Ali Ouni}
\ead{ali.Ouni@etsmtl.ca}
\affiliation[1]{organization={ÉTS Montreal, University of Quebec, Canada}}
\author[2]{Ahmed E. Hassan}
\ead{ahmed@cs.queensu.ca}
\affiliation[2]{organization={SAIL, School of Computing, Queen’s University, Canada}}

\begin{abstract}

Large Language Models (LLMs) have recently gained traction in supporting a wide range of Software Engineering (SE) tasks. Among the different prompting strategies, few-shot prompting has emerged as an effective alternative to fine-tuning by leveraging in-context examples to guide model behavior. However, the effectiveness of few-shot prompting depends not only on the selected examples, but also on the number of examples included and their ordering within the prompt. %
Small variations along these dimensions can substantially affect both prediction quality and inference cost, making prompt design a critical challenge for reliable and cost-effective LLM deployment. %
In this paper, we present an empirical study investigating the impact of few-shot prompt design on GitHub issue classification, a critical SE task that supports issue triaging, feature prioritization, and coordination in open-source software (OSS) development. We systematically analyze the influence of (1) the number of few-shot examples, (2) the selection of examples, and (3) their ordering within prompts. To do so, we evaluate multiple prompt configurations across five OSS repositories using four open-source LLMs: Gemma, Llama, Mistral, and Qwen. For each configuration, we measure both classification performance and prompt token usage to assess the trade-off between effectiveness and inference cost.
Our results reveal that few-shot prompting is highly sensitive to example selection and ordering, as small variations in selection and arrangement can lead to substantial differences in model performance and inference cost. We further observe diminishing returns beyond 8 to 12 examples, after which additional examples provide limited performance improvement. Across repositories, different selections of few-shot examples lead to 57\% of performance variation, and orderings of the same examples led to performance variations of up to 99\% and cost differences of up to 62\%.
Our findings highlight the importance of systematic, reproducible, and cost-aware few-shot prompt construction, and show that prompt design decisions can significantly influence the reliability and efficiency of LLM-based SE applications.

\end{abstract}


\end{frontmatter}

\section{Introduction}
Large Language Models (LLMs) have rapidly become integral to Software Engineering (SE), enabling automation across a broad range of tasks such as code generation \cite{chen2021evaluating} %
, code summarization \cite{arakelyan2023exploring}, and test case generation \cite{schafer2023empirical}. In many of these tasks, LLMs are used in a few-shot learning setting, where the model is guided by a small set of labeled examples provided in the prompt \cite{ahmed2022few}. %
This technique allows the model to generalize without fine-tuning, making it appealing in domains like SE where labeled data is often limited or domain-specific \cite{binkhonain2025prompts}. %

However, a recent study \cite{rafi2024impact} shows that the performance of LLMs in few-shot scenarios is highly sensitive to prompt design. Small changes, such as the choice of few-shot examples, their order \cite{lu2021fantastically, zhao2021calibrate}, the number of few-shot examples to include \cite{liu2021makes}, instructions phrasing, as well as prompt formatting \cite{sclar2023quantifying}, can lead to significant differences in model output. The growing reliance on LLMs in SE tools means that inefficient or poorly constructed prompts can degrade tool performance and \revchanges{reliability~\cite{tian2025taxonomy}}. %

Beyond task performance, prompt efficiency is also critical. Prompts that use more tokens \revchanges{yield higher monetary costs since commercial APIs usually charge based on token usage}, %
but also incur higher latency \cite{cao2025efpc, fei2025efficient},
especially in local deployments. Therefore, effective prompt engineering must balance both performance and inference cost, particularly when operating under tight latency and resource constraints.
One important SE task where prompt sensitivity has practical implications is GitHub issue labeling. Issue labeling involves automatically assigning predefined labels to issues in a GitHub repository.  Issue labeling plays a crucial role in supporting tasks such as bug triaging and feature prioritization particularly in large and evolving OSS projects. \cite{cabot2015exploring}, found that the percentage of solved issues tends to increase with the number of labels used in the project with 44\% of labeled issues solved compared to 23\% of unlabeled issues. Despite its importance, it is often performed manually, making it time-consuming, error-prone, and difficult to maintain consistently at scale. Prior studies \cite{kim2021empirical, wang2022personalizing, wang2021well}, show that GitHub issues fall into three groups: unlabeled (54\%), single-labeled (29\%), and multi-labeled (26\%). This indicates that almost half of all issues remain unlabeled, which motivates the need for more reliable and automated issue labeling approaches. \revchanges{In this study, GitHub issue labeling is considered as a single-label classification task, where each issue is assigned one of three predefined labels: Bug, Feature, or Question.}

Recent studies has explored automating this process using LLMs \cite{colavito2024leveraging, aracena2024applying}, which show promise in understanding natural language issue descriptions and predicting appropriate labels. However, the effectiveness of LLMs in this context can vary significantly depending on how prompts are constructed, particularly in few-shot settings. This remains a challenge for adopting LLMs in SE workflows. Although existing frameworks and tools such as DSPy \cite{khattab2024dspy}, %
represent a major step toward automated and self-improving prompt optimization, it does not yet address the actual challenges of how practitioners should select, order or choose the right number of few-shot examples to include in the prompts. These decisions so far remain manual and practitioners still do this in an ad-hoc manner. DSPy also does not take into account the inference cost of its optimized prompts and focuses only on achieving an optimal performance. %
\revchanges{Although prior work has mainly established that prompt design factors influence LLM performance and inference cost, empirical evidence quantifying the magnitude of this effect and their associated performance-cost trade-offs, remain lacking in the context of GitHub issue classification. In contrast, we provide a systematic, cost-aware empirical characterization of these factors and we quantify the magnitude, variability, and inference cost trade-offs of few-shot example selection, number, and ordering.}

In this paper, we conduct an empirical study to investigate the impact of few-shot selection on LLM outputs, using GitHub issue classification as a case study. We systematically examine this problem from multiple complementary perspectives by varying the number of few-shot examples, randomly sampling different selections, and evaluating multiple orderings.
We evaluate five open-source repositories: Facebook React, Bitcoin, OpenCV, TensorFlow and Microsoft VS Code. These repositories have been used in prior LLM-based issue classification studies \cite{colavito2024leveraging, aracena2024applying, colavito2025bench}. This study was conducted on a total of 8,525 issues labeled as question, bug and feature. %
For each repository, we (1) vary the number of few-shot examples from 1 to 32, (2) we randomly sample few-shot examples 20 times, and (3) we randomly re-order the few-shot examples within the prompt through multiple shuffles. We measure both Macro-F1 and token usage to assess how each factor influences the performance and inference cost of LLM-based issue classification.

\revchanges{Our contributions are as follows:}
\revchanges{
\begin{itemize}
    \item We quantify how varying the number of few-shot examples impacts classification performance and inference cost across different repositories and LLMs. Our results show that across the 20 repository-model pairs, the relative difference between the highest and lowest Macro-F1 across few-shot counts ranged from 3.7\% to 57.6\%. Although additional examples can improve classification performance, these gains tend to diminish beyond approximately 8-12 examples, while inference costs continue to increase.
    \item We investigate the impact of few-shot example selection by analyzing the performance differences across few-shot example sets and compare random selection with heuristic-based selection strategies. We further examine their performance-cost trade-offs, showing that different prompt configurations achieving the same performance can differ in token usage by up to 62\%, which highlights opportunities for cost savings without losing in performance.
    \item We quantify the sensitivity of classification performance to few-shot example ordering by analyzing different permutations of the same set of few-shot examples. Our results show that performance differences when changing the order of examples can reach up to 99\%, even when the examples and their numbers are kept fixed.
\end{itemize}
}
These findings highlight that prompt design factors can lead to large variations in performance and inference cost. Understanding these factors is critical for practitioners applying LLMs to software engineering tasks and for researchers seeking to improve the performance and reduce the inference costs of LLMs for software engineering workflows and tasks.

\revchanges{This study provides a systematic cost-aware characterization of how three prompt design dimensions (number, selection, and ordering) impact performance and cost in realistic GitHub issue classification settings across multiple projects and models.}

\textbf{Open Science.} We provide our comprehensive replication package including, datasets, scripts, prompts and results for future replications and extensions \cite{replication_package}. %

\textbf{Paper Organization.} The rest of this paper is structured as follows. In Section \ref{sec:empirical-study}, we describe our empirical study. In Section \ref{sec:results}, we report our results and analysis. In Section \ref{sec:discussion}, we provide implications for practitioners based on our findings. In Section \ref{sec:threats-to-validity}, we discuss threats to validity, and in Section \ref{sec:related-works}, we present related works. Finally, we conclude the paper and discuss future works in Section \ref{sec:conclusion}.

\section{Empirical Study Design}
\label{sec:empirical-study}

The performance of a solution that uses LLMs is highly sensitive to how the input prompts are structured \cite{sclar2023quantifying, he2024does, rafi2024impact}.%
 In this study, we investigate the sensitivity of LLMs to few-shot example selection, number, and ordering in the prompt. We conduct an empirical study to quantify how these factors influence model performance and inference cost.

\revchanges{Specifically, we address three main research questions:}

\revchanges{\textbf{RQ1: What is the impact of the number of few-shots on LLMs performance and cost?} Few-shot prompting remains a complex task when applying LLMs to software engineering tasks such as issue classification. The number of few-shot examples to include in the prompt can significantly impact the LLMs' performance as well as the inference cost \cite{yao2024more}. Prior studies explored how few-shot number, affects the LLMs' output. However, it is still unclear how significant this impact is within a fixed task, and how much this impact varies across different projects in GitHub issues classification. In this RQ, we investigate the impact of the number of few-shot examples on LLMs performance and inference cost for GitHub issues classification.}

\revchanges{\textbf{RQ2: What is the impact of few-shot instances selection on LLMs performance and cost?} Designing effective few-shot prompts requires careful selection of the examples included in the prompt. Prior studies from natural language processing (NLP) \cite{xu2024does} have shown that the choice of few-shot examples can significantly influence LLM performance. In particular, including irrelevant or redundant examples may degrade performance while increasing inference cost.  Understanding this trade-off is essential for effectively deploying LLMs in practical settings. In this RQ, we investigate how few-shot example selection affects classification performance and inference cost in the context of GitHub issue classification.}

\revchanges{\textbf{RQ3: What is the impact of few-shot instances ordering on LLMs performance?} Prior studies have shown that the ordering of few-shot examples in a prompt can significantly affect LLM performance \cite{lu2021fantastically, zhao2021calibrate}, with changes in order alone leading to performance variations ranging from near-random predictions to state-of-the-art results. This phenomenon, often referred to as \emph{order bias}, reflects the tendency of LLMs to assign different importance to examples depending on their position in the prompt (e.g., primacy or recency effects) \cite{wang2023primacy}.
Despite these findings, the extent of order sensitivity remains under-explored in software engineering tasks. In this RQ, we quantify how variations in the ordering of a fixed set of few-shot examples affect classification performance across multiple repositories, and analyze the factors that may contribute to this sensitivity.}

\begin{figure}[htbp]
\centerline{\includegraphics[width=1.0\columnwidth]{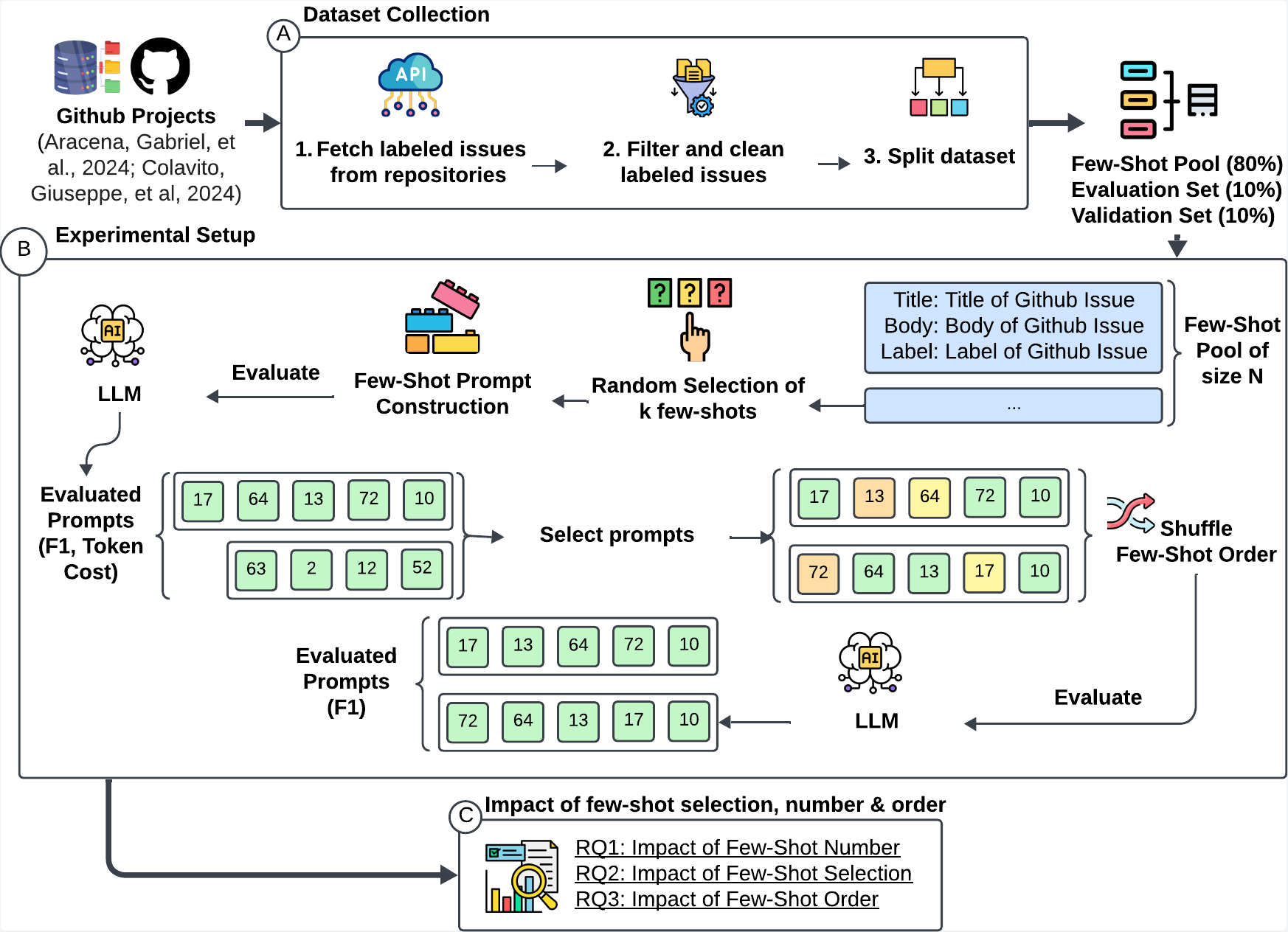}}
\caption{Empirical Study Overview}
\label{fig:pre-study}
\end{figure}

To answer our research questions, we follow a three-step process, as illustrated in Figure \ref{fig:pre-study}. This process includes: \textit{(i)} dataset collection, \textit{(ii)} experimental setup, and \textit{(iii)} analysis of impact of few-shot selection and order.

We evaluate task performance by measuring the Macro-F1 of the LLMs for Github issues classification. We consider a classification correct only when it exactly matches the ground truth label. The inference cost of the prompt is computed for the token count of the prompt (i.e., prompt instructions and selected few-shot examples).

\subsection{Dataset Collection}
\label{sec:dataset}

To conduct our empirical study, we use a benchmark of GitHub issues collected from five Open Source Software (OSS) projects: Facebook React\footnote{\url{https://github.com/facebook/react}}
, Bitcoin\footnote{\url{https://github.com/bitcoin/bitcoin}}
, OpenCV\footnote{\url{https://github.com/opencv/opencv}}
, TensorFlow\footnote{\url{https://github.com/tensorflow/tensorflow}}
, and Microsoft VS Code\footnote{\url{https://github.com/microsoft/vscode}}. \revchanges{These projects are included in the NLBSE'24 issue report classification dataset\footnote{\url{https://github.com/nlbse2024/issue-report-classification}}, which has been used in a recent study~\cite{colavito2025bench}. Other studies on LLM-based issue classification relied on the earlier NLBSE'23 dataset~\cite{colavito2024leveraging}, while another study used both the NLBSE'23 and the NLBSE'24 \cite{aracena2024applying}.}

While prior work relies on an existing dataset derived from these repositories\footnote{\url{https://github.com/nlbse2024/issue-report-classification}}
, we found that it does not accurately reflect real-world GitHub issue distributions. Specifically, the dataset contains exactly 1,500 training issues and 1,500 test issues, with a perfectly balanced distribution across Bug, Feature, and Question labels, as shown in Table \ref{tab:nlbse24_distribution}. In practice, however, issue distributions are highly skewed and vary significantly across projects.
Since our goal is to analyze the impact of few-shot example number, selection, and ordering under realistic software engineering conditions, using a balanced dataset would obscure the variability we aim to quantify. To address this limitation, we re-collected issues directly from the original GitHub repositories, preserving their natural label distributions.

\begin{table}[ht]
  \fontsize{8}{9}\selectfont
  \tabcolsep=0.05cm
\centering
\caption{Distribution of labels for the NLBSE’24 Dataset.}
\label{tab:nlbse24_distribution}
\renewcommand{\arraystretch}{1.2}
\setlength{\tabcolsep}{2pt}
\begin{adjustbox}{max width=\linewidth}
\begin{tabular}{lllll}
\hline
\textbf{Dataset} & \textbf{Label} & \textbf{Full Set} & \textbf{Train Set} & \textbf{Test Set} \\ \hline
NLBSE’24 & Bug & 1000 (33\%) & 500 (33\%) & 500 (33\%) \\
 & Feature & 1000 (33\%) & 500 (33\%) & 500 (33\%) \\
 & Question & 1000 (33\%) & 500 (33\%) & 500 (33\%) \\
 & \textbf{Total} & 3000 & 1500 & 1500 \\ \hline
\end{tabular}
\end{adjustbox}
\end{table}

To prepare the dataset for our experiments, we apply the following steps:

\subsubsection*{Step 1: Fetch labeled issues from repositories}
First, we fetch all available GitHub issues from the \revchanges{five selected projects: Facebook React, Bitcoin, OpenCV, TensorFlow, and Microsoft VS Code}, using the GitHub API. Each fetched issue contains the following information: issue ID, issue URL, title, body, labels, and creation date of the issue. We obtained a total number of 265,692 issues. %

\subsubsection*{Step 2: Filter and clean labeled issues} After the fetching step, we apply the following filters:
\begin{itemize}
\item \textit{Remove unlabeled issues:} we remove unlabeled issues, as they do not provide the needed ground-truth for evaluation. This filter removes 43,442 issues, \revchanges{leaving 222,250 issues}.
\item \textit{Remove multi-labeled issues and extract generic single-labeled issues:} we remove issues with more than one label, to avoid noisy data as multi-labeled issues frequently combine different labeling dimensions (issue type, priority, etc.) or multiple-purpose issues. Following prior works \cite{colavito2024leveraging, aracena2024applying}, we also remove single-labeled issues whose labels do not correspond to the generic labels Bug, Feature or Question. We focus our study on these labels are they are the most commonly used labels in GitHub projects \cite{kim2021empirical, cabot2015exploring}. \revchanges{This step removes 139,406 multi-labeled issues and 72,671 single-labeled issues whose labels do not correspond to Bug, Feature or Question.} We obtained 10,173 issues.
\item \textit{Remove unplanned or low quality issues:} We remove issues that were unplanned, meaning that they were opened and quickly closed instantly, as well as low quality issues where the issues' title or body do not contain enough content or are completely empty. \revchanges{Cleaning and removing low quality issues removes 325 issues, leaving 9,848 issues, followed by removing 1,214 unplanned issues leaving 8,634 issues. Finally, we manually inspect the remaining issues and remove 109 additional low-quality issues that do not provide meaningful information for issue classification.} We obtained a final set of 8,525 issues.
\end{itemize}

\subsubsection*{Step 3: Split dataset}
To construct few-shot prompts, we require a labeled pool of GitHub issues from which few-shot examples are selected, as well as a separate set of issues for evaluation. For each project, we partition the data into three disjoint sets: 80\% of the issues form the few-shot pool (training set), 10\% are used for evaluation (test set), and the remaining 10\% are reserved as a held-out set. Additionally, to preserve the original label distribution of each project, we apply stratified sampling.

Table \ref{tab:issue_stats} provides an overview of the collected dataset, including the labels percentage distributions, the total number of issues in each repository, as well as the number of issues in each of the train set and test set.

\begin{table}[ht]
  \fontsize{8}{9}\selectfont
  \tabcolsep=0.05cm
\centering
\caption{Repository Issue Statistics}
\label{tab:issue_stats}
\renewcommand{\arraystretch}{1.2}
\setlength{\tabcolsep}{2pt}
\begin{adjustbox}{max width=\linewidth}
\begin{tabular}{lllll}
\hline
\textbf{Repository} & \textbf{Label} & \textbf{Full Set} & \textbf{Train Set} & \textbf{Test Set} \\ \hline
React & Bug & 179 (36.83\%) & 143 (36.86\%) & 18 (36.73\%) \\
 & Feature & 86 (17.7\%) & 69 (17.78\%) & 8 (16.33\%) \\
 & Question & 221 (45.47\%) & 176 (45.36\%) & 23 (46.94\%) \\
&\textbf{Total Issues} & 486 & 388 & 49 \\ \hline
Bitcoin & Bug & 609 (58.06\%) & 487 (58.05\%) & 61 (58.1\%) \\
 & Feature & 282 (26.88\%) & 226 (26.94\%) & 28 (26.67\%) \\
 & Question & 158 (15.06\%) & 126 (15.02\%) & 16 (15.24\%) \\
&\textbf{Total Issues} & 1,049 & 839 & 105 \\ \hline
OpenCV & Bug & 170 (13.03\%) & 136 (13.03\%) & 17 (13.08\%) \\
 & Feature & 102 (7.82\%) & 82 (7.85\%) & 10 (7.69\%) \\
 & Question & 1,033 (79.16\%) & 826 (79.12\%) & 103 (79.23\%) \\
&\textbf{Total Issues} & 1,305 & 1,044 & 130 \\ \hline
TensorFlow & Bug & 600 (40.0\%) & 480 (40.0\%) & 60 (40.0\%) \\
 & Feature & 335 (22.33\%) & 268 (22.33\%) & 33 (22.0\%) \\
 & Question & 565 (37.67\%) & 452 (37.67\%) & 57 (38.0\%) \\
 &\textbf{Total Issues} & 1,500 & 1,200 & 150 \\ \hline
 VS Code & Bug & 270 (6.45\%) & 216 (6.45\%) & 27 (6.46\%) \\
 & Feature & 904 (21.6\%) & 723 (21.6\%) & 90 (21.53\%) \\
 & Question & 3,011 (71.95\%) & 2,409 (71.95\%) & 301 (72.01\%) \\
&\textbf{Total Issues} & 4,185 & 3,348 & 418 \\ \hline
\textbf{Total} &  & 8,525 & 6,819 & 852 \\ \hline
\end{tabular}
\end{adjustbox}
\end{table}

\subsection{Experimental Setup}
In this section, we describe the design and structure of the prompts used in our study, followed by the problem formulation.

\subsubsection{Prompt Design}
Our prompt is constructed following the standard chat-style message format used by most instruction-based LLMs. This structure of input prompt is composed of three parts:
\begin{enumerate}
    \item \textbf{The System Prompt:} contains the detailed instructions provided to the LLM.
    \item \textbf{Few-shot Examples:} a sequence of user-assistant message pairs that illustrate how the model should perform the classification task. Each example consists of a user message containing the title and body of a GitHub issue and an assistant message containing the corresponding label.
    \item \textbf{The User Prompt:} contains the actual GitHub Issue (title and body) that needs to be labeled.
\end{enumerate}

\revchanges{The system prompt was manually constructed to provide clear instructions to the models, following general guidelines in prompt engineering~\cite{white2023prompt}. We designed these instructions to specify: (1) the classification task to be performed, (2) the input information to be used (issue title and body), (3) the set of target labels to use: Bug, Feature and Question, and (4) the expected output format with constraints. The model is specifically instructed to only return the predicted label, with no additional formatting or text.}

\revchanges{The instructions provided to the models are as follows:}

\revchanges{\textit{Your job is to analyze and assign the most fitting labels to GitHub issues. Identify and assign the most accurate label for the issue using its title and body. Select the label exclusively from the options given in this list: "question", "feature", "bug". Ensure that the label is an exact match to one from the list. Output the label as a single string format with no additional characters, text, or formatting.}}

In our study, the few-shot examples that are attached to the system prompt are the design element that we vary. These examples affect not only the LLM's performance but also the token count of a prompt and therefore its inference cost. Since the user prompt changes per example and the output format is fixed, our analysis focuses on how different selections, numbers and orderings of few-shot examples in the system prompt influence both performance and inference cost.%

\revchanges{The same system prompt instructions were kept fixed across all models and repositories.}

\subsubsection{Problem formulation}
We consider a pool of $N$ few-shot examples denoted as $\mathcal{D}_{\text{train}}$ and defined as follows:
\begin{equation}
\mathcal{D}_{\text{train}} = \{(x_i, y_i)\}_{i=1}^N
\label{eq:training-pool}
\end{equation}

\noindent where \( x_i \) is an input GitHub issue instance, and \( y_i \) is its corresponding label (i.e., ground truth) for that instance.

We define a test set of $M$ test instances denoted as $\mathcal{D}_{\text{test}}$ and defined as follows:

\begin{equation}
\mathcal{D}_{\text{test}} = \left\{ x_j \right\}_{j=1}^M
\label{eq:testset}
\end{equation}

\noindent where \( x_j \) is an input GitHub issue instance.

We denote a prompt configuration as $c$ of size \( k \) and define it as a vector of distinct ordered few-shot indices:
\begin{equation}
\begin{array}{l}
\boldsymbol{c} = [i_1, i_2, \dots, i_k], \\
\text{where } i_j \in \{1, \dots, N\}
\text{ for } j = \{1, \dots, k\}, \\
\text{and } i_j \neq i_{j'} \quad \forall j \neq j', \; j, j' \in \{1, \dots, k\}.
\end{array}
\label{eq:prompt-config}
\end{equation}

The corresponding few-shot subset is
\begin{equation}
S_{\boldsymbol{c}} = \{(x_{i_1}, y_{i_1}), \dots, (x_{i_k}, y_{i_k})\}
\label{eq:few-shot-subset}
\end{equation}
and the prompt \( \mathcal{P}_{\boldsymbol{c}} \) is constructed by concatenating the \( k \) examples in the order specified by \( \boldsymbol{c} \).

We conduct this study using Gemma-3-12b-it\footnote{\url{https://huggingface.co/google/gemma-3-12b-it}}, Mistral-7B-Instruct-v0.3\footnote{\url{https://huggingface.co/mistralai/Mistral-7B-Instruct-v0.3}}, Qwen2.5-7B-Instruct\footnote{\url{https://huggingface.co/Qwen/Qwen2.5-7B-Instruct}} and Llama-3.1-8B-Instruct\footnote{\url{https://huggingface.co/meta-llama/Llama-3.1-8B-Instruct}} deployed locally \revchanges{on a SLURM cluster through vLLM\footnote{\url{https://vllm.ai/}}. We use tensor parallelism across four GPUs (\texttt{---tensor-parallel-size 4}), the default vLLM generation configuration (\texttt{---generation-config vllm}), and set the temperature to 0.0 (\texttt{---override-generation-config '\{"temperature": 0.0\}'}). We do not explicitly override the maximum model sequence length (\texttt{---max-model-len}) which is therefore determined by the actual context length supported by the model.}

\revchanges{We restrict our selection of models to small open-weight models, as our experimental design requires a large number of inference calls to LLMs that can make this experiment difficult to reproduce with large models. Open-weight checkpoints also allow the exact model versions used in our experiments to be retained and rerun independently of changes to commercial APIs which might be updated or deprecated. Within this small size range, we selected models according to the following criteria: (1) Availability of an instruction-tuned checkpoint of the model, since our task relies on instruction following, (2) open-weights to support reproducibility, (3) coverage of different model families (Google Mistral AI, Qwen, and Meta) to avoid having our conclusions being specific to one model family.}

\revchanges{To prevent issues caused by context-window prompt truncation, we construct the few-shot prompts taking into account the smallest model context window. Mistral-7B-Instruct-v0.3 and Qwen2.5-7B-Instruct have a context window of 32k tokens, while Llama-3.1-8B-Instruct has a context window of 131k tokens and Gemma-3-12b-it supports a context window of 128k. Thus, all prompt lengths are constructed to fit into the 32k token length limit. We enforce this constraint using each model's native tokenizer. For each project, we tokenize all GitHub test issues and determine the GitHub issue with the longest token length. This value is then used when constructing few-shot prompts to ensure that each prompt can accommodate any test issue. The total token budget is calculated as follows:}
\revchanges{
\begin{equation}
\begin{aligned}
T_{\text{total}} &=
T_{\text{system}} +
T_{\text{few-shot}}
\\ &\quad + T_{\text{target\_max}} +
T_{\text{output}}
\leq 32{,}768\end{aligned}
\end{equation}
}

\revchanges{where \( T_{\text{system}} \) represents the tokens used by the system instructions, \( T_{\text{few-shot}} \) represents the tokens used by the few-shot examples, \( T_{\text{target\_max}} \) represents the token length of the longest GitHub issue test (used as the user prompt), and \( T_{\text{output}} \) is the reserved output length.}

\revchanges{Since each classification label requires a single token, we set the output token length to 1, and set \texttt{max\_tokens=1} during inference. All token lengths are calculated using each model's native tokenizer to account for tokenizer differences.}

\revchanges{In our vLLM configuration, prompts that exceed the model's configured context window limit, results in an inference error rather than truncating the prompt. All results reported in this study were successfully completed runs, with prompts evaluated on the full test set with no truncation. }

As LLMs are non-deterministic, we \revchanges{minimize the variability that arises from this randomness}, by fixing the temperature to 0.0. %
\revchanges{This helps to make the model's output as consistent as possible but does not guarantee full determinism between runs~\cite{baltes2025guidelines}. We additionally assess the run-to-run stability of our results by conducting a robustness analysis presented in~\ref{app:inference-variability} where we repeatedly evaluate the same prompt under the same settings.}

Additionally, since our task is a three-class classification problem (bug, feature, question), we constrain the model's output space during decoding using logit steering \cite{an2026steering}. We specifically apply a positive bias to the logits of the three valid class tokens at generation time, ensuring that the model can only produce one of these labels. This intervention does not modify the model’s internal representations or reasoning process. It only restricts the final token selection to the predefined label set, which was necessary to avoid invalid outputs from the LLM \cite{colavito2025bench}.

To measure inference cost, we report prompt token counts using two approaches. First, we use each model's native tokenizer to compute token counts. This reflects the actual number of tokens that the model uses during inference. Second, to enable fair cross-model comparisons, we compute the tokens of all prompts using  the cl100k\_base\footnote{\url{https://github.com/openai/tiktoken}} as a unified tokenizer. This is done to mitigate the differences in vocabulary size and tokenization strategy between models, which causes the same prompt text to yield different token counts across models. We use the native token counts for within-model comparisons as the tokenizer is held constant. For cross-model comparisons, we report both native and cl100k\_base tokens.

\section{Empirical Study Results}
\label{sec:results}
In this section, we report and discuss the results of our three research questions.

\subsection{RQ1: What is the impact of the number of few-shots on LLMs performance and cost?}

\underline{\textit{Approach.}}
To investigate the impact of the number of few-shots, we evaluate LLMs across different prompt configurations containing varying numbers of few-shot examples. We first evaluate a zero-shot prompt that contains only the task instructions and no few-shot examples, which corresponds to \( k \) = 0. The zero-shot setting represents the baseline behaviour of the model without any demonstrations and allows us to observe how the LLM performs using only its pre-trained knowledge. Analyzing predictions in this setting allows us to understand the LLMs default classification patterns and errors, which helps interpret how performance changes when additional few-shot examples are added.

For the few-shot setting, we generate \( R \) random prompt configurations, of varying sizes \( k \), indexed by \( r \in \{1, \dots, R\} \). We denote the \( r \)-th random configuration of size \( k \) as \( \boldsymbol{c}_k^{(r)} \), and the corresponding prompt as \( \mathcal{P}_{\boldsymbol{c}_k^{(r)}} \).

Each configuration \( \boldsymbol{c}^{(r)}_k \) is formed by selecting \( k \) distinct few-shot examples from the pool \( \mathcal{D}_{\text{train}} \) without replacement, ensuring that no example is repeated within a single prompt.

Each prompt \( \mathcal{P}_{\boldsymbol{c}^{(r)}_k} \) is evaluated by querying the LLM with the prompt and each input from the test set \( \mathcal{D}_{\text{test}} \). We report:

\begin{itemize}
  \item \textbf{F1 score:} Which is the harmonic mean of the precision and recall. We report the Macro-F1 score, which ensures that all labels contribute equally to the final metric, making it appropriate for imbalanced datasets.%
  \begin{equation}
\text{F1}_k^{(r)} = \text{F1} \left( f\left(\mathcal{P}_{\boldsymbol{c}_k^{(r)}}, x\right), \mathcal{D}_{\text{test}} \right)
\label{eq:f1}
\end{equation}
where \( \text{F1}_k^{(r)} \) is the Macro-F1 score obtained using the prompt \( \mathcal{P}_{\boldsymbol{c}_k^{(r)}} \), constructed from the \( r \)-th random configuration of size \( k \).
The function \( f(\mathcal{P}, x) \) denotes the prediction made by the LLM when prompted with \( \mathcal{P} \), given a test input \( x \). The Macro-F1 score is computed over all inputs \( x_j \in \mathcal{D}_{\text{test}} \) by comparing each LLM classification output to its corresponding ground truth label \( y_j \), where \( j \in \{1, \dots, M\} \) is the index over the test set \( \mathcal{D}_{\text{test}} \).
  \item \textbf{Prompt inference cost (in tokens):} corresponds to the number of tokens in a given prompt, which directly affects computational resources and latency during inference (see Equation \ref{eq:prompt-cost}).
  \begin{equation}
  \text{Cost}^{(r)}_k = \text{TokenCount}(\mathcal{P}_{\boldsymbol{c}^{(r)}_k})
  \label{eq:prompt-cost}
\end{equation}
where \( \text{TokenCount}(\mathcal{P}_{\boldsymbol{c}^{(r)}_k}) \) returns the number of tokens in the prompt \( \mathcal{P}_{\boldsymbol{c}^{(r)}_k} \).
\end{itemize}

We evaluate the number of few-shots $k$ where \( k \in \{1, 2, 3, 4, 6, 8, 10, 12, 16, 20, 24, 32\} \), resulting in 12 distinct few-shot numbers. For each value of \( k \), we sample \( R = 20 \) random prompt configurations by selecting \( k \) distinct examples from the candidate pool \( \mathcal{D}_{\text{train}} \) %
This process is repeated independently for each of the five GitHub repositories in our dataset.
As a result, we obtain \( R = 20 \) configurations per \( k \) per repository, each evaluated for F1 and token count on four LLMs. %

\revchanges{To control the effect of label diversity, we constrain the label composition of the few-shot prompts to include all labels when possible. For \( k \) = 1, we construct prompts containing a Bug, a Feature, or a Question few-shot. For \( k \) = 2, we construct all three possible two-label combinations: i.e (Bug, Feature), (Feature, Question) and (Question, Bug). For \( k \) = 3, all three labels are included in the few-shot prompts. For \( k \) > 3, the number of few-shot examples from each label is chosen based on the label distribution of the corresponding repository. This ensures that differences in performance among random configurations for a specific \( k \), are due to the specific few-shot examples selected and not from the absence of a target label.}

\revchanges{The \( R = 20 \) sampled configurations for a given \( k \), are generated once and reused across all four LLMs: Gemma-3-12b-it, Mistral-7B-Instruct-v0.3, Qwen2.5-7B-Instruct and Llama-3.1-8B-Instruct. This ensures that all four models are evaluated using the same prompts, to avoid differences in performance or token cost caused by different samples.}

To quantify the impact of the few-shot number on performance and inference cost, we report three metrics:
\begin{enumerate}
    \item The $\Delta$F1 (see Equation \ref{eq:delta-f1}) which is the difference between the highest, and lowest F1 observed per project, across few-shot prompts. It measures the range of performance introduced by variations in prompt configurations, and helps to quantify the impact of prompt design on LLMs' performance.
\begin{equation}
\Delta \text{F1} = \text{F1}_{\text{max}} - \text{F1}_{\text{min}}
\label{eq:delta-f1}
\end{equation}

where \( \text{F1}_{\text{min}} \) is the worst value achieved for F1 across all k and \( \text{F1}_{\text{max}} \) is the best value achieved for F1 across all k.
    \item The relative improvement of the F1 score (see Equation \ref{eq:f1-rel-improv}) which reports the gain in F1 score relative to the worst prompt.
    \begin{equation}
\text{Relative Improvement (\%)} =
\frac{\text{F1}_{\text{max}} - \text{F1}_{\text{min}}}
     {\text{F1}_{\text{min}}}
\times 100
\label{eq:f1-rel-improv}
\end{equation}
    \item The token cost increase (see Equation \ref{eq:token-cost-increase}), which measures the relative increase in token usage between the smallest and largest few-shot prompt.
    \begin{equation}
\text{Token Cost Increase (\%)} =
\frac{\text{Tokens}_{A} - \text{Tokens}_{B}}
     {\text{Tokens}_{B}}
\times 100
\label{eq:token-cost-increase}
\end{equation}
where \( \text{Tokens}_{\text{A}} \) is the number of tokens in the largest prompt and \( \text{Tokens}_{\text{B}} \) is the number of tokens in the smallest prompt.
\end{enumerate}

\revchanges{To assess whether classification performance differs across few-shot counts, we use the Kruskal-Wallis test~\cite{kruskal1952use}. This test allows us to compare multiple groups of Macro-F1 as we independently sample 20 random few-shot prompts per evaluated few-shot count $k$. For each repository-model configuration, the null hypothesis assumes that the Macro-F1 are identical across all evaluated few-shot counts, whereas the alternative hypothesis states that at least one count exhibits a different distribution. In addition, we report $\epsilon^2$ as an effect size to quantify the magnitude of the differences across groups.}

\underline{\textit{Results.}}

\textbf{Finding \#1.1: Increasing the number of few-shot examples can result in important relative improvements in performance ranging from 3.7\% to 57.6\%. However, these improvements are not consistent, as the impact varies across models and projects. Performance, initially improves with the first %
1 to 8 few-shot examples, but it often stabilizes afterwards.} %

\begin{figure}[htbp]
\centerline{\includegraphics[width=1.0\columnwidth]{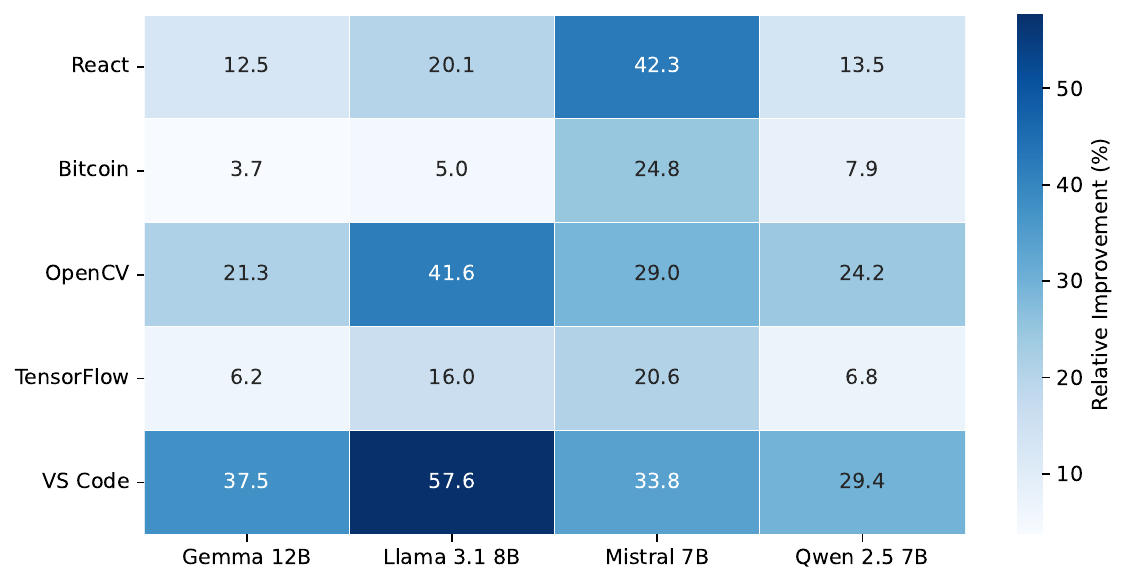}}
\caption{Relative improvement heatmap across models and projects} %
\label{fig:rel_impr_heatmap}
\end{figure}

Table \ref{tab:zero-vs-few-shot} and Figure \ref{fig:rel_impr_heatmap} show the LLMs performance with different numbers of few-shots. LLMs performance differs in how much they benefit from increasing the number of few-shot. The relative improvement ($\Delta$F1 Rel.) reflects the gain from the worst to the best few-shot configuration within each model and project. We observe that Mistral-7B and Llama-3.1-8B achieve consistently high relative improvements %
across all projects, ranging from 20.6\% to 42.3\% for Mistral-7B and from 5\% to 57.6\% for Llama-3.1-8B. \revchanges{Using the Kruskal-Wallis test, we observe that the effect of $k$ on performance is significant for Mistral-7B on React (p < 0.001, epsilon=0.327) and Llama-3.1-8B on TensorFlow (p < 0.001, epsilon=0.325)}. These results %
indicate that these models always benefit from additional few-shot examples across all projects. In contrast, Gemma-3-12B and Qwen2.5-7B achieve large relative improvements %
only for specific projects. For both models, high improvements are mainly observed for OpenCV where Gemma-3-12B achieves an improvement of 21.3\% and 37.5\% for VS Code, and Qwen2.5-7B achieves 24.2\% for OpenCV and 29.5\% for VS Code, while improvements on other projects remain low. For Gemma-3-12B, it ranges from 3.7\% to 12.5\% and Qwen2.5-7B ranges from 6.8\% to 13.5\%. This indicates that for these projects, there is limited benefit from increasing the number of few-shot examples. %

\begin{table*}[t]
    \centering
    \caption{\revchanges{Zero-shot and few-shot Macro-F1 performance and the effect of few-shot count across repositories and models. $\Delta F1$ denotes the absolute difference between the maximum and minimum observed F1 across few-shot counts, while Rel. (\%) denotes this difference relative to the minimum Macro-F1.}}
    \footnotesize
    \label{tab:zero-vs-few-shot}
        \begin{adjustbox}{max width=\linewidth}
\begin{tabular}{llr|rrrrrr|rrr}
            \toprule
            & & \multicolumn{1}{c|}{\textbf{Zero-shot}} & \multicolumn{6}{c|}{\textbf{Few-shot performance}} & \multicolumn{3}{c}{\textbf{\revchanges{Effect of $k$}}} \\
            \textbf{Repository} & \textbf{Model} & \textbf{F1} & \textbf{Min F1} & \textbf{Max F1} & \textbf{Mean F1} & \textbf{Median F1} & \textbf{$\Delta$F1} & \textbf{Rel. (\%)} & \textbf{$H$} & \textbf{$p_{\mathrm{Holm}}$} & \textbf{$\epsilon^2$} \\
            \midrule
            \multirow{4}{*}{React} & Gemma-3-12b-it & 0.64 & 0.67 & 0.75 & 0.71 & 0.72 & 0.08 & 12.5\% & 77.17 & $<.001$ & 0.290 \\
             & Llama-3.1-8B-Instruct & 0.35 & 0.59 & 0.71 & 0.66 & 0.66 & 0.12 & 20.1\% & 74.02 & $<.001$ & 0.276 \\
             & Mistral-7B-Instruct-v0.3 & 0.43 & 0.41 & 0.59 & 0.54 & 0.56 & 0.18 & 42.3\% & 85.50 & $<.001$ & 0.327 \\
             & Qwen2.5-7B-Instruct & 0.64 & 0.62 & 0.71 & 0.67 & 0.66 & 0.08 & 13.5\% & 70.11 & $<.001$ & 0.259 \\
            \midrule
            \multirow{4}{*}{Bitcoin} & Gemma-3-12b-it & 0.71 & 0.74 & 0.77 & 0.75 & 0.75 & 0.03 & 3.7\% & 19.29 & $0.112$ & 0.036 \\
             & Llama-3.1-8B-Instruct & 0.37 & 0.73 & 0.77 & 0.75 & 0.76 & 0.04 & 5.0\% & 17.57 & $0.112$ & 0.029 \\
             & Mistral-7B-Instruct-v0.3 & 0.62 & 0.55 & 0.69 & 0.67 & 0.68 & 0.14 & 24.8\% & 43.81 & $<.001$ & 0.144 \\
             & Qwen2.5-7B-Instruct & 0.77 & 0.74 & 0.80 & 0.77 & 0.77 & 0.06 & 7.9\% & 46.14 & $<.001$ & 0.154 \\
            \midrule
            \multirow{4}{*}{OpenCV} & Gemma-3-12b-it & 0.55 & 0.58 & 0.71 & 0.65 & 0.67 & 0.12 & 21.3\% & 123.43 & $<.001$ & 0.493 \\
             & Llama-3.1-8B-Instruct & 0.30 & 0.49 & 0.69 & 0.56 & 0.54 & 0.20 & 41.6\% & 129.77 & $<.001$ & 0.521 \\
             & Mistral-7B-Instruct-v0.3 & 0.32 & 0.35 & 0.46 & 0.41 & 0.41 & 0.10 & 29.0\% & 28.46 & $0.011$ & 0.077 \\
             & Qwen2.5-7B-Instruct & 0.61 & 0.57 & 0.70 & 0.62 & 0.60 & 0.14 & 24.2\% & 93.71 & $<.001$ & 0.363 \\
            \midrule
            \multirow{4}{*}{TensorFlow} & Gemma-3-12b-it & 0.66 & 0.61 & 0.65 & 0.64 & 0.64 & 0.04 & 6.2\% & 20.89 & $0.104$ & 0.043 \\
             & Llama-3.1-8B-Instruct & 0.30 & 0.56 & 0.65 & 0.60 & 0.60 & 0.09 & 16.0\% & 85.19 & $<.001$ & 0.325 \\
             & Mistral-7B-Instruct-v0.3 & 0.44 & 0.47 & 0.57 & 0.54 & 0.54 & 0.10 & 20.6\% & 33.92 & $0.002$ & 0.101 \\
             & Qwen2.5-7B-Instruct & 0.64 & 0.66 & 0.70 & 0.68 & 0.67 & 0.04 & 6.8\% & 56.31 & $<.001$ & 0.199 \\
            \midrule
            \multirow{4}{*}{VS Code} & Gemma-3-12b-it & 0.40 & 0.42 & 0.58 & 0.48 & 0.46 & 0.16 & 37.5\% & 169.47 & $<.001$ & 0.695 \\
             & Llama-3.1-8B-Instruct & 0.15 & 0.36 & 0.56 & 0.45 & 0.43 & 0.21 & 57.6\% & 164.20 & $<.001$ & 0.672 \\
             & Mistral-7B-Instruct-v0.3 & 0.32 & 0.30 & 0.40 & 0.36 & 0.38 & 0.10 & 33.8\% & 77.35 & $<.001$ & 0.291 \\
             & Qwen2.5-7B-Instruct & 0.44 & 0.41 & 0.53 & 0.46 & 0.45 & 0.12 & 29.4\% & 100.38 & $<.001$ & 0.392 \\
            \bottomrule
        \end{tabular}
\end{adjustbox}
\end{table*}

\begin{figure*}[t!]
    \centering
    \setlength{\tabcolsep}{6pt} %
    \renewcommand{\arraystretch}{1.1} %
    \begin{tabular}{@{}ccc@{}}
        \begin{subfigure}{0.31\textwidth}
            \includegraphics[width=\linewidth]{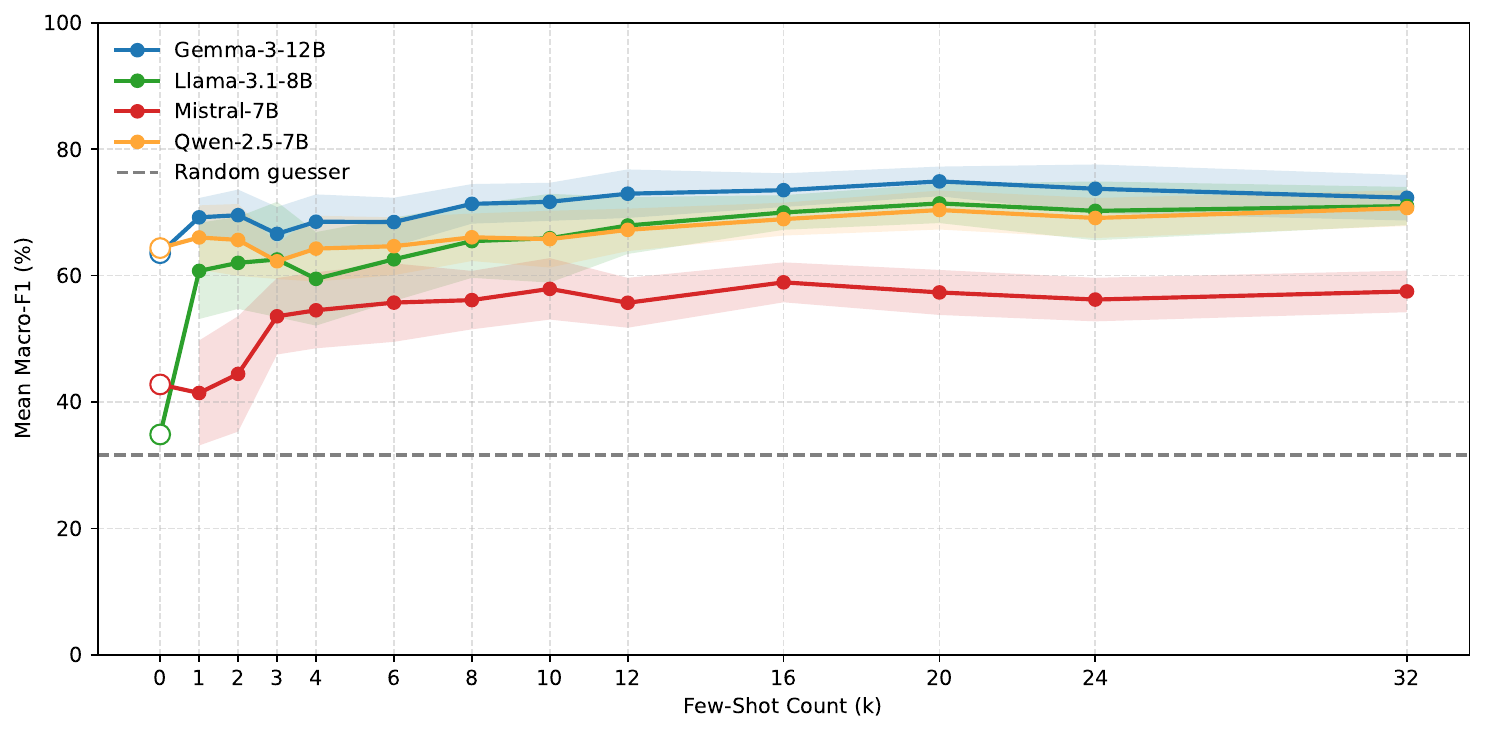}
            \caption{Facebook React}
        \end{subfigure} &
        \begin{subfigure}{0.31\textwidth}
            \includegraphics[width=\linewidth]{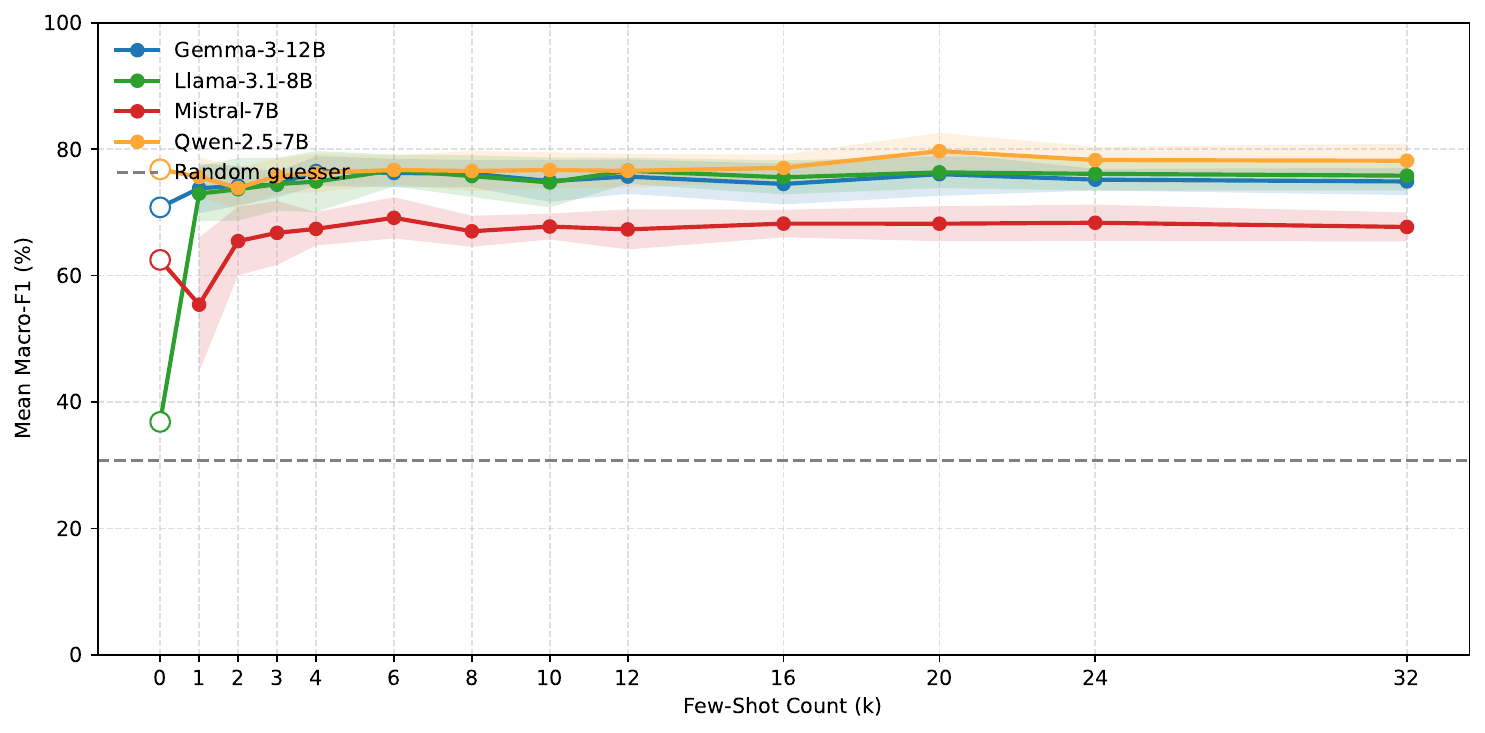}
            \caption{Bitcoin}
        \end{subfigure} &
        \begin{subfigure}{0.31\textwidth}
            \includegraphics[width=\linewidth]{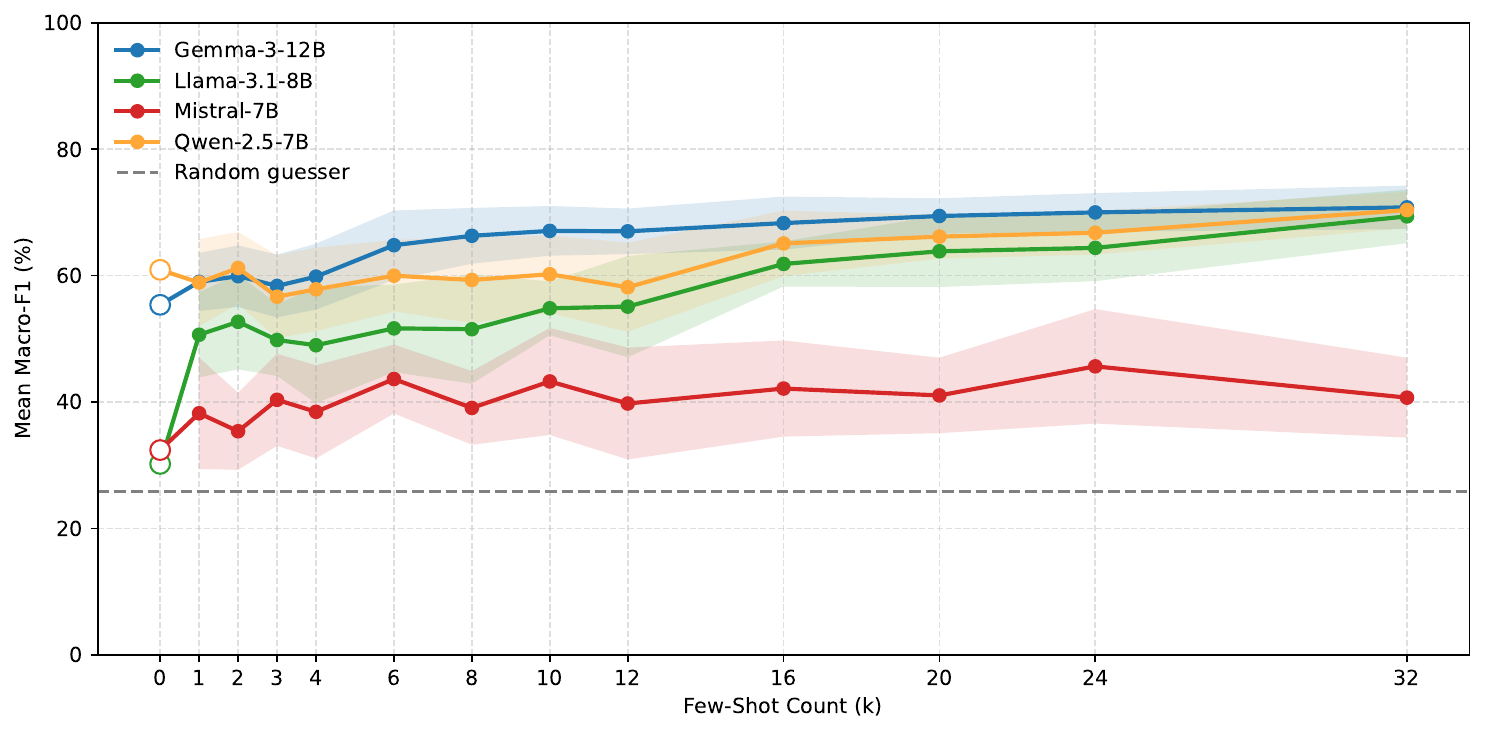}
            \caption{OpenCV}
        \end{subfigure} \\[1.5ex]

        \begin{subfigure}{0.31\textwidth}
            \includegraphics[width=\linewidth]{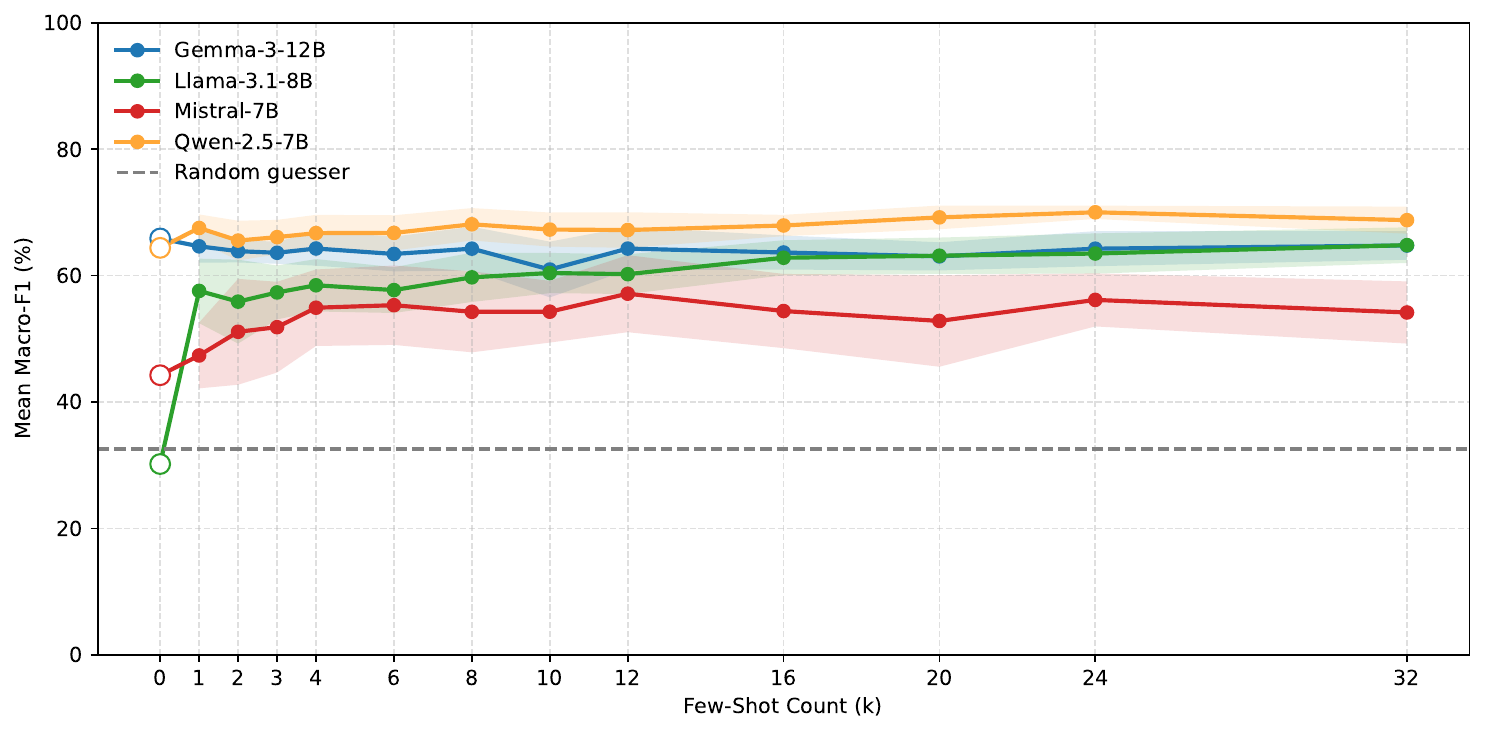}
            \caption{TensorFlow}
        \end{subfigure} &
        \begin{subfigure}{0.31\textwidth}
            \includegraphics[width=\linewidth]{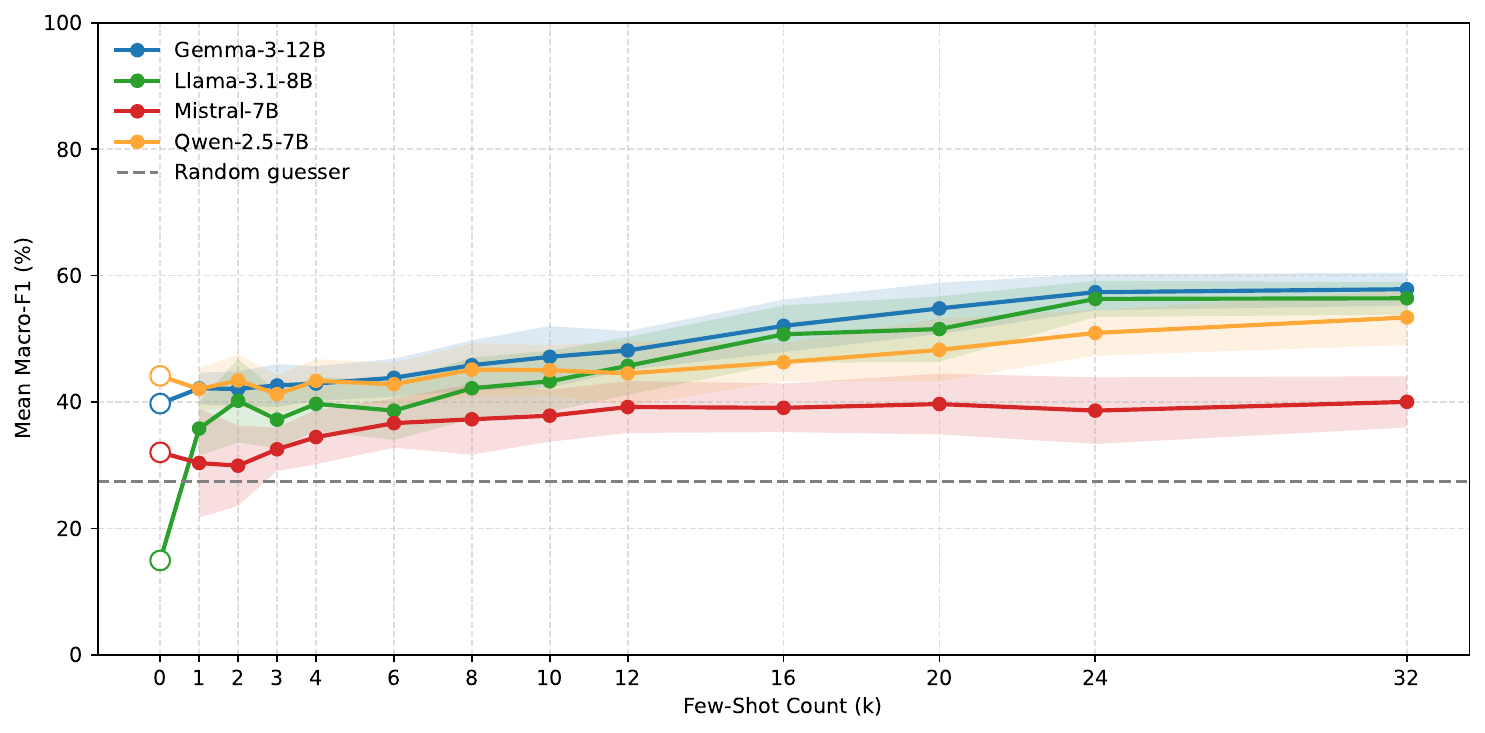}
            \caption{VS Code}
        \end{subfigure} &
        {}
    \end{tabular}

    \caption{Mean Macro-F1 of 5 Github projects evaluated on 4 models in zero-shot setting and few-shot setting, over 20 randomly selected few-shots}
    \label{fig:mean_macro_f1_vs_per_repo}
\end{figure*}

Figure \ref{fig:mean_macro_f1_vs_per_repo} further shows that the relationship between k and performance is not consistently monotonic across models and repositories. Across several models and projects, performance improves when moving from zero-shot to small k values. For example, for VS Code, we observe large performance increases as additional examples are added. However, after these initial gains, performance often stabilizes. In other cases, performance remains largely stable across different values of k. For instance, the performance of Gemma-3-12B on React varies only slightly as k increases, indicating that adding more demonstrations provides limited additional benefit once a few examples are included.

These results show that increasing the number of few-shot examples does not guarantee improved performance which aligns with prior works \cite{colavito2025bench}. Instead, performance often stabilizes at intermediate or small values of $k$, typically between 8 and 12 examples, with most of the performance improvements already achieved by around 6 to 8 few-shot examples. This highlights that the impact of the number of few-shot examples is highly dependant on the model and the project. These results indicate that the impact of the number of few-shot examples is highly dependant on the model and the project.

\textbf{Finding \#1.2: In zero-shot settings, some issue types are inherently easier for LLMs to classify than others.}

Results reported in Table \ref{tab:per-label-zero-shot} show a consistent pattern across models and projects: bug issues are the easiest to classify, while questions are the most challenging, with feature requests falling in between. Results suggest that LLMs are more effective at identifying issues with clear, problem-oriented signals (e.g., bugs), but struggle with more ambiguous or conversational categories such as questions.

We observe that bug issues achieve the highest recall across all settings (e.g., up to 1.00 for Gemma-3-12B on React and OpenCV, and 0.97 for Qwen-2.5-7B on Bitcoin). In contrast, question issues consistently yield much lower recall (e.g., ranging from 0 to 0.56 across models and repositories). Feature requests exhibit intermediate performance, with recall values typically between these two extremes.

These results indicate that bug reports are easier for LLMs to detect than question issues in zero-shot classification settings. Therefore, practitioners should expect uneven classification performance across issue types and use the zero-shot performance as a signal to identify difficult issue types for the model. Additional few-shot examples should be tailored particularly for harder categories such as questions to help improve classification performance. %

\begin{table*}[t]
\centering
\caption{Per-label precision, recall, and F1 for zero-shot predictions across repositories and models.}
\label{tab:per-label-zero-shot}
\footnotesize
\begin{adjustbox}{max width=\linewidth}
\begin{tabular}{ll|ccc|ccc|ccc}
\toprule
\textbf{Repository} & \textbf{Model} & \multicolumn{3}{c|}{\textbf{Bug}} & \multicolumn{3}{c|}{\textbf{Feature}} & \multicolumn{3}{c}{\textbf{Question}} \\
\cmidrule(lr){3-5} \cmidrule(lr){6-8} \cmidrule(lr){9-11}
& & P & R & F1 & P & R & F1 & P & R & F1 \\
\midrule
\multirow{4}{*}{React} & Gemma-3-12B & 0.56 & 1.00 & 0.72 & 0.80 & 0.50 & 0.62 & 0.83 & 0.43 & 0.57 \\
 & Llama-3.1-8B & 0.39 & 1.00 & 0.56 & 1.00 & 0.25 & 0.40 & 1.00 & 0.04 & 0.08 \\
 & Mistral-7B & 0.55 & 0.67 & 0.60 & 0.26 & 0.75 & 0.39 & 1.00 & 0.17 & 0.30 \\
 & Qwen2.5-7B & 0.59 & 0.89 & 0.71 & 0.55 & 0.75 & 0.63 & 0.91 & 0.43 & 0.59 \\
\midrule
\multirow{4}{*}{Bitcoin} & Gemma-3-12B & 0.80 & 0.98 & 0.88 & 0.89 & 0.61 & 0.72 & 0.64 & 0.44 & 0.52 \\
 & Llama-3.1-8B & 0.63 & 1.00 & 0.77 & 0.75 & 0.21 & 0.33 & 0.00 & 0.00 & 0.00 \\
 & Mistral-7B & 0.85 & 0.87 & 0.86 & 0.63 & 0.86 & 0.73 & 0.60 & 0.19 & 0.29 \\
 & Qwen2.5-7B & 0.86 & 0.97 & 0.91 & 0.95 & 0.71 & 0.82 & 0.60 & 0.56 & 0.58 \\
\midrule
\multirow{4}{*}{Opencv} & Gemma-3-12B & 0.22 & 1.00 & 0.35 & 0.73 & 0.80 & 0.76 & 0.97 & 0.38 & 0.55 \\
 & Llama-3.1-8B & 0.14 & 1.00 & 0.24 & 1.00 & 0.50 & 0.67 & 0.00 & 0.00 & 0.00 \\
 & Mistral-7B & 0.22 & 0.82 & 0.35 & 0.19 & 0.90 & 0.31 & 1.00 & 0.18 & 0.31 \\
 & Qwen2.5-7B & 0.22 & 0.88 & 0.35 & 0.77 & 1.00 & 0.87 & 0.96 & 0.45 & 0.61 \\
\midrule
\multirow{4}{*}{TensorFlow} & Gemma-3-12B & 0.60 & 0.93 & 0.73 & 0.79 & 0.58 & 0.67 & 0.79 & 0.46 & 0.58 \\
 & Llama-3.1-8B & 0.41 & 0.97 & 0.58 & 0.70 & 0.21 & 0.33 & 0.00 & 0.00 & 0.00 \\
 & Mistral-7B & 0.60 & 0.78 & 0.68 & 0.37 & 0.73 & 0.49 & 0.71 & 0.09 & 0.16 \\
 & Qwen2.5-7B & 0.62 & 0.90 & 0.73 & 0.73 & 0.58 & 0.64 & 0.70 & 0.46 & 0.55 \\
\midrule
\multirow{4}{*}{VS Code} & Gemma-3-12B & 0.12 & 0.96 & 0.21 & 0.52 & 0.68 & 0.59 & 0.93 & 0.25 & 0.39 \\
 & Llama-3.1-8B & 0.07 & 1.00 & 0.14 & 0.44 & 0.21 & 0.29 & 1.00 & 0.01 & 0.03 \\
 & Mistral-7B & 0.13 & 0.81 & 0.22 & 0.37 & 0.82 & 0.51 & 0.93 & 0.13 & 0.23 \\
 & Qwen2.5-7B & 0.14 & 0.96 & 0.24 & 0.54 & 0.76 & 0.63 & 0.93 & 0.31 & 0.46 \\
\bottomrule
\end{tabular}
\end{adjustbox}
\end{table*}

\begin{figure*}[t!]
    \centering
    \begin{subfigure}{0.8\textwidth}
        \includegraphics[width=\linewidth]{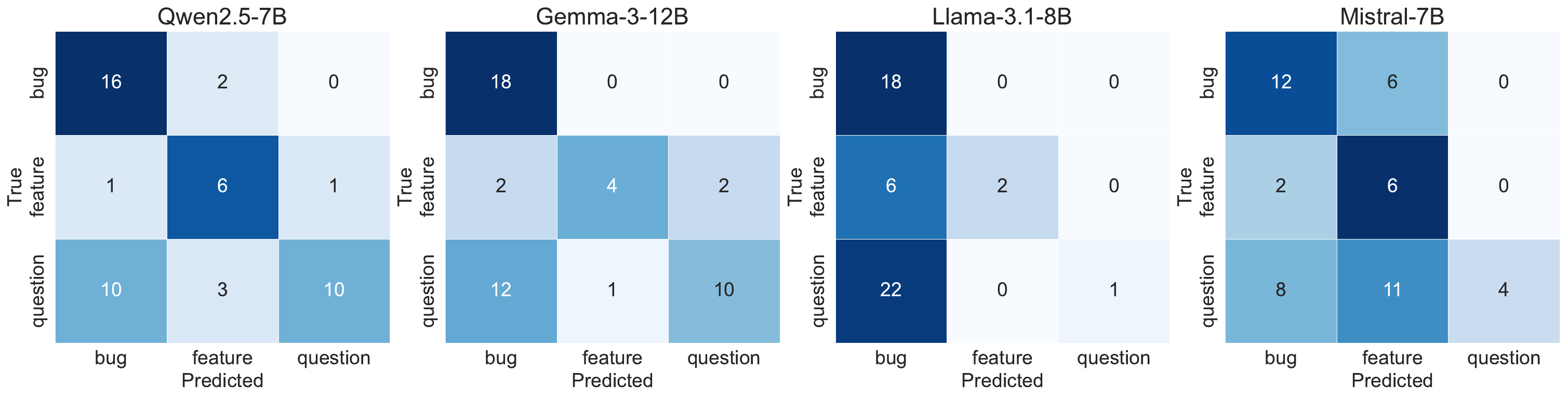}
        \caption{Facebook React}
    \end{subfigure}

    \vspace{1.5ex}

    \begin{subfigure}{0.8\textwidth}
        \includegraphics[width=\linewidth]{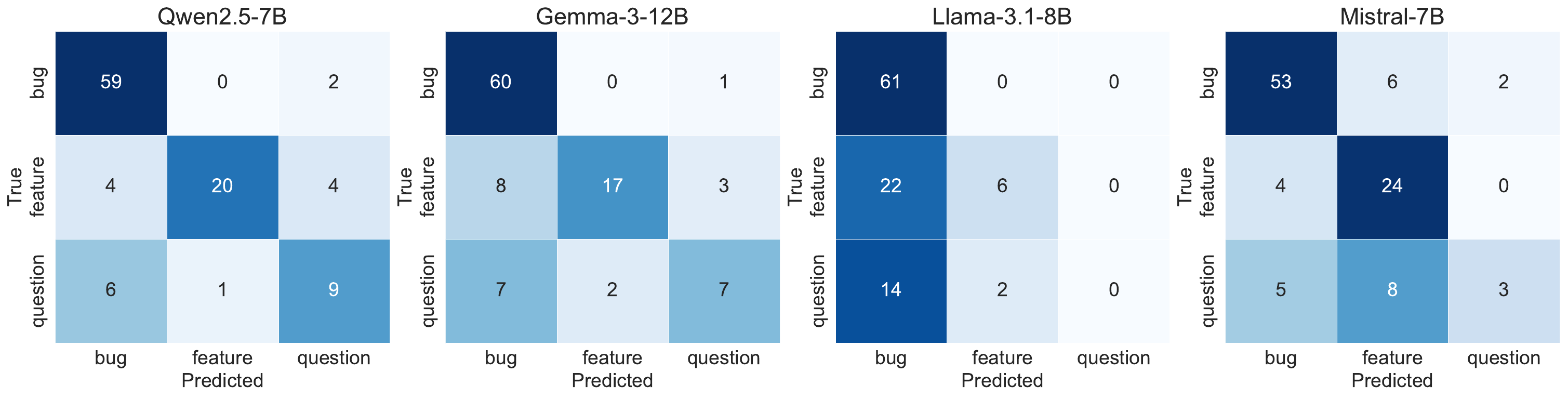}
        \caption{Bitcoin}
    \end{subfigure}

    \vspace{1.5ex}

    \begin{subfigure}{0.8\textwidth}
        \includegraphics[width=\linewidth]{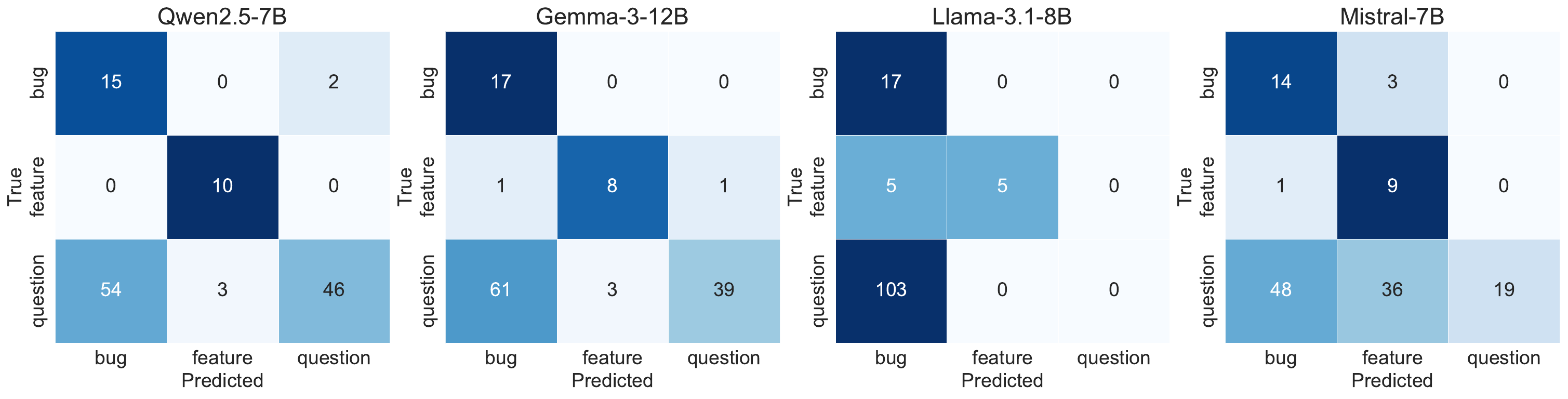}
        \caption{OpenCV}
    \end{subfigure}

    \vspace{1.5ex}

    \begin{subfigure}{0.8\textwidth}
        \includegraphics[width=\linewidth]{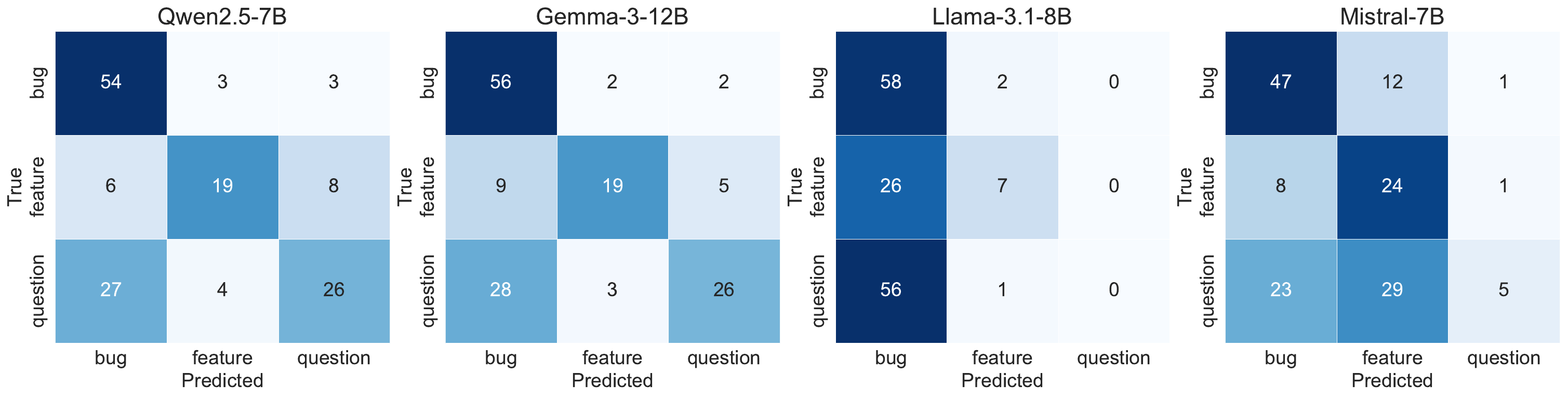}
        \caption{TensorFlow}
    \end{subfigure}
    \vspace{1.5ex}

    \begin{subfigure}{0.8\textwidth}
        \includegraphics[width=\linewidth]{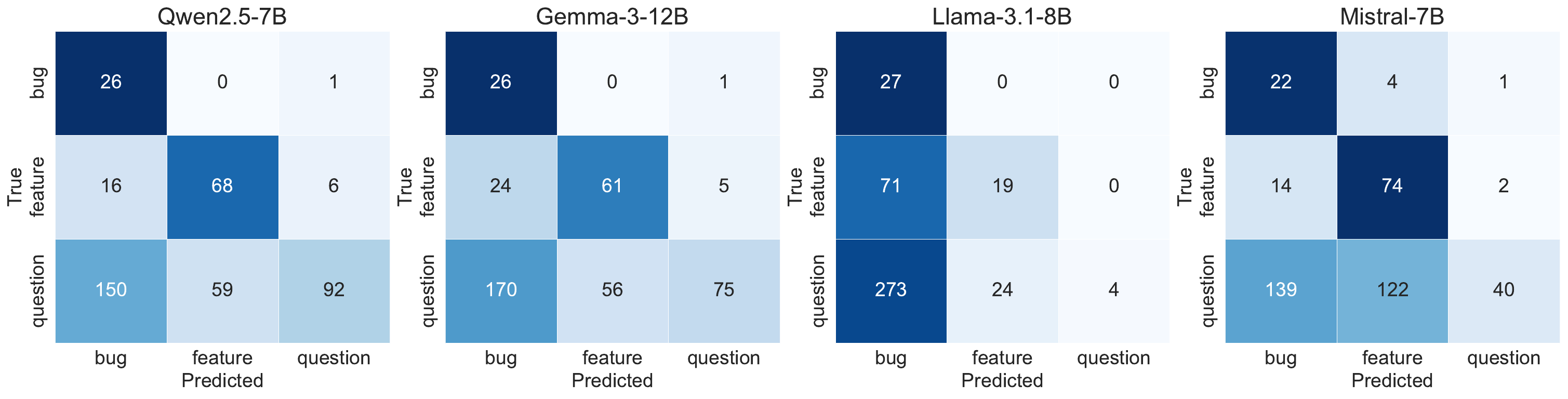}
        \caption{VS Code}
    \end{subfigure}

    \caption{Confusion matrices for 4 models evaluated on the 5 projects at zero-shot setting}
    \label{fig:confusion_matrices_zero_shot}
\end{figure*}

\textbf{Finding \#1.3: In the zero-shot setting, questions are frequently misclassified as bug reports.}
To better understand the classification errors observed in Table \ref{tab:per-label-zero-shot}, we analyze the confusion matrices shown in Figure \ref{fig:confusion_matrices_zero_shot}.
Our analysis reveals a consistent error pattern across models and repositories: question issues are often predicted as bugs. This indicates that LLMs tend to over-associate ambiguous or inquiry-based descriptions with bug-related signals.

For example, in the OpenCV project, Qwen-2.5-7B misclassifies 54 question issues as bugs while correctly identifying only 46, and Gemma-3-12B predicts 61 questions as bugs compared to 39 correctly classified. Similar trends are observed in TensorFlow and VS Code, where a large proportion of question issues are labeled as bugs by both models.

These results suggest that distinguishing between bugs and questions remains challenging for LLMs in zero-shot settings, particularly when issue descriptions share overlapping vocabulary or problem-oriented phrasing. This finding aligns with prior studies \cite{colavito2025bench}.

To further investigate the observed classification errors, we analyze inter-label semantic similarity between issue descriptions using embeddings derived from the title and body of issues in the test set. \revchanges{To achieve this, we first build the issue text by concatenating the title of the issue with its body. We then use the sentence-transformers/all-mpnet-base-v2\footnote{\url{https://huggingface.co/sentence-transformers/all-mpnet-base-v2}}, embeddings model to compute the embeddings of all the issues texts.} Table~\ref{tab:label_similarity} reports pairwise cosine similarity scores for Bug–Feature, Bug–Question, and Feature–Question across repositories.
Results show that Bug–Question pairs consistently exhibit the highest similarity across most repositories. For instance, Bug–Question similarity reaches 0.366 in OpenCV and 0.341 in TensorFlow, compared to 0.227 and 0.270 for Feature–Question, respectively. A similar pattern is observed in VS Code (0.245) and Bitcoin (0.137), where Bug–Question similarity remains higher than other label pairs.

These findings suggest that bug and question issues share overlapping linguistic characteristics, which likely contributes to the frequent misclassification of question issues as bugs observed in the confusion matrices.

\begin{table}[ht]
\centering
\caption{Label Embedding Similarity Across Repositories for the test set.}
\label{tab:label_similarity}
\footnotesize
\renewcommand{\arraystretch}{1.2}
\setlength{\tabcolsep}{2pt}
\begin{adjustbox}{max width=\linewidth}
\begin{tabular}{llll}
\hline
\textbf{Repository} & \textbf{Label A} & \textbf{Label B} & \textbf{Similarity} \\ \hline
React & \textbf{Bug} & \textbf{Feature} & \textbf{0.330} \\
 & Bug & Question & 0.306 \\
 & Feature & Question & 0.285 \\
\hline
Bitcoin & Bug & Feature & 0.093 \\
 & \textbf{Bug} & \textbf{Question} & \textbf{0.137} \\
 & Feature & Question & 0.074 \\
\hline
Opencv & Bug & Feature & 0.241 \\
 & \textbf{Bug} & \textbf{Question} & \textbf{0.366} \\
 & Feature & Question & 0.227 \\
\hline
TensorFlow & Bug & Feature & 0.303 \\
 & \textbf{Bug} & \textbf{Question} & \textbf{0.341} \\
 & Feature & Question & 0.270 \\
\hline
VS Code & Bug & Feature & 0.190 \\
 & \textbf{Bug} & \textbf{Question} & \textbf{0.245} \\
 & Feature & Question & 0.193 \\
\hline
\end{tabular}
\end{adjustbox}
\end{table}

To get a more qualitative sense, we inspect issues that were misclassified by all models where the ground truth label was question but was classified as bug. We observe that many of these issues contain error messages, stack traces, or debugging logs that resemble bug reports while simultaneously asking for support. For example, in issue \#17441 from the Bitcoin repository, a user reports a "\texttt{Fatal LevelDB error}", followed by "\texttt{Error opening block database}" and "\texttt{Aborted block database}", after a power failure and asks how to resolve the issue. This pattern suggests that the misclassification is mainly driven by conflicting signals: while the user intent is to ask a question, the issue contains of bug-like cues such as "fatal error", "corruption" and references to debugging arifacts like "\texttt{debug.log}". These cues are further reinforced by recovery attempts from the user "\texttt{bitcoind -reindex ..}", which is similar to the structure of bug reports. As a result, LLMs appear to prioritize these surface-level patterns, which are strongly associated with bug reports, leading to the incorrect prediction. %

\begin{footnotesize}
\begin{tcolorbox}[logbox, title=\textbf{Issue \#17441 — Unable to start bitcoind after power failure}]

\textbf{Repository:} \texttt{bitcoin/bitcoin} \hfill
\textbf{Label:} Question

\vspace{0.5em}
\textbf{Description:}

I'm unable to restart bitcoind after a power failure.
Here is the debug.log error I am getting:
\vspace{0.5em}
\begin{Verbatim}[breaklines, breakanywhere]
Fatal LevelDB error: Corruption: CURRENT file does not end with newline
Error opening block database.
Aborted block database rebuild.
\end{Verbatim}
\vspace{0.5em}
I've tried running: bitcoind -reindex bitcoin -reindex-chainstate.
Not sure what I am doing wrong?
\end{tcolorbox}
\end{footnotesize}
\issuecaption[bitcoinexample]{bitcoin/bitcoin}{17441\footnote{\url{https://github.com/bitcoin/bitcoin/issues/17441}}}

This pattern may also reflect a bias toward predicting bugs. Prior empirical studies of GitHub issue trackers \cite{kim2021empirical, cabot2015exploring}, show that issues labeled as bugs are among the most frequent labels across projects, often appearing more frequently than feature or question labels. %
When issues contain explicit failure descriptions (e.g error messages, stack traces, and debugging logs), LLMs tend to overweight these signals over the underlying user intent, and are more likely to classify these issues as bugs even when their primary intent is to ask a question.
These findings suggest that LLM-based classifiers rely heavily on surface-level lexical cues rather than deeper intent understanding, making them sensitive to artifacts commonly found in bug reports. Addressing this limitation may require approaches that better capture user intent, such as distinguishing between reporting problems and seeking support, or by incorporating few-shot examples that better capture such ambiguous cases.

\begin{figure*}[t!]
    \centering
    \setlength{\tabcolsep}{6pt} %
    \renewcommand{\arraystretch}{1.1} %
    \begin{tabular}{@{}ccc@{}}
        \begin{subfigure}{0.31\textwidth}
            \includegraphics[width=\linewidth]{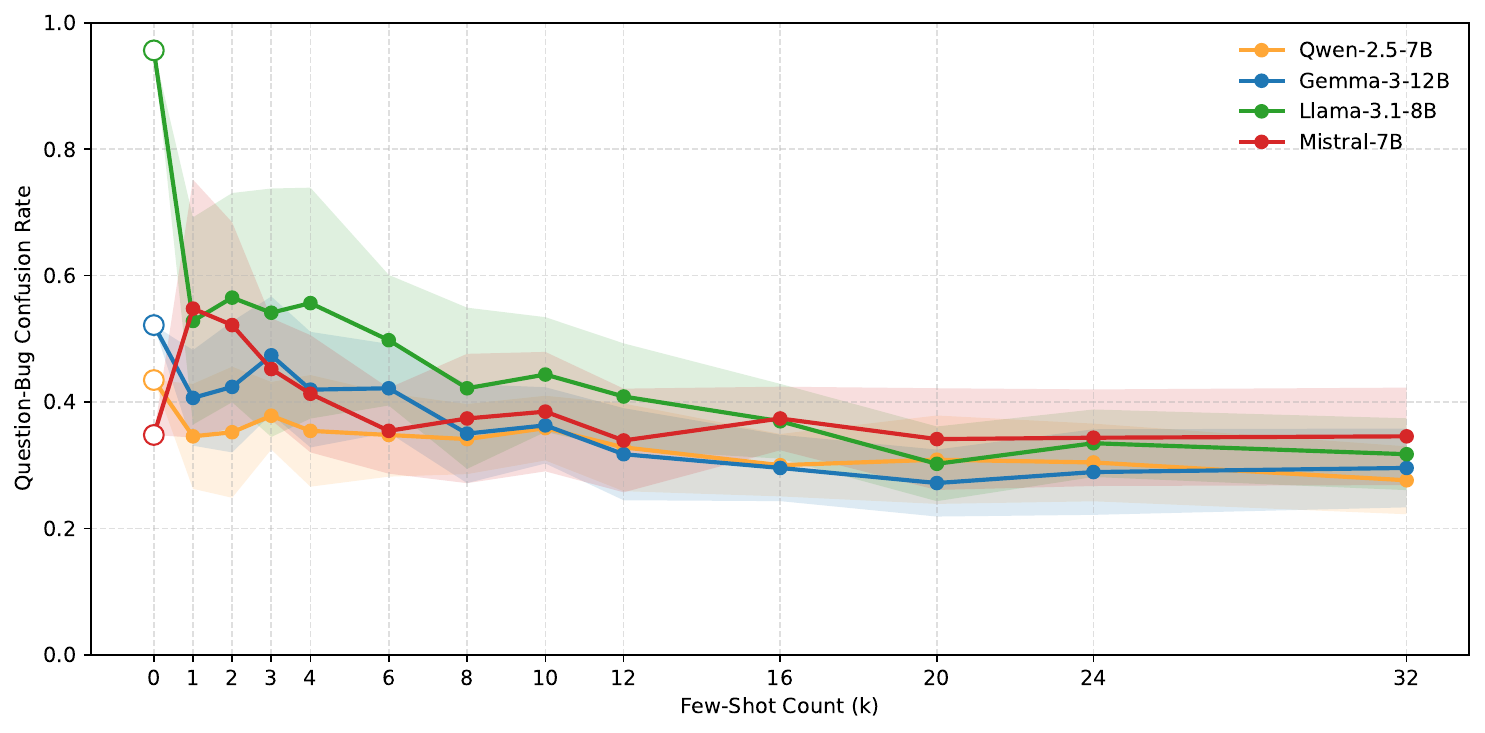}
            \caption{Facebook React}
        \end{subfigure} &
        \begin{subfigure}{0.31\textwidth}
            \includegraphics[width=\linewidth]{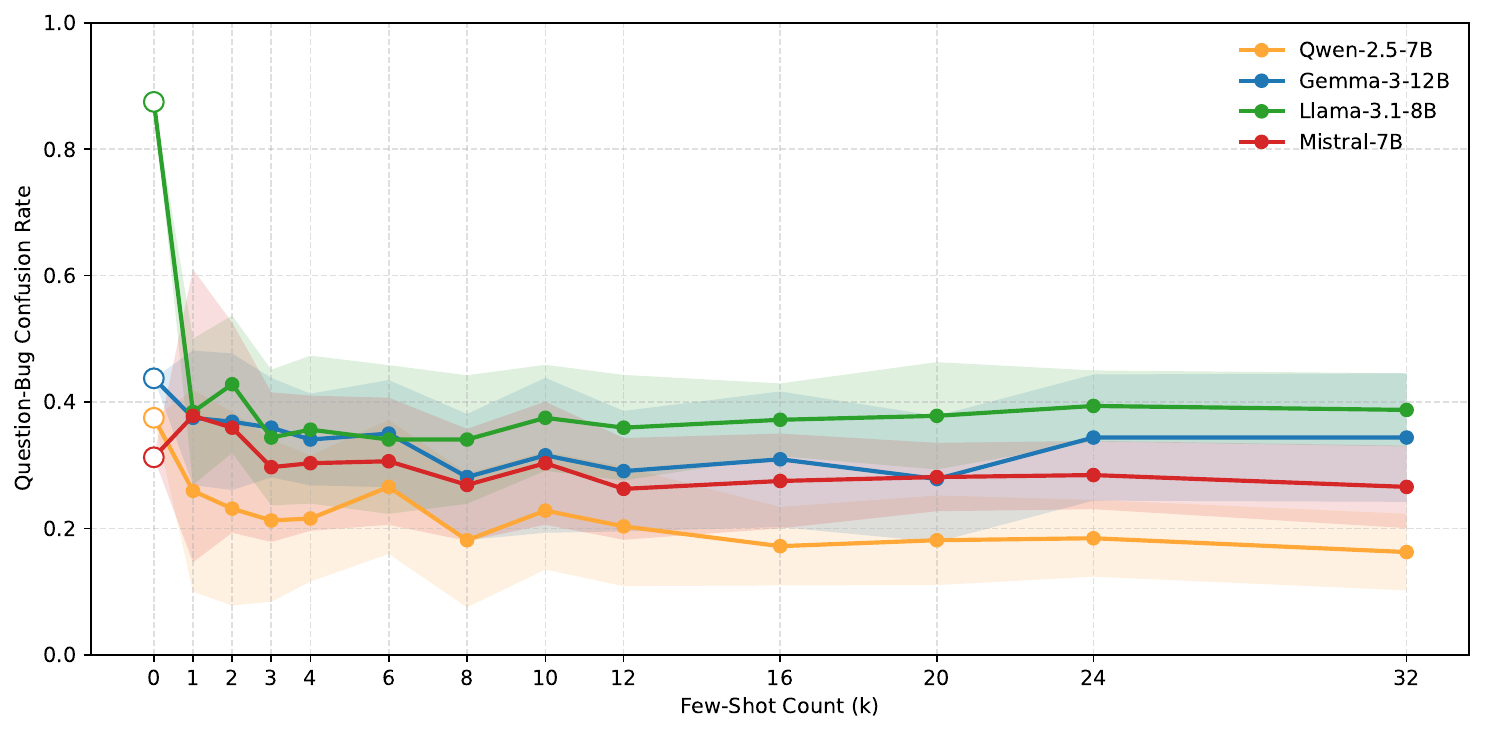}
            \caption{Bitcoin}
        \end{subfigure} &
        \begin{subfigure}{0.31\textwidth}
            \includegraphics[width=\linewidth]{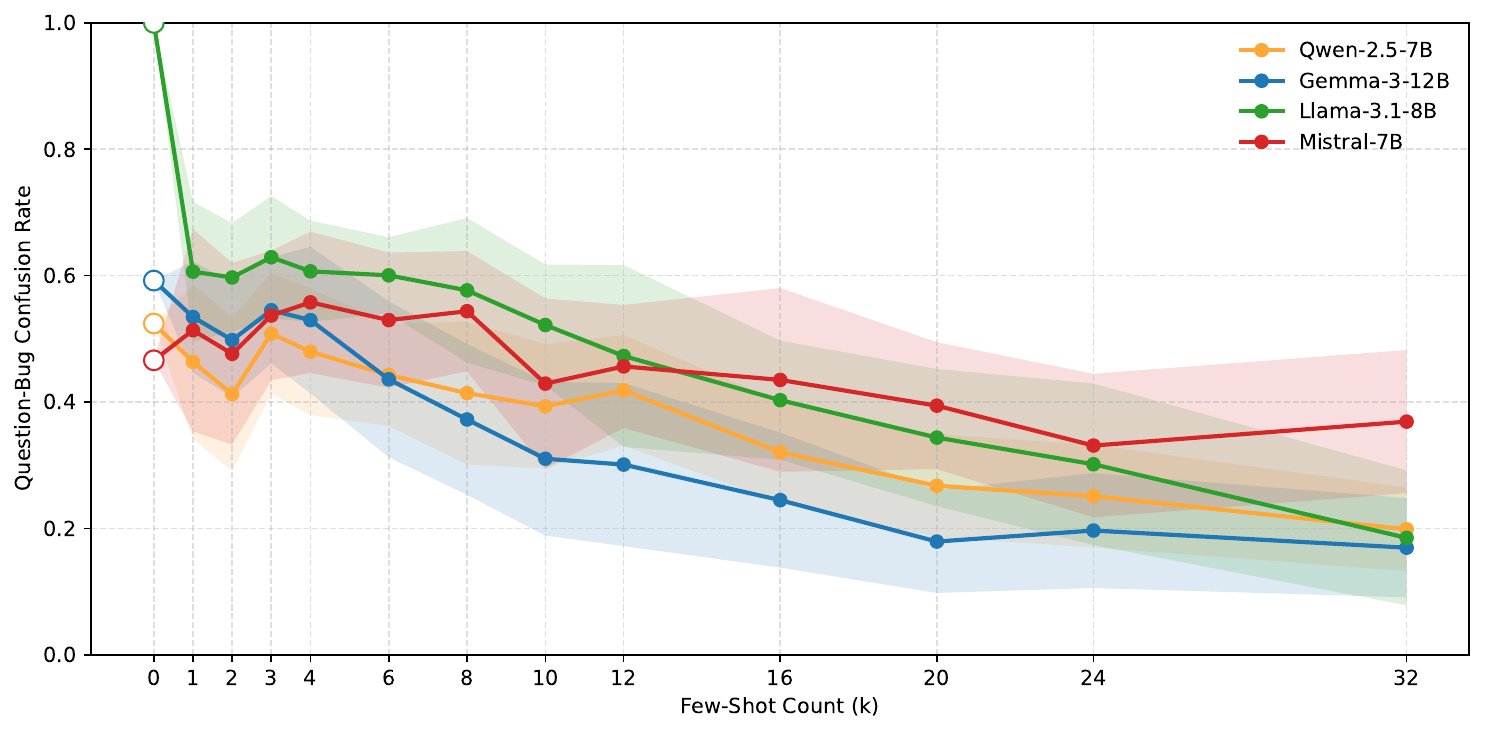}
            \caption{OpenCV}
        \end{subfigure} \\[1.5ex]

        \begin{subfigure}{0.31\textwidth}
            \includegraphics[width=\linewidth]{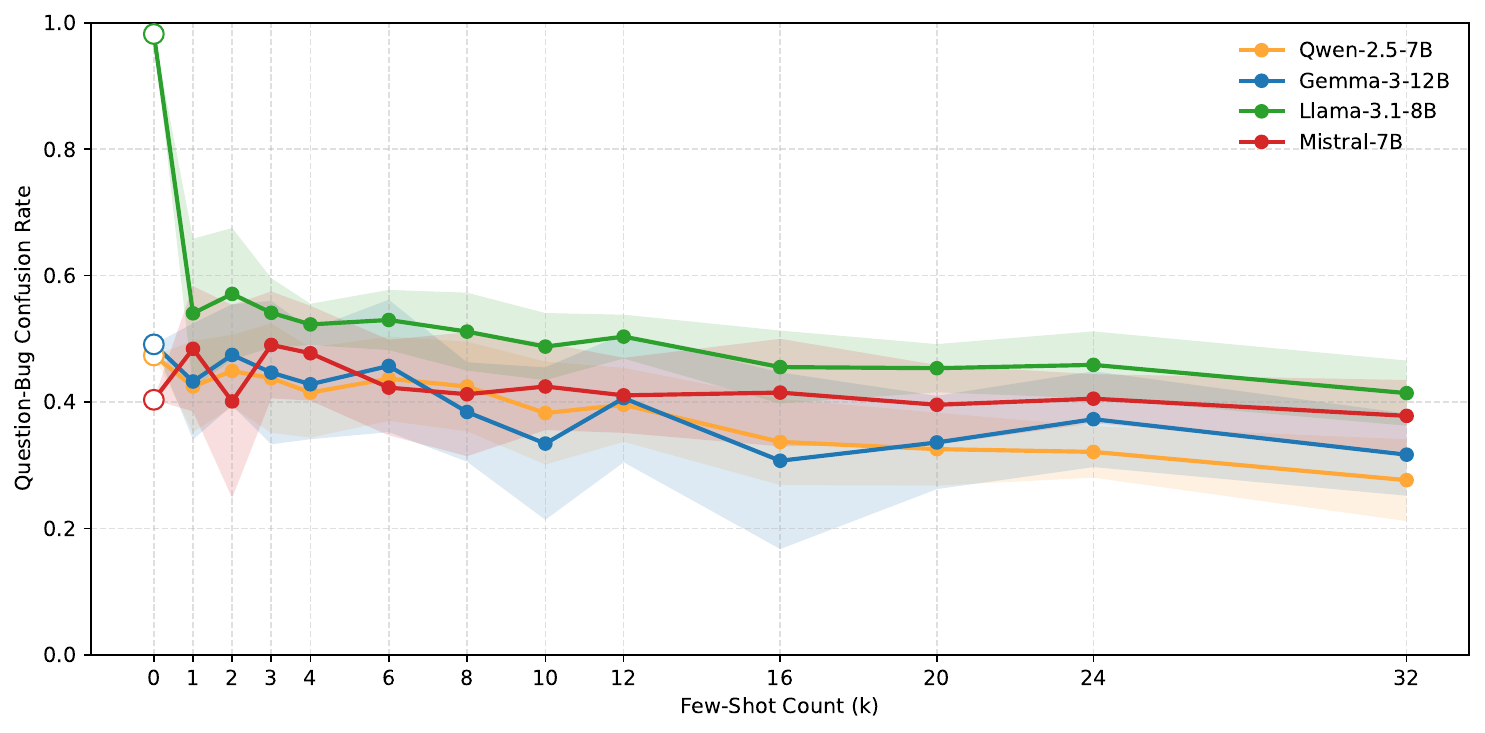}
            \caption{TensorFlow}
        \end{subfigure} &
        \begin{subfigure}{0.31\textwidth}
            \includegraphics[width=\linewidth]{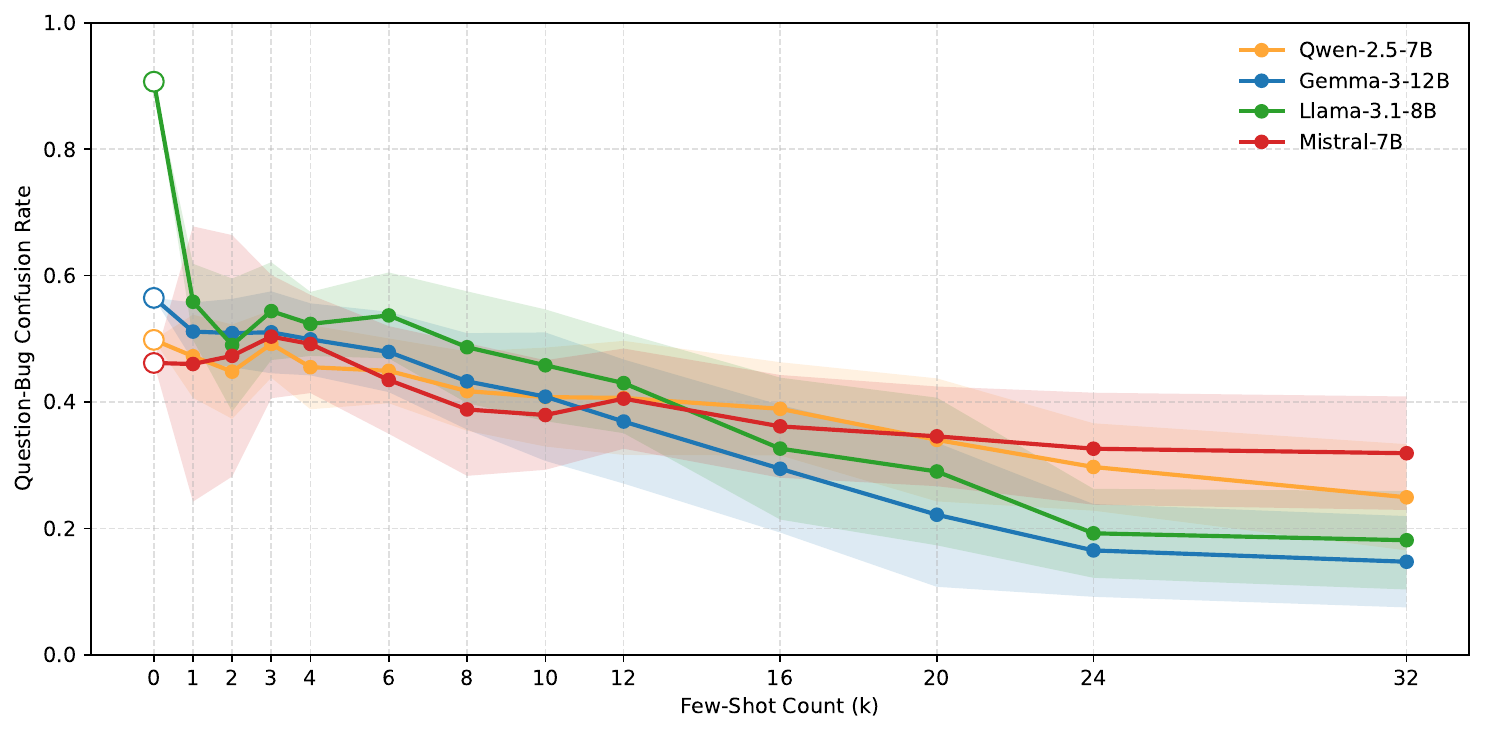}
            \caption{VS Code}
        \end{subfigure} &
        {}
    \end{tabular}

    \caption{Question to Bug confusion rate of LLMs of 5 GitHub projects vs few-shot count}
    \label{fig:q_b_confusion_vs_k_per_repo}
\end{figure*}

\textbf{Finding \#1.4: Adding few-shot examples reduces the confusion between bug and question issues, but this effect fluctuates as the number of few-shot examples increases.} To better understand how few-shot examples influence LLMs' behaviour, we analyze the rate at which issues labeled as question are misclassified as bug across different few-shot counts. Figure \ref{fig:q_b_confusion_vs_k_per_repo}, shows the evolution of the question to bug confusion rate as the number of few-shot examples increases. Across repositories and models, the confusion rate is consistently higher in the zero-shot setting. When few-shot examples are added, the confusion rate decreases across most repository-model pairs. However, the confusion rate does not decrease monotonically as the number of few-shot examples increases. After the reduction obtained with the early few-shot examples, the confusion generally stabilizes and sometimes fluctuates across the values of k. In many configurations, most of the reduction occurs when moving from zero-shot setting to the first few-shot examples, while more examples only provide limited improvements.

Overall, these results indicate that few-shot examples help clarify the distinction between bug and question issues, which reduces the dominant classification error identified in Finding \#1.3.

\begin{figure*}[t!]
    \centering
    \setlength{\tabcolsep}{10pt}
    \renewcommand{\arraystretch}{1.1}

    \begin{tabular}{cc}
        \begin{subfigure}{0.45\textwidth}
            \includegraphics[width=\linewidth]{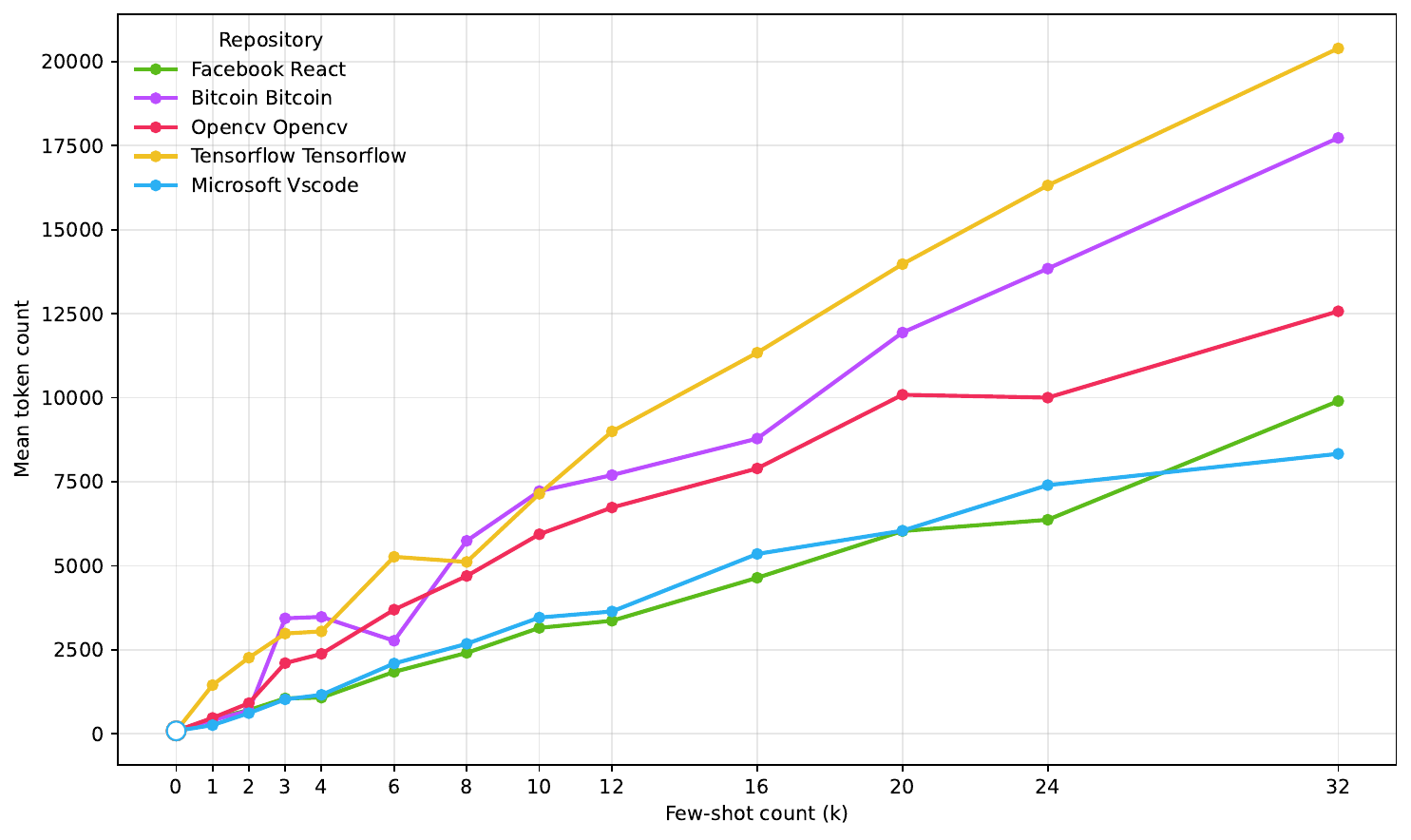}
            \caption{Gemma-3-12b}
        \end{subfigure} &
        \begin{subfigure}{0.45\textwidth}
            \includegraphics[width=\linewidth]{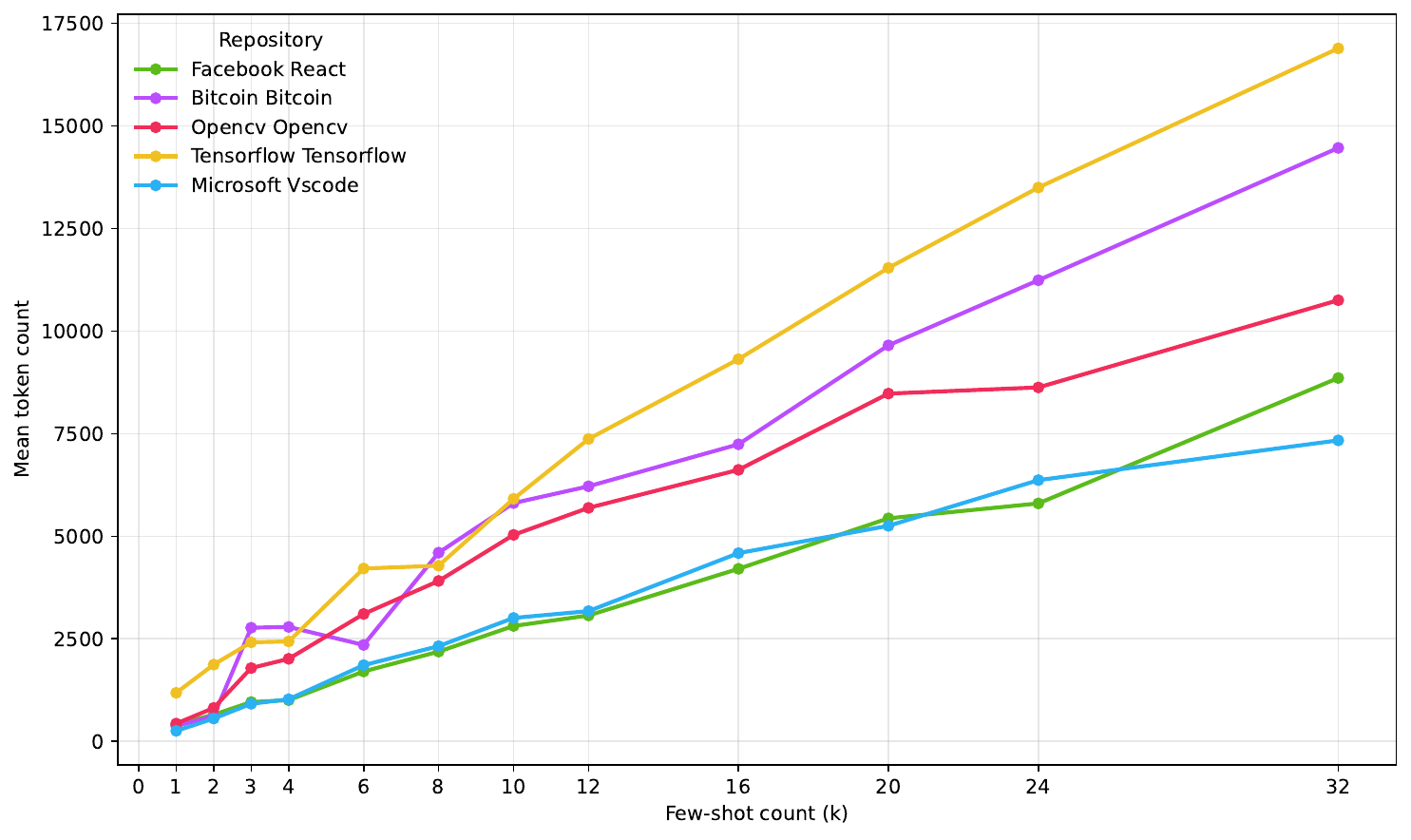}
            \caption{Llama-3.1-8B-Instruct}
        \end{subfigure} \\[1.5ex]

        \begin{subfigure}{0.45\textwidth}
            \includegraphics[width=\linewidth]{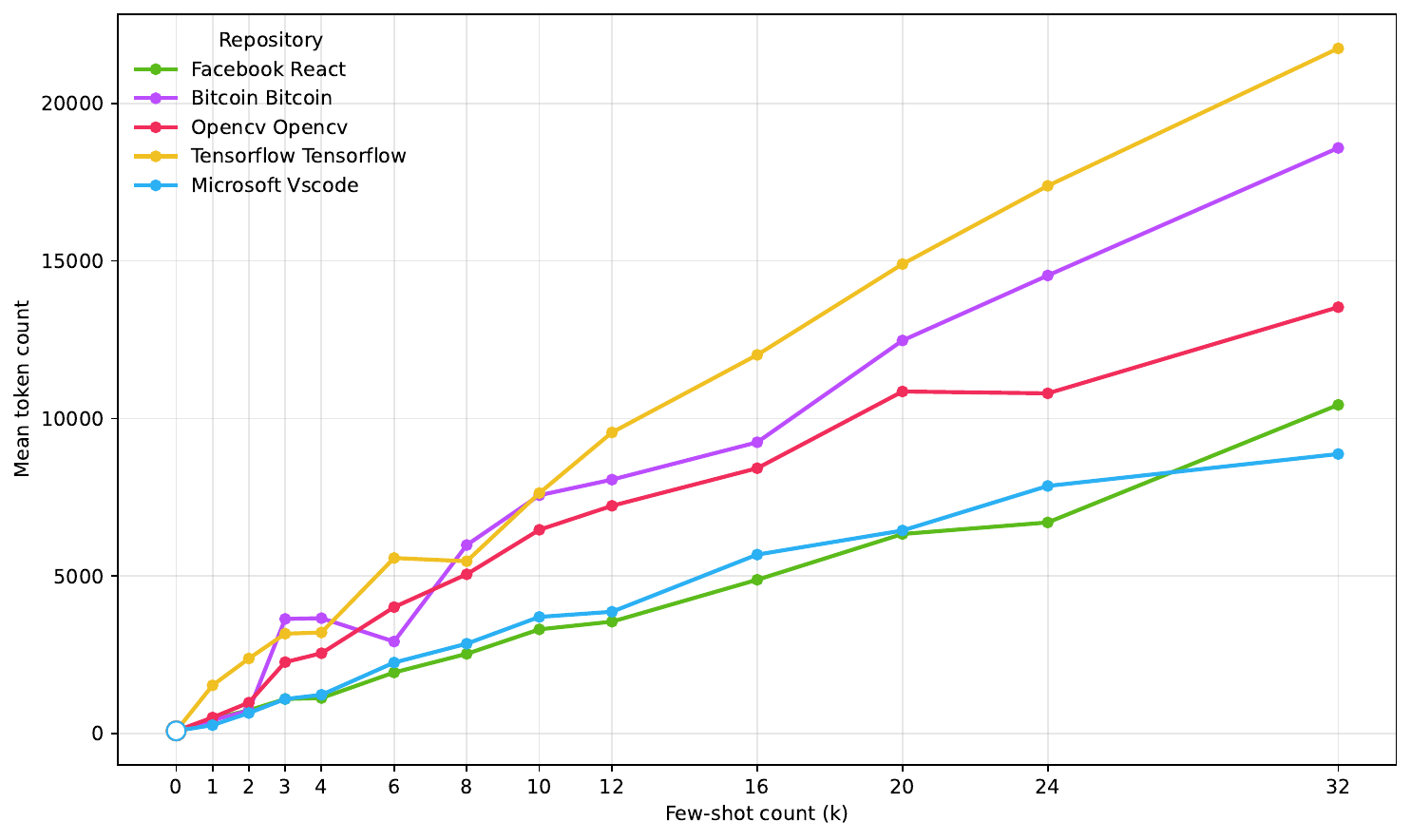}
            \caption{Mistral-7B-Instruct-v0.3}
        \end{subfigure} &
        \begin{subfigure}{0.45\textwidth}
            \includegraphics[width=\linewidth]{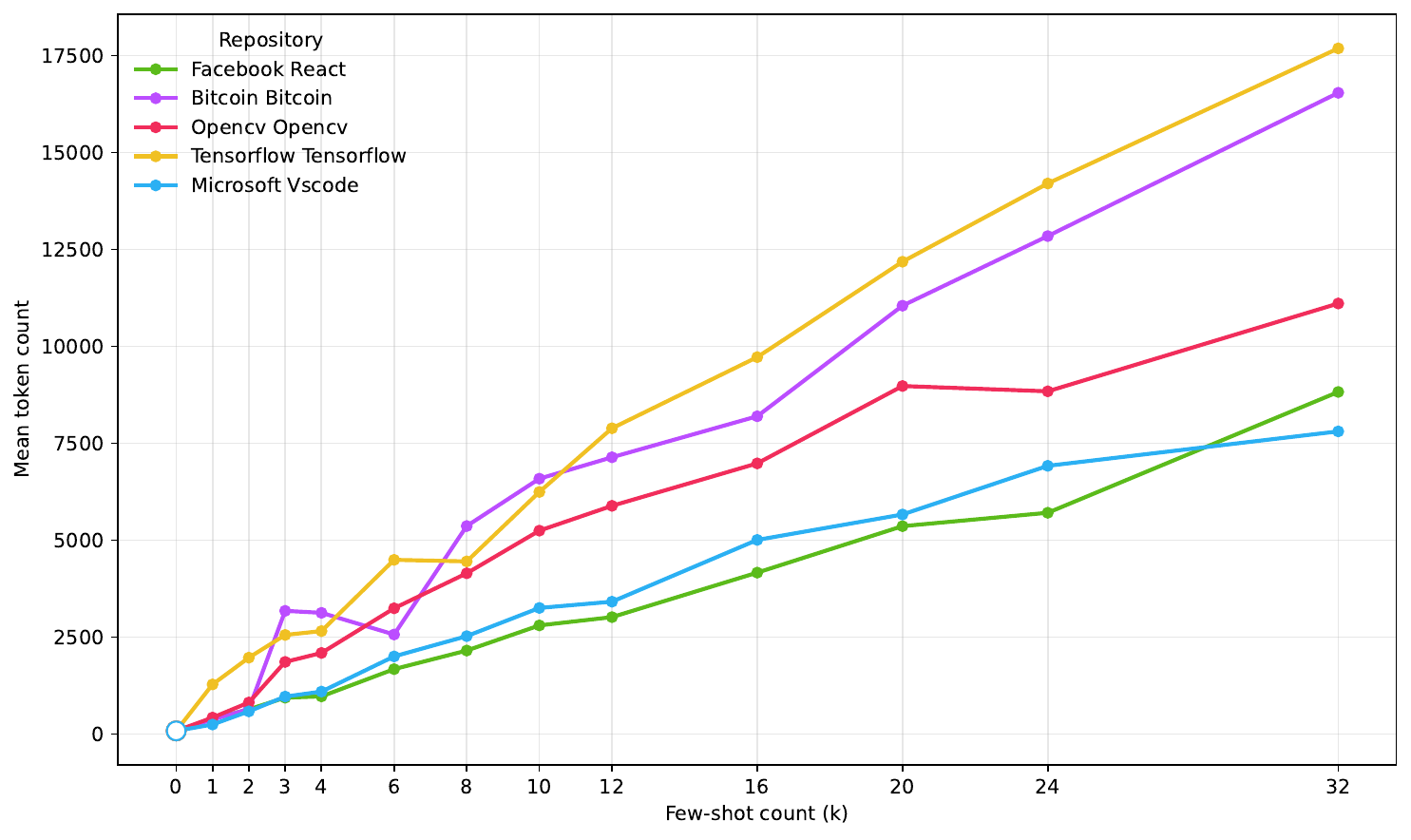}
            \caption{Qwen2.5-7B-Instruct}
        \end{subfigure}
    \end{tabular}

    \caption{Prompt token cost vs few-shot counts across models and projects. Token usage grows rapidly when increasing the number of few-shot examples}
    \label{fig:token_count_few_shot_count}
\end{figure*}

\textbf{Finding \#1.5: Increasing few-shot count yields diminishing returns, leading to significantly higher prompt inference costs with negligible gains in terms of performance, beyond a few-shot count of 8-12.}
While adding more few-shot examples to the prompt might add more task-relevant knowledge to the LLM, it does not always guarantee an improvement in terms of performance, and may introduce redundant few-shot examples, which might lead the model to perform worse. In addition, increasing the number of few-shot examples, yield significantly higher token costs. Figure \ref{fig:token_count_few_shot_count} shows that token usage increases rapidly with the few-shot count.

\begin{figure*}[t!]
    \centering
    \setlength{\tabcolsep}{10pt}
    \renewcommand{\arraystretch}{1.1}

    \begin{tabular}{cc}
        \begin{subfigure}{0.45\textwidth}
            \includegraphics[width=\linewidth]{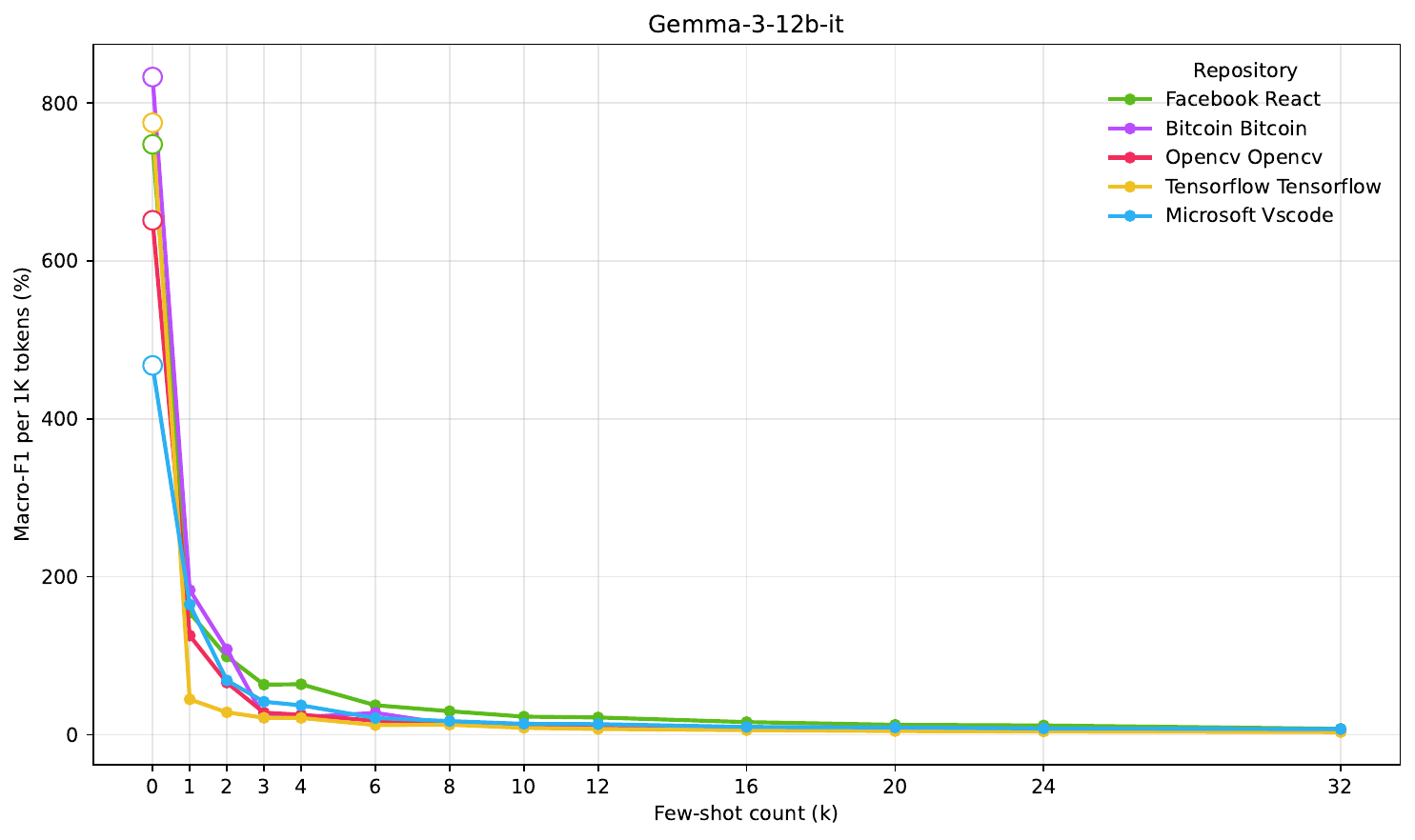}
            \caption{Gemma-3-12b}
        \end{subfigure} &
        \begin{subfigure}{0.45\textwidth}
            \includegraphics[width=\linewidth]{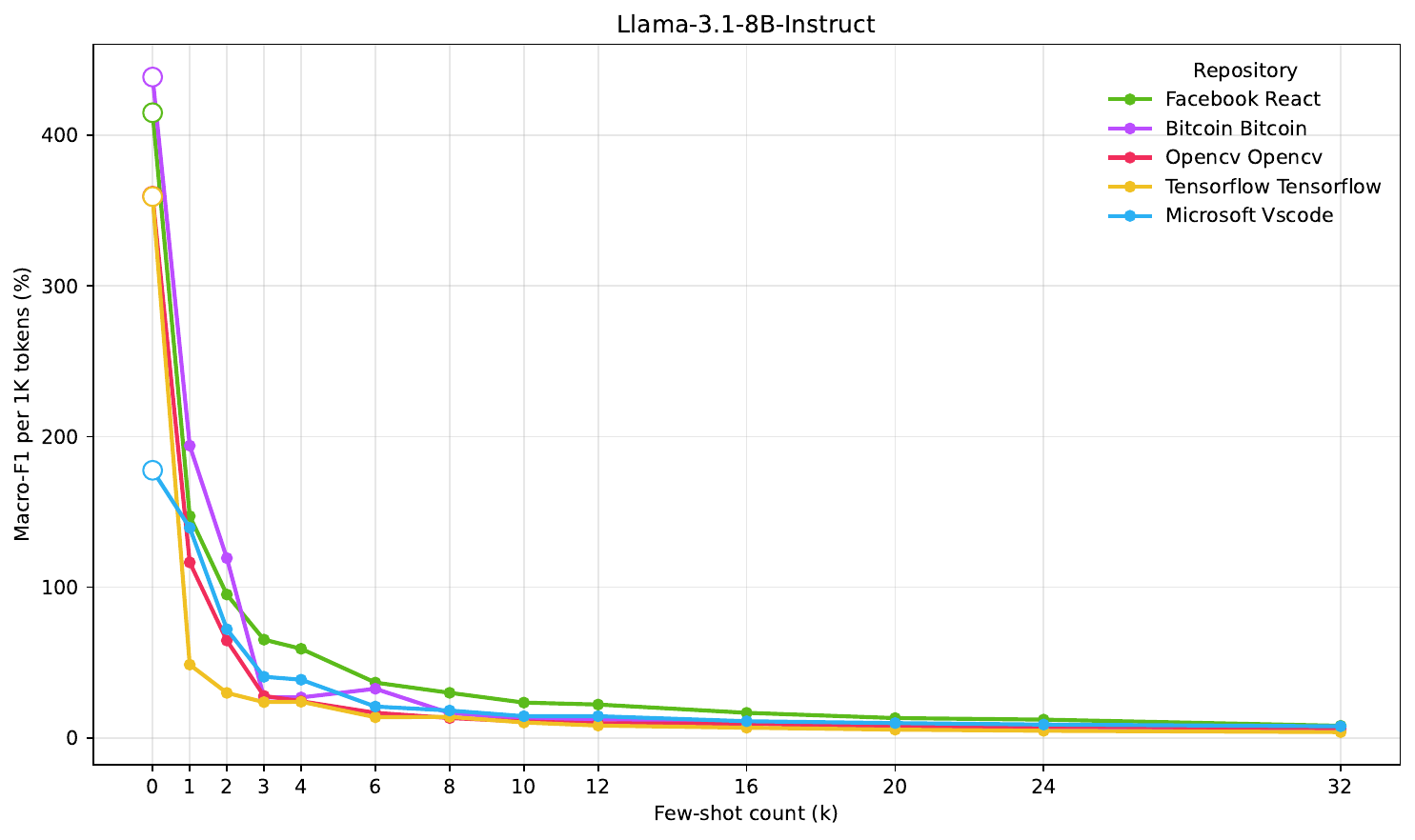}
            \caption{Llama-3.1-8B-Instruct}
        \end{subfigure} \\[1.5ex]

        \begin{subfigure}{0.45\textwidth}
            \includegraphics[width=\linewidth]{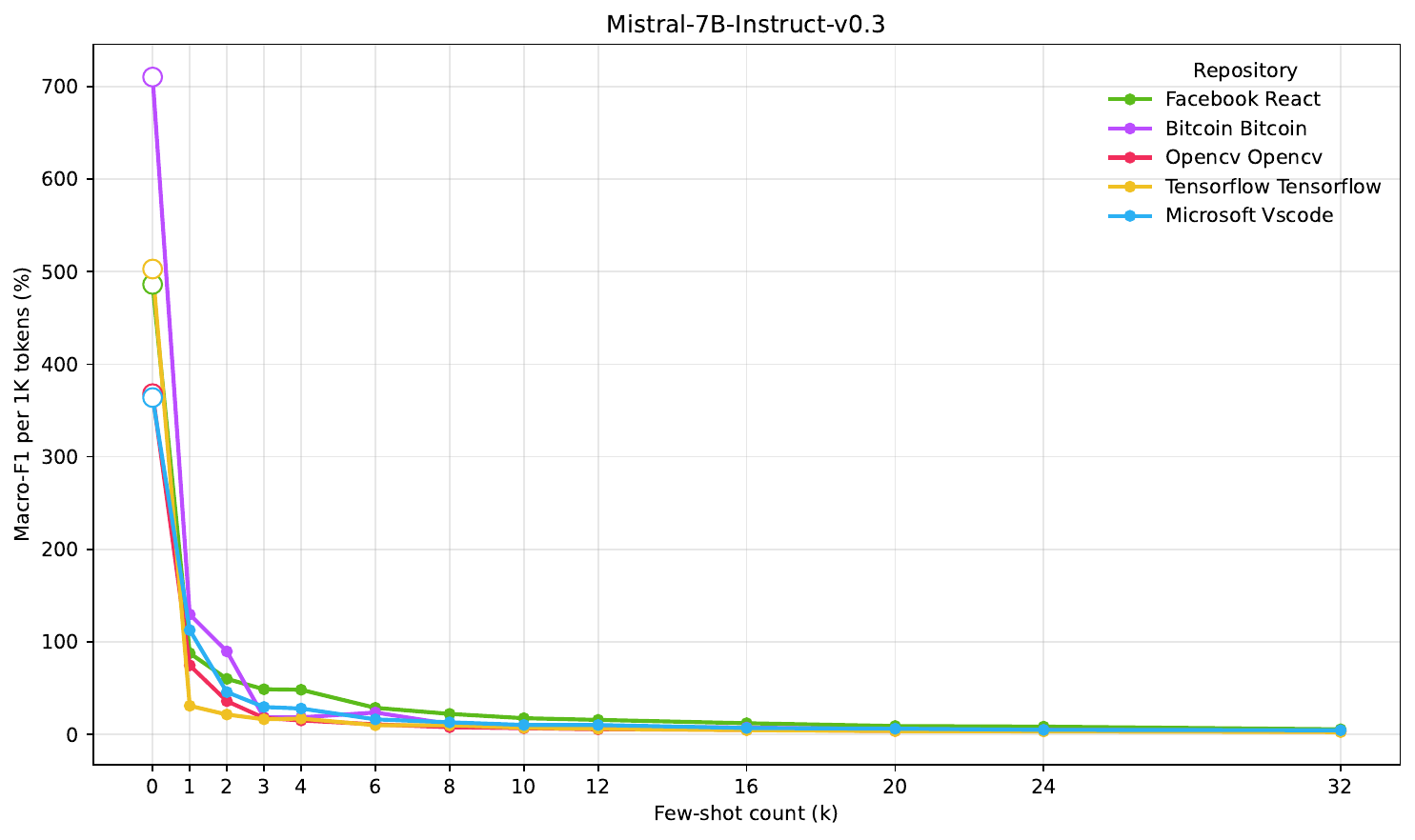}
            \caption{Mistral-7B-Instruct-v0.3}
        \end{subfigure} &
        \begin{subfigure}{0.45\textwidth}
            \includegraphics[width=\linewidth]{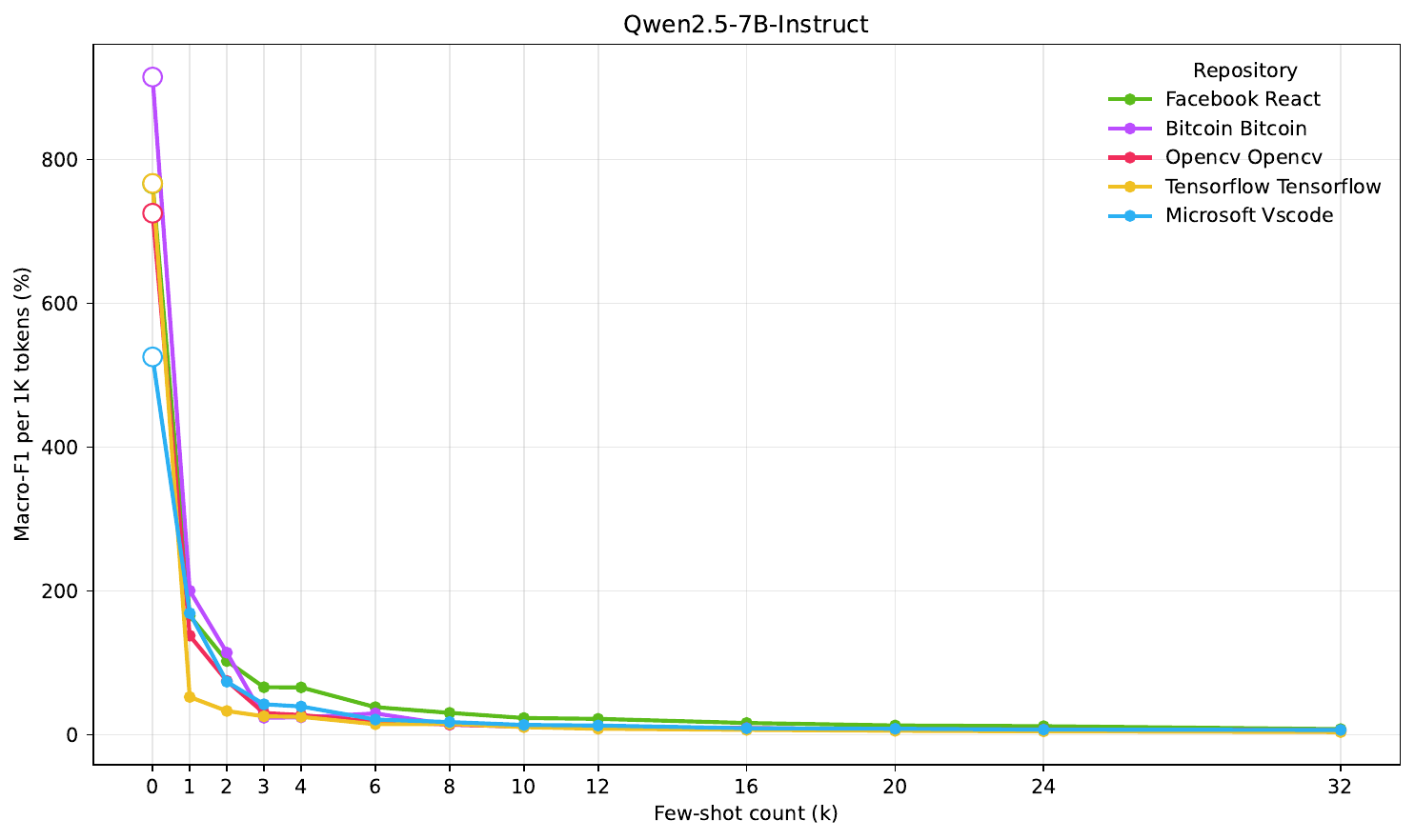}
            \caption{Qwen2.5-7B-Instruct}
        \end{subfigure}
    \end{tabular}

    \caption{Prompt performance-cost across few-shot counts. Increasing few-shot count leads to declining performance per token across all repositories, illustrating diminishing returns in few-shot prompting}
    \label{fig:macro_f1_per_1k_token_fs_count}
\end{figure*}

Figure \ref{fig:macro_f1_per_1k_token_fs_count}, reports the F1 per 1K tokens, which allows to assess the gained value relative to prompt size (measured in tokens). This is crucial for resource-constrained deployments or when using commercial APIs, where inference cost scales with token usage. Results show a consistent decrease in performance per 1K tokens, as we increase few-shot count. For most repositories, the classification performance-cost efficiency, drops beyond a few-shot count of 8-12 few-shots.

\subsection{RQ2: What is the impact of few-shot instances selection on LLMs performance and cost?} %

\underline{\textit{Approach.}}
To assess the impact of the few-shots selected, we use the same approach as RQ1, while isolating the few-shot instances selected from the number of few-shots. To achieve this, we fix the number of few-shots used at k = 8 few-shots, and we assess the impact of selecting different few-shot examples from the $\mathcal{D}_{\text{train}}$ pool on the performance of the LLM, as well as the prompt inference cost in terms of tokens. \revchanges{We examine the performance of two selection strategies, namely the random selection, and similarity-based selection as a heuristic strategy.}
In addition to the Macro-F1 and token cost metrics defined in RQ1, we report two additional metrics:
\begin{enumerate}
    \item The $\Delta\text{Tokens}$ (see Equation \ref{eq:delta-token}) which measures the difference in token usage between the longest and shortest few-shot prompts.
    \begin{equation}
\Delta \text{Tokens} = \text{Tokens}_{\text{max}} - \text{Tokens}_{\text{min}}
\label{eq:delta-token}
\end{equation}
where \( \text{Tokens}_{\text{max}} \) correspond to the number of tokens of the longest prompt and \( \text{Tokens}_{\text{min}} \) correspond to the number of tokens of the shortest prompt.

\item Token Savings (see Equation \ref{eq:token-cost-savings}), measures the reduction in token usage between two prompt configurations: prompt A and prompt B. It measures how many tokens can be saved by choosing a different prompt configuration.
\begin{equation}
\text{Token Savings (\%)} =
\frac{\text{Tokens}_{A} - \text{Tokens}_{B}}
     {\text{Tokens}_{A}}
\times 100
\label{eq:token-cost-savings}
\end{equation}
where \( \text{Tokens}_{\text{A}} \) and \( \text{Tokens}_{\text{B}} \) correspond to the number of tokens of prompt A and prompt B.
\end{enumerate}

\revchanges{To compare the heuristic-based selections to a typical random selection performance and cost, we compute its percentile rank in terms of Macro-F1 and token cost relative to the distribution of the 20 random selections. The performance percentile (see Equation \ref{eq:perf-percentile}) is the proportion of random prompts that similarity-based selection equals or outperforms on Macro-F1.}

\revchanges{
\begin{equation}
\text{Performance Percentile} = 100 \times \frac{n_{\text{worse}} + 0.5 \, n_{\text{tied}}}{n}
\label{eq:perf-percentile}
\end{equation}
}
\revchanges{where $n$ is the number of random prompts ($n = 20$), $n_{\text{worse}}$ is the number of random prompts with Macro-F1 lower than similarity-based selection, and $n_{\text{tied}}$ is the number of prompts with an equal Macro-F1 to similarity-based selection.}

\revchanges{The cost percentile (see Equation \ref{eq:cost-percentile}) is the proportion of random prompts that used more tokens than similarity-based selection.}

\revchanges{
\begin{equation}
\text{Cost Percentile} = 100 \times \frac{n_{\text{more\_tokens}} + 0.5 \, n_{\text{tied}}}{n}
\label{eq:cost-percentile}
\end{equation}
}
\revchanges{where $n_{\text{more\_tokens}}$ is the number of random prompts with token count higher than similarity-based selection.}

\revchanges{For both metrics, a percentile of 100 means that similarity-based selection equals or outperforms all 20 randomly selected prompts, 50 indicates that it was equal to the median random prompt, and 0 means that all 20 random prompts outperformed it.}

\revchanges{To assess the robustness of the observed performance differences given the limited test-set sizes, we conduct a stratified paired bootstrap analysis with 2,000 iterations. For each repository-model, the compared prompts correspond to those achieving the best and worst prompt. These prompts are kept fixed during the bootstrap iterations. In each iteration, we resample test instances with replacement within each ground-truth class, preserving the original class distribution of the repository. We then recompute Macro-F1 for the compared prompts and calculate their signed performance difference. By using the same resampled instances for both prompts, we preserve the paired nature of the comparison. We derive 95\% confidence intervals from the bootstrap distribution of the Macro-F1 differences. A confidence interval that excludes zero indicates that the observed difference is statistically distinguishable from zero at the 5\% level under the bootstrap procedure.}

\underline{\textit{Results.}}

\textbf{Finding \#2.1: Few-shot example selection has a major impact on performance, with of up to 82.9\% with TensorFlow on Mistral-7B.}

Table~\ref{tab:random-selection-k8} reports results for $k=8$, which we select as a representative mid-range value where performance typically stabilizes (cf. RQ1). Even when the number of few-shot examples is fixed, performance varies substantially depending on which examples are selected. Across models and repositories, we observe large performance ranges between the worst and best selections. \revchanges{To assess the robustness of these observed performance differences given the small test sets, we conducted a stratified paired bootstrap analysis with 2,000 iterations. In each iteration, we resampled test instances with replacement while preserving the original class distribution of each repository. For instance, Macro-F1 increased from 0.34 (95\% CI [0.28, 0.39]) to 0.61 (95\% CI [0.54, 0.69]) with Mistral-7B, an improvement of up to 82.9\% on TensorFlow which corresponds to a 0.28 gain (95\% CI [0.20, 0.35]), while Llama-3.1-8B achieves up to 71.6\% improvement on OpenCV, an increase from 0.37 (95\% CI [0.32, 0.43]) to 0.63(95\% CI [0.57, 0.70]), corresponding to an absolute gain of 0.26 (95\% CI [0.20, 0.34]). Overall, the 95\% paired bootstrap CI for the $\Delta$ Macro-F1 exclude zero in 19 out of 20 repository-model configurations, suggesting that the observed differences are generally robust to test instance resampling.}
These results highlight that few-shot example selection is a critical factor, often outweighing the effect of simply increasing the number of examples, and can lead to significant performance gains when properly optimized.

\begin{table*}[t]
  \centering
  \fontsize{7}{8}\selectfont
  \tabcolsep=0.1cm
  \caption{\revchanges{Random few-shot selection at $k=8$. $\Delta F1$ denotes the absolute difference between the maximum and minimum observed F1 across the 20 random trials, while Rel. (\%) denotes this difference relative to the minimum Macro-F1. Best Tokens reports the prompt token count of the highest-performing random trial. Values in brackets report 95\% bootstrap confidence intervals.}}
  \label{tab:random-selection-k8}
  \begin{adjustbox}{max width=\linewidth}
\begin{tabular}{llrrrrrrrr}
    \toprule
    \textbf{Repository} &
    \textbf{Model} &
    \textbf{\revchanges{Min F1 [95\% CI]}} &
    \textbf{\revchanges{Max F1 [95\% CI]}} &
    \textbf{Mean F1} &
    \textbf{Median F1} &
    \textbf{\revchanges{$\Delta$F1 [95\% CI]}} &
    \textbf{Rel. (\%)} &
    \textbf{Best Tokens} &
    \textbf{cl100k} \\
    \midrule

    \multirow{4}{*}{React}
    & Llama-3.1-8B-Instruct
    & 0.55 [0.41, 0.67] & 0.74 [0.59, 0.87]
    & 0.65 & 0.65 & 0.19 [0.06, 0.31]
    & 35.4\% & 1,803 & 1,710  \\

    & Mistral-7B-Instruct-v0.3
    & 0.46 [0.34, 0.59] & 0.63 [0.49, 0.77]
    & 0.56 & 0.57 & 0.17 [0.02, 0.31]
    & 36.7\% & 3,465 & 2,803  \\

    & Qwen2.5-7B-Instruct
    & 0.61 [0.49, 0.73] & 0.75 [0.61, 0.86]
    & 0.66 & 0.66 & 0.14 [0.05, 0.23]
    & 22.3\% & 1,678 & 1,649  \\

    & Gemma-3-12b-it
    & 0.66 [0.51, 0.79] & 0.78 [0.63, 0.89]
    & 0.71 & 0.71 & 0.12 [0.04, 0.21]
    & 18.1\% & 3,459 & 2,854  \\

    \midrule

    \multirow{4}{*}{Bitcoin}
    & Llama-3.1-8B-Instruct
    & 0.69 [0.59, 0.79] & 0.80 [0.70, 0.88]
    & 0.76 & 0.76 & 0.11 [0.01, 0.21]
    & 15.6\% & 5,662 & 5,571  \\

    & Mistral-7B-Instruct-v0.3
    & 0.63 [0.52, 0.72] & 0.71 [0.63, 0.80]
    & 0.67 & 0.67 & 0.09 [0.00, 0.19]
    & 13.9\% & 7,518 & 5,882  \\

    & Qwen2.5-7B-Instruct
    & 0.69 [0.60, 0.78] & 0.81 [0.72, 0.89]
    & 0.77 & 0.77 & 0.12 [0.03, 0.20]
    & 17.0\% & 3,426 & 2,613  \\

    & Gemma-3-12b-it
    & 0.73 [0.62, 0.82] & 0.79 [0.70, 0.88]
    & 0.76 & 0.76 & 0.07 [-0.01, 0.15]
    & 9.1\% & 1,983 & 1,746  \\

    \midrule

    \multirow{4}{*}{OpenCV}
    & Llama-3.1-8B-Instruct
    & 0.37 [0.32, 0.43] & 0.63 [0.57, 0.70]
    & 0.52 & 0.52 & 0.26 [0.20, 0.34]
    & 71.6\% & 1,579 & 1,487  \\

    & Mistral-7B-Instruct-v0.3
    & 0.30 [0.25, 0.34] & 0.49 [0.40, 0.58]
    & 0.39 & 0.38 & 0.20 [0.11, 0.28]
    & 65.9\% & 1,875 & 1,487  \\

    & Qwen2.5-7B-Instruct
    & 0.47 [0.41, 0.54] & 0.71 [0.64, 0.79]
    & 0.59 & 0.59 & 0.24 [0.17, 0.31]
    & 50.5\% & 4,080 & 3,495  \\

    & Gemma-3-12b-it
    & 0.57 [0.51, 0.64] & 0.74 [0.66, 0.81]
    & 0.66 & 0.66 & 0.17 [0.09, 0.25]
    & 29.8\% & 4,455 & 3,495 \\

    \midrule

    \multirow{4}{*}{Tensorflow}
    & Llama-3.1-8B-Instruct
    & 0.50 [0.43, 0.57] & 0.67 [0.59, 0.75]
    & 0.60 & 0.60 & 0.17 [0.10, 0.23]
    & 33.6\% & 4,971 & 4,878  \\

    & Mistral-7B-Instruct-v0.3
    & 0.34 [0.28, 0.39] & 0.61 [0.54, 0.69]
    & 0.54 & 0.56 & 0.28 [0.20, 0.35]
    & 82.9\% & 8,673 & 6,140  \\

    & Qwen2.5-7B-Instruct
    & 0.64 [0.56, 0.71] & 0.72 [0.65, 0.79]
    & 0.68 & 0.68 & 0.08 [0.02, 0.15]
    & 12.9\% & 3,018 & 2,699 \\

    & Gemma-3-12b-it
    & 0.58 [0.49, 0.65] & 0.68 [0.61, 0.76]
    & 0.64 & 0.65 & 0.11 [0.04, 0.18]
    & 18.4\% & 2,530 & 2,092  \\

    \midrule

    \multirow{4}{*}{VS Code}
    & Llama-3.1-8B-Instruct
    & 0.33 [0.30, 0.37] & 0.52 [0.48, 0.56]
    & 0.42 & 0.42 & 0.19 [0.15, 0.22]
    & 56.5\% & 2,980 & 2,889 \\

    & Mistral-7B-Instruct-v0.3
    & 0.28 [0.25, 0.30] & 0.48 [0.43, 0.53]
    & 0.37 & 0.37 & 0.20 [0.16, 0.25]
    & 73.4\% & 3,900 & 2,949  \\

    & Qwen2.5-7B-Instruct
    & 0.38 [0.35, 0.41] & 0.51 [0.48, 0.55]
    & 0.45 & 0.45 & 0.13 [0.10, 0.16]
    & 34.6\% & 7,002 & 5,966  \\

    & Gemma-3-12b-it
    & 0.38 [0.35, 0.42] & 0.51 [0.47, 0.55]
    & 0.46 & 0.47 & 0.12 [0.10, 0.16]
    & 32.6\% & 3,433 & 2,889 \\

    \bottomrule
  \end{tabular}
\end{adjustbox}
\end{table*}

\begin{figure*}[t!]
    \centering
    \begin{subfigure}{0.9\textwidth}
    \includegraphics[width=\linewidth]{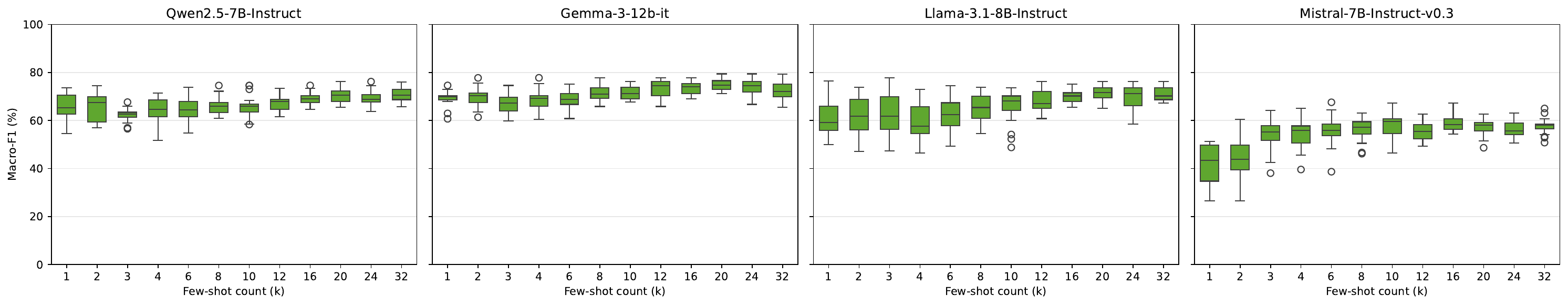}
        \caption{Facebook React}
    \end{subfigure}

    \vspace{1.5ex}

    \begin{subfigure}{0.9\textwidth}
        \includegraphics[width=\linewidth]{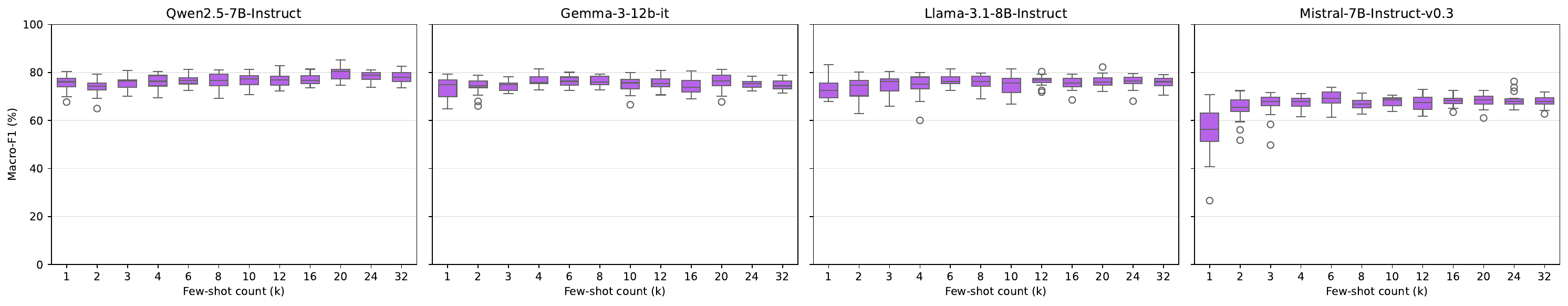}
        \caption{Bitcoin}
    \end{subfigure}

    \vspace{1.5ex}

    \begin{subfigure}{0.9\textwidth}
        \includegraphics[width=\linewidth]{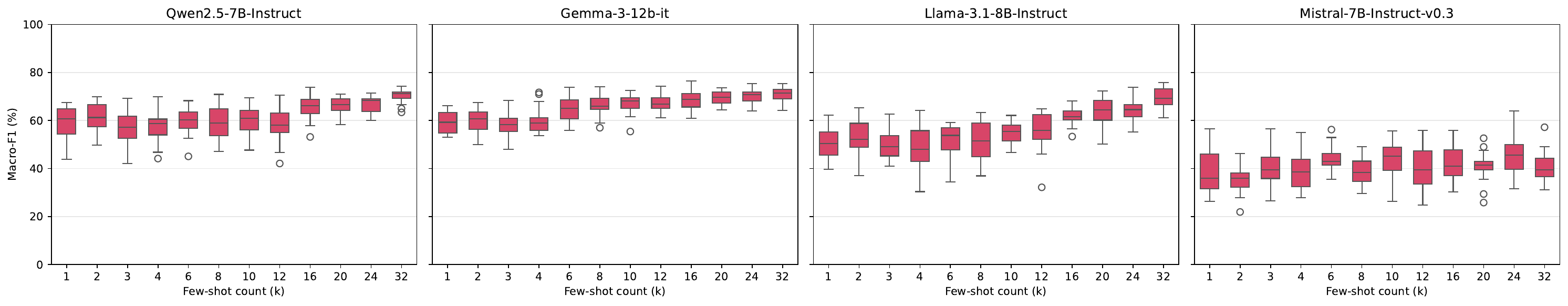}
        \caption{OpenCV}
    \end{subfigure}

    \vspace{1.5ex}

    \begin{subfigure}{0.9\textwidth}
        \includegraphics[width=\linewidth]{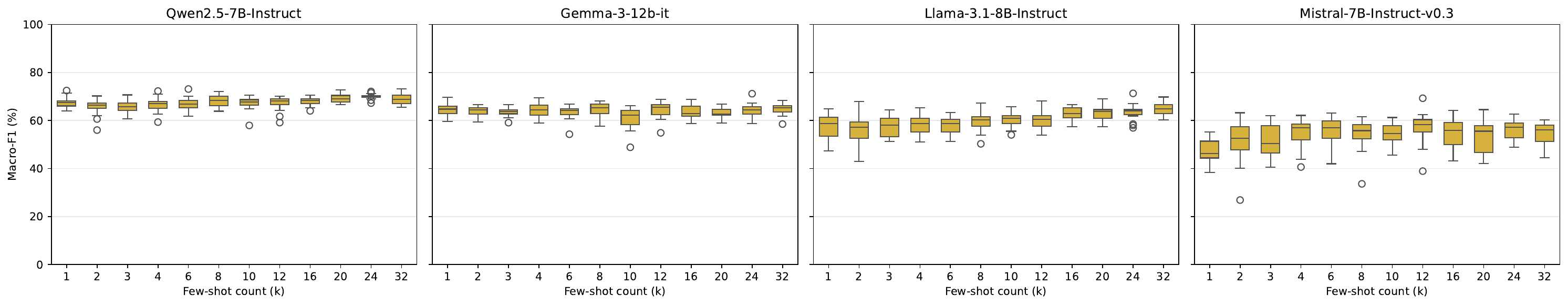}
        \caption{TensorFlow}
    \end{subfigure}
    \vspace{1.5ex}

    \begin{subfigure}{0.9\textwidth}
        \includegraphics[width=\linewidth]{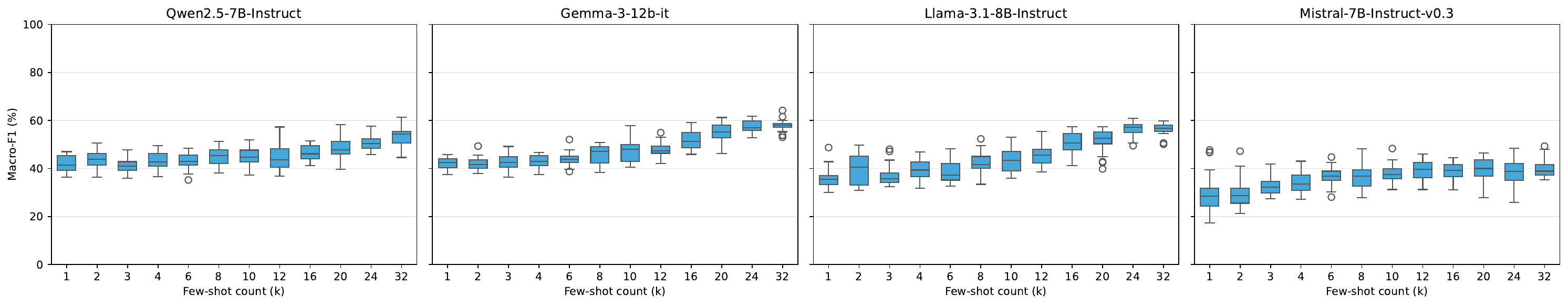}
        \caption{VS Code}
    \end{subfigure}

    \caption{Macro-F1 distribution over 20 random samples across different few-shot counts}
    \label{fig:macro_f1_dist}
\end{figure*}

Figure ~\ref{fig:macro_f1_dist} illustrates this variability further, across different few-shot numbers for each project and model. The results show that for a fixed number of few-shot examples, performance still varies depending on which instances are selected. This indicates that few-shot selection alone can lead to large differences in model performance, even when few-shot number is fixed. This impact remains the same across different values of $k$. While higher values of $k$ can improve median performance, they do not consistently reduce variability. For example, models such as Llama-3.1-8B on OpenCV, TensorFlow, and Bitcoin the spread between low and high-performing selections remains large even at higher $k$ values, reinforcing that selection effects persist regardless of prompt size.  In contrast, models such as Qwen2.5-7B and Gemma-3-12B exhibit more stable distributions with narrower interquartile ranges, indicating lower sensitivity to example selection. This suggests that robustness to few-shot variability is model-dependent. Hence, the choice of few-shot examples is a critical factor that can lead to substantial performance differences, often outweighing the effect of increasing the number of examples alone. These results highlight the importance of carefully selecting or optimizing few-shot examples, particularly for more sensitive models such as Llama and Mistral. Further, for deployment scenarios requiring stable performance, selecting models with lower variance across few-shot configurations may be preferable.

\textbf{Finding \#2.2: Even when achieving the same performance with the same few-shot count, prompt configurations can exhibit large variability in token usage, leading to substantial inference cost differences.}

As shown in Table~\ref{tab:token-range-random-selection-sim_k_sim_fs_sim_f1}, multiple prompt configurations that achieve identical classification performance with the same number of few-shot examples can still differ significantly in token usage. This indicates that prompt inference cost is highly sensitive to the specific examples selected, even when performance is held constant. For instance, on Bitcoin using Qwen2.5-7B, prompts achieving an F1-score of 0.81 with 20 few-shot examples range from 6,540 to 16,324 tokens, resulting in a difference of 9,784 tokens (up to 62.2\% savings). Similarly, Llama-3.1-8B on OpenCV exhibits a variation of 1,597 tokens (from 1,101 to 2,698 tokens), corresponding to 60\% savings, while on TensorFlow with Qwen2.5-7B, token usage varies by 6,254 tokens (47\% savings) for prompts achieving the same performance.

These results show that few-shot example selection impacts not only performance but also inference cost. %
Carefully selecting more efficient example combinations can substantially reduce token usage, by up to 62.2\% in our experiments, without sacrificing performance. This finding reveals the importance of cost-aware few-shot selection strategies. %

\begin{table*}[t]
    \centering
    \caption{\revchanges{Token variability across prompts with identical Macro-F1 and few-shot count, computed per repository and model. $k$ denotes the number of few-shot examples, Min and Max denote the minimum and maximum prompt token counts observed for the same F1 and $k$, and $\Delta$ denotes their difference in tokens. Savings corresponds to relative token cost reduction obtained by using the shortest prompt (Min) instead of the longest prompt (Max). Savings percentages are consistent across both tokenizers, confirming that the reported variability reflects genuine differences in prompt content.}}
    \fontsize{8}{9}\selectfont
  \tabcolsep=0.1cm
    \label{tab:token-range-random-selection-sim_k_sim_fs_sim_f1}
        \begin{adjustbox}{max width=\linewidth}
\begin{tabular}{llcc  ccc c  ccc c}
            \toprule
            & & & & \multicolumn{4}{c}{\textbf{Native Tokens}} & \multicolumn{4}{c}{\textbf{cl100k Tokens}} \\
            \cmidrule(lr){5-8} \cmidrule(lr){9-12}
            \textbf{Repository} & \textbf{Model} & \textbf{F1} & \textbf{$k$} & \textbf{Min} & \textbf{Max} & $\Delta$ & \textbf{Savings} & \textbf{Min} & \textbf{Max} & $\Delta$ & \textbf{Savings} \\
            \midrule
            \multirow{4}{*}{React} & Llama-3.1-8B-Instruct & 0.76 & 24 & 5,181 & 6,461 & 1,280 & 19.8\% & 4,929 & 6,208 & 1,279 & 20.6\% \\
             & Mistral-7B-Instruct-v0.3 & 0.61 & 24 & 6,011 & 6,130 & 119 & 1.9\% & 4,968 & 5,073 & 105 & 2.1\% \\
             & Qwen2.5-7B-Instruct & 0.75 & 10 & 1,800 & 2,352 & 552 & 23.5\% & 1,753 & 2,286 & 533 & 23.3\% \\
             & Gemma-3-12b-it & 0.78 & 20 & 5,622 & 8,240 & 2,618 & 31.8\% & 4,953 & 6,998 & 2,045 & 29.2\% \\
            \midrule
            \multirow{4}{*}{Bitcoin} & Llama-3.1-8B-Instruct & 0.80 & 4 & 1,145 & 1,484 & 339 & 22.8\% & 1,092 & 1,431 & 339 & 23.7\% \\
             & Mistral-7B-Instruct-v0.3 & 0.70 & 10 & 10,541 & 10,616 & 75 & 0.7\% & 7,577 & 7,922 & 345 & 4.4\% \\
             & Qwen2.5-7B-Instruct & 0.81 & 20 & 6,540 & 16,324 & 9,784 & 59.9\% & 5,645 & 14,950 & 9,305 & 62.2\% \\
             & Gemma-3-12b-it & 0.80 & 6 & 1,481 & 1,805 & 324 & 18.0\% & 1,286 & 1,505 & 219 & 14.6\% \\
            \midrule
            \multirow{4}{*}{OpenCV} & Llama-3.1-8B-Instruct & 0.45 & 3 & 1,101 & 2,698 & 1,597 & 59.2\% & 1,058 & 2,655 & 1,597 & 60.2\% \\
             & Mistral-7B-Instruct-v0.3 & 0.41 & 20 & 13,288 & 13,614 & 326 & 2.4\% & 10,063 & 10,647 & 584 & 5.5\% \\
             & Qwen2.5-7B-Instruct & 0.71 & 32 & 10,946 & 12,023 & 1,077 & 9.0\% & 10,243 & 11,479 & 1,236 & 10.8\% \\
             & Gemma-3-12b-it & 0.70 & 24 & 10,280 & 12,640 & 2,360 & 18.7\% & 8,753 & 10,535 & 1,782 & 16.9\% \\
            \midrule
            \multirow{4}{*}{TensorFlow} & Llama-3.1-8B-Instruct & 0.64 & 32 & 14,882 & 16,535 & 1,653 & 10.0\% & 14,550 & 16,206 & 1,656 & 10.2\% \\
             & Mistral-7B-Instruct-v0.3 & 0.61 & 12 & 8,706 & 13,805 & 5,099 & 36.9\% & 6,896 & 10,345 & 3,449 & 33.3\% \\
             & Qwen2.5-7B-Instruct & 0.70 & 10 & 7,143 & 13,397 & 6,254 & 46.7\% & 6,594 & 12,200 & 5,606 & 46.0\% \\
             & Gemma-3-12b-it & 0.66 & 32 & 22,664 & 23,914 & 1,250 & 5.2\% & 17,940 & 19,120 & 1,180 & 6.2\% \\
            \midrule
            \multirow{4}{*}{VsCode} & Llama-3.1-8B-Instruct & 0.58 & 32 & 5,518 & 7,692 & 2,174 & 28.3\% & 5,188 & 7,473 & 2,285 & 30.6\% \\
             & Mistral-7B-Instruct-v0.3 & 0.40 & 20 & 5,906 & 5,989 & 83 & 1.4\% & 4,451 & 4,723 & 272 & 5.8\% \\
             & Qwen2.5-7B-Instruct & 0.61 & 32 & 6,367 & 9,234 & 2,867 & 31.0\% & 5,834 & 8,312 & 2,478 & 29.8\% \\
             & Gemma-3-12b-it & 0.59 & 20 & 5,606 & 7,893 & 2,287 & 29.0\% & 4,723 & 6,302 & 1,579 & 25.1\% \\
            \bottomrule
        \end{tabular}
\end{adjustbox}
\end{table*}

\begin{figure*}[htbp]
    \centering

    \begin{subfigure}[t]{0.49\textwidth}
        \centering
        \includegraphics[
            width=\linewidth
        ]{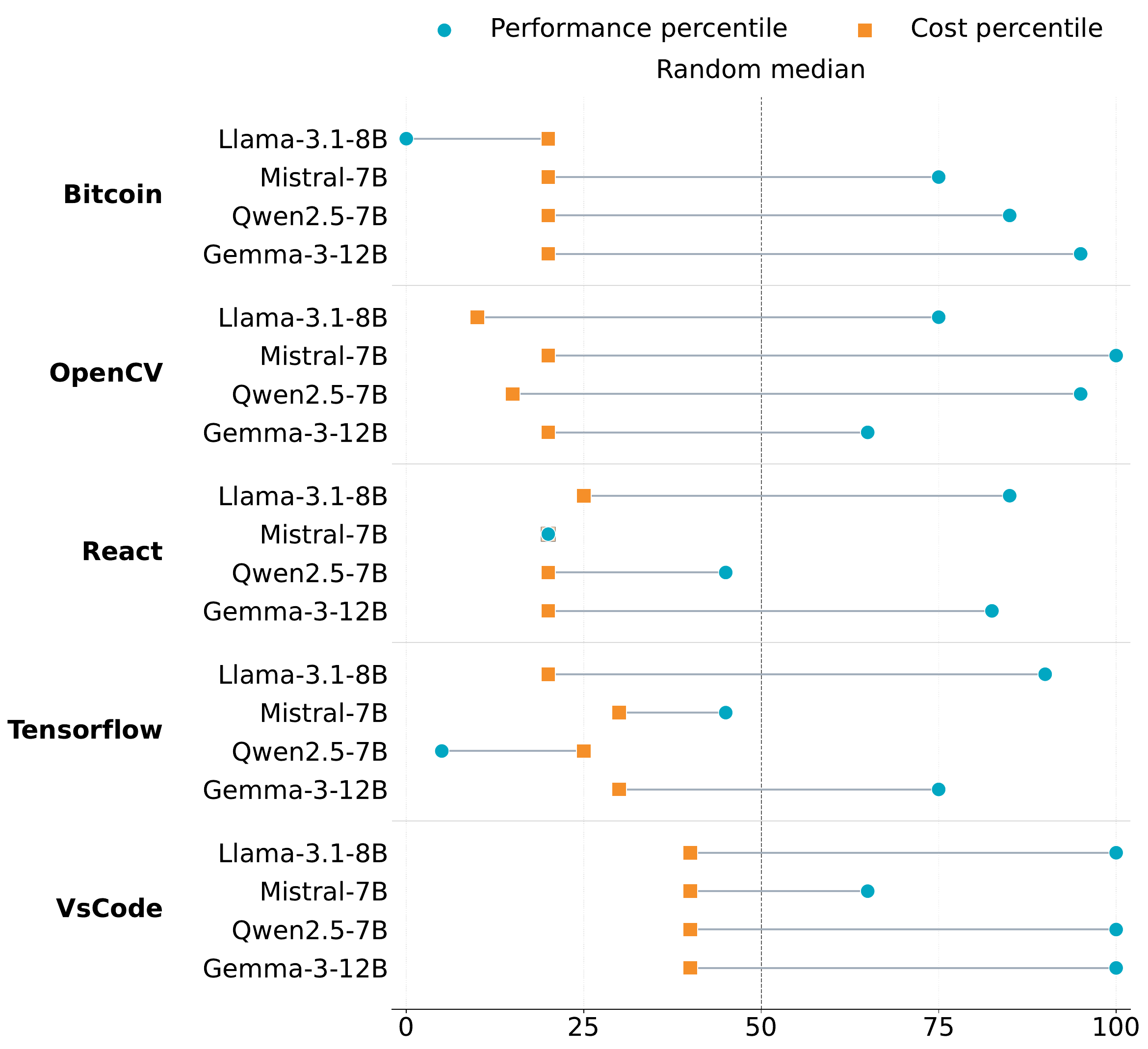}
        \caption{Similarity-based selection}
        \label{fig:percentile-rank-sim-rand}
    \end{subfigure}
    \hfill
    \begin{subfigure}[t]{0.49\textwidth}
        \centering
        \includegraphics[
            width=\linewidth
        ]{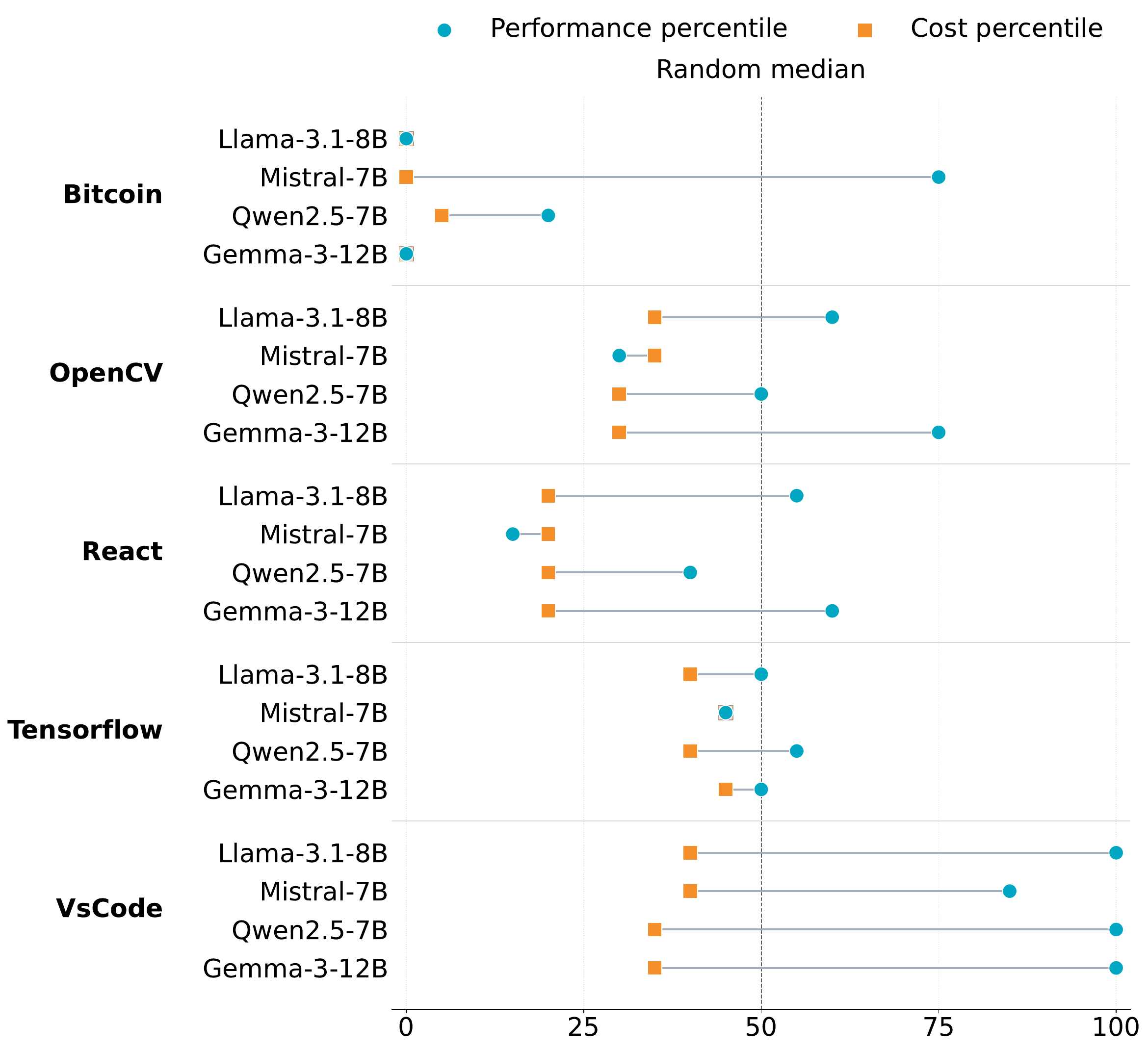}
        \caption{Diversity-based selection}
        \label{fig:percentile-rank-div-rand}
    \end{subfigure}

    \caption{\revchanges{Performance and token cost percentile ranks of similarity-based and diversity-based few-shot selection relative to the distributions of 20 random selection prompts at $k=8$.}}
    \label{fig:percentile-rank-selection-strategies}
\end{figure*}

\revchanges{\textbf{Finding \#2.3: Similarity-based and diversity-based selection rank better in terms of performance than the median random selection prompt in 15 out of 20 cases and in 10 out of 20 cases respectively with 3 ties for diversity-based selection. However, they both yield higher token costs than the median random prompt in all 20 cases.} To assess the performance of heuristic-based selection relative to random selection, we position the similarity-based and diversity-based selection prompts within the distribution of the 20 randomly selected prompts at $k = 8$. This percentile-based analysis allows us to assess how a single heuristic-selected prompt compares with the random selection distribution, rather than comparing it directly against the best result obtained through 20 random trials. As shown in Figure~\ref{fig:percentile-rank-sim-rand}, similarity-based selection ranks better than the median random selection in terms of performance in 15 out of 20 cases (75\%). Diversity-based selection outperforms the median random prompt in 10 out of 20 cases (50\%) with 3 ties as shown in Figure~\ref{fig:percentile-rank-div-rand}. This indicates that a similarity-based heuristic can identify more performing prompts than random selection in most cases, while diversity-based selection in this case has a more limited advantage.}

\revchanges{However, both selection strategies do not identify the highest performing prompt within the selection space. To investigate this, we conduct a complementary analysis comparing each heuristic-based selected prompt against the best-performing prompt among the 20 random trials. As shown in Table~\ref{tab:random-selection-k8} and Table~\ref{tab:similarity-diversity}, across projects and models at $k = 8$, the best-performing random selection achieves higher performance in 16 out of 20 cases (80\%) against similarity-based selection, and diversity-based selection in 17 out of 20 cases (85\%). This indicates that exploring multiple random selections frequently leads to discovering better-performing prompts than relying solely on heuristic-based selection.}

\revchanges{In terms of inference cost, we observe the opposite pattern for the cost percentile where both similarity-based and diversity-based selection costs more than random selection in 20 cases.}

\revchanges{We further examine the 16 cases where the best-performing random selection achieves higher performance than the similarity-based selection and compare its token usage against the mean token usage of similarity-based selection. Using each model's native tokenizer, the best-performing random prompt is also cheaper than similarity-based selection in 12 out of these 16 cases (75\%), meaning random selection simultaneously achieves better performance and lower inference cost. In the remaining cases, random selection achieves better performance but at a higher token cost than similarity-based selection.}

\revchanges{Since native token counts are not directly comparable across models due to differences in tokenizer vocabulary size, we verify this finding using the shared tiktoken cl100k\_base reference tokenizer. Under tiktoken cl100k\_base normalization, the pattern observed is the same: random selection is cheaper in 12 out of 16 cases (75\%). This further validates that the cost advantage of random selection is a genuine property of the selected examples.}

\revchanges{A similar pattern is observed for the diversity-based selection where random selection is cheaper in 13 out of 17 cases (76\%) using each model’s native tokenizer and 12 out of 17 (70\%) cases using the shared tiktoken cl100k\_base.}

\revchanges{These comparisons are based on unrounded Macro-F1 values. The values reported in the tables are rounded to two decimal places.}

\revchanges{These findings show that heuristic-based selection outperforms a typical random selection prompt in terms of performance, but it yields more costly prompts in terms of input tokens. Moreover, with a small random exploration of the selection space, we were able to identify prompt configurations that both achieved a high performance with lower token costs. Therefore, heuristic-based selection does not fully address the variability introduced by few-shot selection, suggesting that more advanced cost-aware strategies that explicitly optimize for both classification performance and inference cost are simultaneously needed.}

\begin{table*}[t]
  \centering
  \fontsize{8}{9}\selectfont
  \tabcolsep=0.10cm
  \caption{\revchanges{Similarity-based vs.\ Diversity-based
  few-shot selection at $k=8$. For similarity-based selection,
  token counts reflect the mean across all test instances.
  For diversity-based selection, token counts reflect the
  selected prompt length. Token counts are reported using
  both each model's native tokenizer and the shared
  cl100k\_base tokenizer.}}
  \label{tab:similarity-diversity}

  \begin{adjustbox}{max width=\linewidth}
\begin{tabular}{llrrr|rrr}
    \toprule
    & &
    \multicolumn{3}{c|}{\textbf{Similarity}} &
    \multicolumn{3}{c}{\textbf{Diversity}} \\

    \textbf{Repository} &
    \textbf{Model} &
    \textbf{Macro-F1} &
    \textbf{Tokens} &
    \textbf{cl100k} &
    \textbf{Macro-F1} &
    \textbf{Tokens} &
    \textbf{cl100k} \\

    \midrule
    \multirow{4}{*}{React}
    & Llama-3.1-8B-Instruct
    & 0.72 & 2,589 & 2,589
    & 0.66 & 2,789 & 2,696 \\

    & Mistral-7B-Instruct-v0.3
    & 0.53 & 3,218 & 2,589
    & 0.51 & 3,141 & 2,696 \\

    & Qwen2.5-7B-Instruct
    & 0.66 & 2,720 & 2,589
    & 0.65 & 2,813 & 2,696 \\

    & Gemma-3-12b-it
    & 0.75 & 3,062 & 2,589
    & 0.72 & 3,172 & 2,696 \\

    \midrule

    \multirow{4}{*}{Bitcoin}
    & Llama-3.1-8B-Instruct
    & 0.67 & 7,362 & 7,363
    & 0.60 & 14,438 & 14,345 \\

    & Mistral-7B-Instruct-v0.3
    & 0.68 & 8,675 & 6,467
    & 0.69 & 18,909 & 14,345 \\

    & Qwen2.5-7B-Instruct
    & 0.80 & 7,539 & 6,467
    & 0.74 & 16,633 & 14,345 \\

    & Gemma-3-12b-it
    & 0.79 & 8,250 & 6,467
    & 0.65 & 18,129 & 14,345 \\

    \midrule

    \multirow{4}{*}{OpenCV}
    & Llama-3.1-8B-Instruct
    & 0.60 & 6,939 & 6,949
    & 0.55 & 4,626 & 4,546 \\

    & Mistral-7B-Instruct-v0.3
    & 0.52 & 7,222 & 5,452
    & 0.36 & 5,841 & 4,546 \\

    & Qwen2.5-7B-Instruct
    & 0.70 & 6,855 & 6,496
    & 0.58 & 4,934 & 4,546 \\

    & Gemma-3-12b-it
    & 0.68 & 6,821 & 5,625
    & 0.70 & 5,537 & 4,546 \\

    \midrule

    \multirow{4}{*}{TensorFlow}
    & Llama-3.1-8B-Instruct
    & 0.65 & 6,269 & 6,273
    & 0.61 & 4,189 & 4,101 \\

    & Mistral-7B-Instruct-v0.3
    & 0.55 & 7,763 & 5,839
    & 0.55 & 5,169 & 4,101 \\

    & Qwen2.5-7B-Instruct
    & 0.64 & 6,446 & 5,952
    & 0.69 & 4,353 & 4,101 \\

    & Gemma-3-12b-it
    & 0.67 & 7,318 & 5,839
    & 0.65 & 4,958 & 4,101 \\

    \midrule

    \multirow{4}{*}{VS Code}
    & Llama-3.1-8B-Instruct
    & 0.57 & 2,787 & 2,796
    & 0.53 & 2,880 & 2,805 \\

    & Mistral-7B-Instruct-v0.3
    & 0.39 & 3,614 & 2,796
    & 0.45 & 3,520 & 2,805 \\

    & Qwen2.5-7B-Instruct
    & 0.59 & 3,170 & 2,796
    & 0.56 & 3,271 & 2,805 \\

    & Gemma-3-12b-it
    & 0.59 & 3,387 & 2,796
    & 0.58 & 3,474 & 2,805 \\
    \bottomrule
  \end{tabular}
\end{adjustbox}
\end{table*}

\subsection{RQ3: What is the impact of few-shot instances ordering on LLM performance?}

\underline{\textit{Approach.}}
To assess the impact of few-shot example ordering, we conduct a second experiment building on the results of the few-shot selection study. For each few-shot size \( k \), we first identify a prompt configuration \( \boldsymbol{c}_k^* \) from the set of \( R \) randomly sampled configurations \( \mathcal{C}_k = \left\{ \boldsymbol{c}_k^{(1)}, \dots, \boldsymbol{c}_k^{(R)} \right\} \).

We then generate \( P \) permutations of this configuration, denoted as:
\begin{equation}
\boldsymbol{c}_k^{(i)} = \pi_i(\boldsymbol{c}_k^*), \quad i = 1, \dots, P
\label{eq:permutations}
\end{equation}

\noindent where \( \pi_i \) is the \( i \)-th permutation operator. Each permutation results in a new prompt \( \mathcal{P}_{\boldsymbol{c}_k^{(i)}} \), formed by reordering the same few-shot examples from \( \boldsymbol{c}_k^* \).

\revchanges{We consider three ordering strategies: (i) random ordering, where the examples in the selected configuration \( \boldsymbol{c}_k^* \) (from the random selection experiment) for each \( k \) and each repository, for all models, are randomly shuffled \( P = 30 \) times for $k > 4$. In this case, the 30 sampled permutations are used to assess the impact of ordering on performance rather than exhaustively enumerate the full permutation space. For \( k \leq 4\), exhaustively evaluate all possible permutations ($k!$)}, (ii) label-grouped ordering, where examples are grouped by label and ordered according to all permutations of the label set {Bug, Feature, Question}, resulting in \( P = 6 \) orders, and (iii) length-based ordering, where examples are sorted by prompt tokens from shortest to longest and then from longest to shortest, yielding \( P = 2 \) orders. %
These permutations preserve the content of the few-shot examples while altering their order. Each permuted prompt is then evaluated to measure the performance variability due to ordering alone.

\underline{\textit{Results.}}

\textbf{Finding \#3.1: Reordering the same few-shot examples can lead to substantial performance variation, even when both the examples and their number are fixed, with relative improvements reaching up to 99.35\% for OpenCV on Mistral-7B.} %

Table~\ref{tab:f1-range-order-shuffles-k8} reports the Macro-F1 variability across 30 random permutations of the same few-shot set for a fixed few-shot size of $k = 8$. We observe that simply reordering identical examples can result in large differences in performance.
Across models, Llama-3.1-8B and Mistral-7B exhibit the highest sensitivity to ordering, with relative improvements ranging from 10\% to 78\% for Llama-3.1-8B and from 22\% to 99\% for Mistral-7B. \revchanges{The improvement for OpenCV on Mistral-7B, ranges from a Macro-F1 of 0.32 (95\% CI [0.25, 0.38]) to 0.63 (95\% CI [0.54, 0.72]), corresponding to an absolute gain of 0.31 (95\% CI [0.23, 0.40]).} Other models, such as Gemma-3-12B and Qwen2.5-7B, also show notable variability, with improvements ranging from 13\% to 37\% and from 13\% to 58\%, respectively.
These results show that few-shot ordering is a critical factor influencing LLM performance. Even when controlling for both the number and the selection of examples, ordering alone can lead to substantial performance differences.

\begin{table*}[t!]
    \centering
    \fontsize{8}{9}\selectfont
  \tabcolsep=0.1cm
    \caption{\revchanges{Macro-F1 variation across order permutations for few-shot count $k=8$. For each repository-model configuration, values correspond to the fixed demonstration set with the largest observed ordering range over the original ordering and 30 shuffled orders. denotes the absolute difference between the maximum and minimum observed Macro-F1, while Rel. (\%) denotes this difference relative to the minimum Macro-F1. Values in brackets report 95\% bootstrap confidence intervals.}}
    \label{tab:f1-range-order-shuffles-k8}
        \begin{adjustbox}{max width=\linewidth}
\begin{tabular}{llccrrcr}
            \toprule
            \textbf{Repository} & \textbf{Model} & \textbf{\revchanges{Min F1 [95\% CI]}} & \textbf{\revchanges{Max F1 [95\% CI]}} & \textbf{Mean F1} & \textbf{Median F1} & \textbf{\revchanges{$\Delta$F1 [95\% CI]}} & \textbf{Rel. (\%)} \\
            \midrule
        \multirow{4}{*}{React} & Llama-3.1-8B-Instruct & 0.61 [0.47, 0.74] & 0.79 [0.65, 0.89] & 0.75 & 0.75 & 0.18 [0.07, 0.28] & 29.35\% \\
         & Mistral-7B-Instruct-v0.3 & 0.53 [0.40, 0.65] & 0.65 [0.51, 0.78] & 0.58 & 0.58 & 0.12 [0.02, 0.23] & 22.38\% \\
         & Qwen2.5-7B-Instruct & 0.59 [0.45, 0.73] & 0.72 [0.59, 0.85] & 0.66 & 0.66 & 0.13 [0.05, 0.22] & 21.98\% \\
         & Gemma-3-12b-it & 0.66 [0.51, 0.79] & 0.79 [0.65, 0.91] & 0.72 & 0.72 & 0.14 [0.05, 0.23] & 20.90\% \\
        \midrule
        \multirow{4}{*}{Bitcoin} & Llama-3.1-8B-Instruct & 0.74 [0.63, 0.83] & 0.81 [0.72, 0.89] & 0.78 & 0.78 & 0.08 [-0.01, 0.17] & 10.40\% \\
         & Mistral-7B-Instruct-v0.3 & 0.56 [0.46, 0.66] & 0.69 [0.59, 0.79] & 0.63 & 0.63 & 0.13 [0.07, 0.22] & 23.55\% \\
         & Qwen2.5-7B-Instruct & 0.73 [0.64, 0.81] & 0.83 [0.75, 0.91] & 0.77 & 0.76 & 0.10 [0.04, 0.16] & 13.41\% \\
         & Gemma-3-12b-it & 0.72 [0.62, 0.82] & 0.81 [0.71, 0.90] & 0.75 & 0.75 & 0.09 [0.03, 0.16] & 12.71\% \\
        \midrule
        \multirow{4}{*}{OpenCV} & Llama-3.1-8B-Instruct & 0.38 [0.33, 0.45] & 0.69 [0.62, 0.76] & 0.56 & 0.59 & 0.30 [0.23, 0.38] & 78.78\% \\
         & Mistral-7B-Instruct-v0.3 & 0.32 [0.25, 0.38] & 0.63 [0.54, 0.72] & 0.44 & 0.42 & 0.31 [0.23, 0.40] & 99.35\% \\
         & Qwen2.5-7B-Instruct & 0.44 [0.39, 0.50] & 0.70 [0.63, 0.76] & 0.57 & 0.57 & 0.26 [0.18, 0.33] & 57.90\% \\
         & Gemma-3-12b-it & 0.53 [0.46, 0.60] & 0.72 [0.65, 0.78] & 0.66 & 0.67 & 0.19 [0.12, 0.26] & 36.09\% \\
        \midrule
        \multirow{4}{*}{TensorFlow} & Llama-3.1-8B-Instruct & 0.52 [0.45, 0.59] & 0.63 [0.55, 0.70] & 0.57 & 0.57 & 0.11 [0.04, 0.17] & 20.37\% \\
         & Mistral-7B-Instruct-v0.3 & 0.43 [0.37, 0.49] & 0.58 [0.51, 0.65] & 0.52 & 0.53 & 0.15 [0.08, 0.23] & 35.45\% \\
         & Qwen2.5-7B-Instruct & 0.61 [0.53, 0.68] & 0.72 [0.64, 0.78] & 0.66 & 0.67 & 0.11 [0.04, 0.17] & 17.29\% \\
         & Gemma-3-12b-it & 0.54 [0.45, 0.62] & 0.67 [0.59, 0.75] & 0.64 & 0.64 & 0.13 [0.06, 0.20] & 24.44\% \\
        \midrule
         \multirow{4}{*}{VS Code} & Llama-3.1-8B-Instruct & 0.37 [0.34, 0.40] & 0.52 [0.48, 0.57] & 0.45 & 0.45 & 0.16 [0.12, 0.20] & 43.42\% \\
         & Mistral-7B-Instruct-v0.3 & 0.28 [0.25, 0.30] & 0.40 [0.36, 0.44] & 0.33 & 0.34 & 0.12 [0.09, 0.15] & 43.65\% \\
         & Qwen2.5-7B-Instruct & 0.39 [0.36, 0.42] & 0.47 [0.43, 0.51] & 0.43 & 0.43 & 0.08 [0.06, 0.11] & 21.02\% \\
         & Gemma-3-12b-it & 0.41 [0.37, 0.45] & 0.57 [0.52, 0.62] & 0.48 & 0.47 & 0.15 [0.11, 0.20] & 37.28\% \\
            \bottomrule
        \end{tabular}
\end{adjustbox}
\end{table*}

\textbf{Finding \#3.2: Random permutations of few-shot examples outperform targeted ordering strategies on average in most configurations.}
To quantify the effectiveness of ordering strategies, we compared the average performance of random permutation and the best-performing targeted ordering strategy for each configuration. A configuration is defined by a repository, a model, and a few-shot size k. From the results of our evaluations, we selected (i) the mean Macro-F1 obtained among all random permutations, and (ii) the mean Macro-F1 obtained among the targeted orderings, and computed the performance difference between the two. Across the 5 repositories, 4 models, and 8 prompt sizes, this resulted in 160 comparable configurations. Table \ref{tab:ordering_comparison} summarizes the results of this comparison. We observe that random permutations achieve higher mean Macro-F1 scores in 127 of the 160 configurations (79.4\%), while targeted ordering strategies outperform random permutations in 33 configurations (20.6\%), with no ties.

These findings indicate that practitioners should not rely on a single ordering of few-shot examples. Evaluating multiple permutations can significantly improve performance. For sensitive models such as Llama and Mistral, simple strategies such as random shuffling with validation-based selection are effective. When computational resources are limited, optimizing ordering may be more beneficial than increasing the number of examples. For stable deployment, selecting consistently performing orderings can reduce variance.

\begin{table}[t!]
\centering
\caption{Comparison between the best random permutation and the best targeted ordering strategy across all configurations.}
\label{tab:ordering_comparison}
\footnotesize
\renewcommand{\arraystretch}{1.2}
\setlength{\tabcolsep}{2pt}
\begin{adjustbox}{max width=\linewidth}
\begin{tabular}{lll}
\hline
\textbf{Ordering strategy results} & \textbf{\# Configurations} & \textbf{Percentage} \\ \hline
\textbf{Random better} & \textbf{127} & \textbf{79.4\%} \\
Targeted better & 33 & 20.6\% \\
Tie & 0 & 0.0\% \\
\hline
Total & 160 & 100\% \\
\hline
\end{tabular}
\end{adjustbox}
\end{table}

\section{Discussion and Implications}
\label{sec:discussion}
We discuss how our findings can guide AI and SE practitioners, tool builders, and researchers in constructing prompts for performance while also balancing inference costs.

\subsection{For AI and SE Practitioners}
\textbf{More few-shot examples do not always lead to better LLM performance.} In GitHub issue classification, adding more few-shot examples to the prompt can sometimes improve performance, but not consistently. In RQ1, the performance varies widely across few-shot numbers and projects. At the same time, larger prompts greatly increased inference costs. We observed that beyond 8-12 few-shots, the performance gains stagnates quickly, while prompt inference costs increased significantly.

\faHandORight \, \textbf{Practical takeaway:} Practitioners should therefore treat the number of few-shots as a cost-performance trade-off rather than assuming that adding more few-shots to the LLM, guarantee better performance. Well-curated few-shot prompt configuration can often achieve similar performance at a much lower inference cost. %

\textbf{Selecting the right few-shot examples is as important as how many examples are included.}
In RQ2, our results show that classification performance varies substantially depending on which GitHub issues are included as few-shot examples, even when the number of examples is held constant. \revchanges{Our comparison of random, similarity-based and diversity-based selection further shows that informed selection strategies do not consistently outperform typical random selections.} In addition, different prompts that achieved a similar performance often differ significantly in terms of token usage, leading to large inference cost differences. This suggests that some few-shots provide better trade-offs between performance and inference cost than others.

\faHandORight \, \textbf{Practical takeaway:} For practitioners, this means that few-shot prompt construction should involve deliberate curation or systematic selection strategies, rather than relying on ad-hoc or arbitrary choices. \revchanges{Comparing multiple candidate few-shot examples can help identify configurations that offer more favorable performance-cost trade-offs.}

\textbf{The order of few-shot examples can unintentionally bias performance.} In RQ3, the results showed that the order in which the few-shot examples are presented is an important design factor for few-shot prompts. Even when the same few-shot examples are used, changing their order lead to a important variability in the LLM performance.

\faHandORight \, \textbf{Practical takeaway:} Practitioners should therefore evaluate multiple permutations of the same few-shot set. In practice, selecting orderings that yield both high and stable performance is preferable, especially in deployment settings where stability and robustness of systems is crucial.

\subsection{For Tool Builders}
\textbf{Tool support for prompt evaluation and management.}
The high impact of few-shot number, selection and order, suggests the need for tool support to evaluate prompt configurations systematically. Tool builders could develop prompt evaluation tools that \revchanges{allow practitioners to explore different few-shot counts, compare different selection strategies and quantify the impact of different orderings. Such tools could provide comparative views of performance and token cost across configurations, helping prompt designers identify configurations that offer better performance-cost trade-offs for a given LLM and project.}%

\textbf{Automate the exploration of few-shot configurations.}
From the results of the study, we observe a high variability in terms of performance, as well as large inference cost differences across prompt configurations. Automating this process can effectively reduce manual experimentation. Future prompt management tools, could include automated sampling, re-ordering and testing multiple few-shot sets. This could help practitioners quickly identify performant and cost-effective configurations more efficiently.
\subsection{For Researchers}

\textbf{Need for few-shot prompting adaptive approaches.} The results of our study show that manual or random selection and ordering of few-shots for GitHub issue labeling is an unreliable approach to obtain high-performing and cost-effective configurations. This indicates a need for researchers to explore prompting approaches that automatically adapt to the task and data. This could include approaches that automatically adapts the number of few-shot, the specific instances to be selected as well as the order in which they appear in the prompt to balance both performance and inference cost.

\revchanges{\textbf{Understanding the factors contributing to few-shot effectiveness.} While our study quantifies the effects of few-shot selection and ordering, it does not establish which features of few-shot examples explain the observed performance differences. Further research could investigate how label diversity, lexical and semantic coverage influence the effectiveness of few-shot configurations, as well as how these factors interact with ordering.}

\textbf{Generalize findings across SE tasks.}
While our study focuses on GitHub issue labeling, similar patterns and results may appear in other SE tasks. Researchers can replicate this study to different SE tasks. This will help identify more trends and determine whether some patterns can be generalizable across tasks or if they are task-specific.

\section{Threats to Validity}
\label{sec:threats-to-validity}
\textbf{Internal Threats to Validity.}
A potential threat arises from the random sampling of few-shot examples used to construct prompt configurations. Although we mitigate sampling bias by repeating the selection process 20 times per repository, different random seeds may still lead to slight variations in the results. Another threat stems from the stochastic nature of LLMs. While these models are inherently non-deterministic, we reduce this effect by fixing the temperature to 0.0 across all experiments to ensure deterministic outputs. Finally, token cost measurements depend on the underlying tokenizer, and the evaluated models use different native tokenizers and vocabulary sizes. Token counts are reported using each model's native tokenizer, which reflects the true prompt length, effective context usage, and operational cost experienced during inference under realistic deployment conditions. However, since each model uses a different tokenizer and vocabulary size, native token counts are not directly comparable across models. To address this, we additionally report token counts using the shared cl100k\_base reference tokenizer where cross-model comparisons are made, providing a model-agnostic measurement that is not influenced by vocabulary size differences. The key findings reported in this paper are consistent under both native and cl100k-normalized token counts, confirming that the results are not an artifact of tokenizer choice.

\textbf{Construct Threats to Validity.}
We operationalize performance using Macro-F1 and inference cost using token count. Although these metrics are widely used in prior LLM evaluations \cite{chang2024survey, hou2024large}, they provide only a partial view of model effectiveness. Specifically, they do not account for latency constraints, qualitative aspects of responses (e.g., clarity, completeness, and correctness beyond label prediction), or user-perceived utility. Consequently, our analysis emphasizes performance–cost trade-offs, but does not capture all factors that may influence the practical adoption of LLM-based systems.

Another construct threat relates to the relationship between few-shot count and token usage. Although LLMs support large context windows, their effective usable context may be smaller in practice. In our setting, few-shot examples vary significantly in length across repositories. For example, 8 examples from VS Code may result in substantially more tokens than 8 examples from React. Consequently, the diminishing returns observed beyond 8–12 examples may not be solely attributable to the number of examples, but also to increased token usage and potential proximity to the model’s effective context limit.

\textbf{External Threats to Validity.}
Our study considers five open-source repositories, which, despite covering different domains and sizes, may not fully represent the diversity of GitHub projects. To mitigate this threat, we selected widely used, actively maintained repositories that have also been used in prior studies \cite{colavito2022issue, aracena2024applying, colavito2025bench}. Nonetheless, future work should validate our findings on a broader set of projects and additional software engineering tasks. In addition, this study evaluates \revchanges{instruction-tuned, open-weight small} LMs rather than large models or more recent reasoning models that rely on extended inference-time reasoning. As reasoning models may exhibit different sensitivities to prompt engineering strategies, the findings may not fully generalize to such models. However, the use of instruction-tuned models aligns with the objective of isolating the effects of few-shot prompt construction, including example number, selection, and ordering, without introducing additional confounding factors related to internal reasoning mechanisms. \revchanges{Therefore, our findings should be interpreted within the evaluated model range and may not directly generalize to newer or larger models.}

\section{Related Works}
\label{sec:related-works}

\textbf{GitHub Issue Labeling}
Several works have been focused on automating GitHub issue labeling with approaches varying from traditional machine learning, to using Large Language Models (LLMs) capabilities to assign labels to issue reports.

Early research primarily focused on traditional machine learning approaches, where models relied on features extracted from issue content and its metadata. \cite{kallis2019ticket} introduced Ticket Tagger where they applied fastText embeddings to automate GitHub issue labeling, achieving strong performance but struggling with semantic ambiguity for question and enhancement labels. To improve adaptability across projects, \cite{wang2022personalizing} proposed PLPI, a framework using word embeddings and clustering to identify synonymous labels and provide personalized recommendations. Similarly, \cite{xie2021mula} developed MULA, a just-in-time multi-labeling system based on fastText, which enhanced efficiency and alignment with developer-assigned labels. Collectively, these works established the foundation for automated labeling but remained limited by their lack of contextual understanding.

As research in automated issue labeling evolved, deep learning, contextual embedding, and transformer-based architectures emerged to capture semantic relationships and context beyond surface-level textual features. \cite{siddiq2022bert} employed a BERT-based model to classify GitHub issues into bugs, questions, and enhancements, achieving an average F1-score of 0.86 and outperforming traditional fastText baselines. Similarly, \cite{colavito2022issue} fine-tuned BERT-based models \cite{devlin2018bert} and achieved the best performance (F1 = 0.86) with RoBERTa \cite{liu2019roberta}, noting misclassifications caused by label imbalance and semantic overlap.

With the emergence of LLMs, recent studies have begun exploring their potential to perform software engineering tasks such as issue labeling without extensive task-specific training. \cite{aracena2024applying} applied a few-shot fine-tuned LLM to automate issue classification, achieving a high precision of 93.2\%, recall of 95\%, and F1-score of 89.3\% while reducing dependence on large labeled datasets. Similarly, \cite{colavito2024leveraging} investigated decoder-only GPT-like models for zero-shot issue labeling, demonstrating their ability to accurately classify issue reports without supervised fine-tuning. Collectively, these works reveal a paradigm shift toward data-efficient and generalizable LLM-based solutions for automated issue management in software engineering.

\textbf{Few-Shot Example Selection and Ordering}
In-Context Learning (ICL), enables LLMs to perform and learn a new task from a few input-output examples provided in their prompts \cite{brown2020language}. Several studies have been investigating the impact of few-shot example selection, number and order on the LLMs' performance. \cite{kumar2021reordering, zhao2021calibrate, lu2021fantastically} demonstrated that variations in example ordering or format can cause large performance fluctuations and proposed techniques such as entropy-based probing and contextual calibration to mitigate instability. Building upon these insights, subsequent work focused on example selection: retrieval, and skill-based methods such as KATE \cite{liu2021makes} and SKILL-KNN \cite{an2023skill} improved few-shot learning by selecting semantically relevant or task-specific examples without fine-tuning. More recent approaches emphasized informativeness and diversity, with \cite{ye2022complementary} introducing complementary explanation selection and \cite{li2023finding} proposing LENS, a filter-then-search framework that identifies informative and diverse example permutations to enhance few-shot performance. Some studies proposed data-driven and adaptive methods to improve selection and ordering, including LM-guided retrieval \cite{rubin2021learning}, data-independent order optimization \cite{guo2024makes} and reinforcement learning-based retrieval \cite{scarlatos2023reticl}.

Other studies focused on understanding how few-shot example selection and ordering influence the effectiveness of ICL. \cite{min2022rethinking}, investigated which aspects of few-shot examples contribute the most to the effectiveness of ICL and revealed that LLMs rely on the input distribution, label space, and prompt format rather than ground-truth inputs. Another similar study \cite{yoshida2024impact}, examined the impact of few-shot example selection and order for automated essay scoring and revealed that LLMs showed significant sensitivity to these factors with majority label and recency bias.

Studies now are shifting to automating multiple aspects of prompt design, including prompt instructions and the few-shot examples. Recent advances in automated prompt optimization, introduced tools such as DSPy \cite{khattab2024dspy}, which is a powerful declarative framework developed at Stanford that compiles modules into optimized prompts. This tool enables for modular, structured and self-improving prompt optimization by automatically refining prompts to meet the task objectives. In particular, DSPy provides optimizers such as LabeledFewShot, BootstrapFewShot, BootstrapFewShotWithRandomSearch, and KNNFewShot, which support automated few-shot selection. However, these optimizers still require practitioners to manually specify important search parameters, such as the number or maximum number of demonstrations to include in the prompt. The optimizer then searches for few-shot configurations within those user-defined boundaries rather than independently determining the optimal number of few-shot examples. %
Most importantly, while the optimizers aim to maximize task performance, they do not explicitly optimize for the deployed prompt token cost or systematically characterize the trade-offs between prompt size, few-shot configuration, and downstream performance. As a result, the independent effects of few-shot number, selection, ordering, and deployed prompt cost remain insufficiently understood, particularly for software engineering classification tasks.

Most of the studies on few-shot selection and ordering were conducted on NLP tasks, but few-shot prompting has been increasingly adopted to support SE tasks, such as code synthesis \cite{xu2024does}, code summarization \cite{ahmed2022few}, as well as test assertion generation and program repair \cite{nashid2023retrieval}.

Although prior studies have been mostly focused on NLP tasks, and proposed automated approaches for selecting and ordering few-shot examples, the impact of the number, the selected instances and their order on LLMs' performance and cost, applied for SE tasks, has not been yet explored and is still an open research question. \revchanges{In particular, the magnitude and variability of these effects, as well as the associated performance-cost trade-offs, remain limited for GitHub issue classification. Building on prior work, this study provides a systematic empirical characterization of the impact of few-shot number, selection and order on LLMs's performance and cost applied to GitHub issue labeling.} %

\section{Conclusion}
\label{sec:conclusion}

This study investigates how the number, selection, and ordering of few-shot examples affect the performance and inference cost of LLMs for GitHub issue classification. We conduct an empirical evaluation on five OSS projects, systematically varying prompt configurations across different few-shot sizes, random selections, and orderings. Our results show that increasing the number of few-shot examples improves performance only up to a point, with gains saturating around 8–12 examples, while inference cost continues to grow. We further find that few-shot example selection is a dominant factor, significantly affecting both performance and token usage even when the number of examples is fixed. In addition, reordering the same set of examples can lead to substantial performance variation, highlighting the presence of ordering bias in LLMs.
Overall, our findings show that few-shot prompting is highly sensitive to design choices, and that careful configuration is necessary to achieve a favorable performance–cost trade-off.

\faHandORight \, \textbf{Practical takeaway:} Practitioners should prioritize selecting and ordering high-quality few-shot examples over simply increasing their number, as this can yield substantial performance gains while reducing inference cost.

Future work could explore automated methods for optimizing few-shot prompt configurations, to help practitioners efficiently identify high-performing and cost-effective prompts for LLM-based tasks. More broadly, as LLM-based agents increasingly automate software engineering workflows, understanding the relationship between prompt design, model capability, and inference cost remains relevant for any setting where LLMs are invoked.

\appendix
\section{\revchanges{Robustness Analysis of Inference Variability}}
\label{app:inference-variability}

\underline{\textit{Motivation.}}
LLMs are non-deterministic and can exhibit run-to-run randomness in their outputs even when the same prompt and inference configuration are kept unchanged. This non-determinism represents an important concern for the reproducibility and the reliability of studies involving LLMs~\cite{baltes2025guidelines}. Recent studies ~\cite{klishevich2025measuring, ouyang2025empirical} show that even setting the temperature to 0.0 does not guarantee deterministic outputs from LLMs.

In our experiment, we set the temperature to 0.0 to minimize this variation and keep the inference configuration fixed across all evaluations. However, this does not guarantee exact same output for the used prompts and this variability can impact the measured Macro-F1 scores and how we interpret the differences observed across prompt configurations. We therefore conduct a robustness analysis to quantify the extent of inference variability under our experimental setup and assess the stability of the performance reported in our results.

\underline{\textit{Approach.}}
To investigate the variability between runs of the same prompt, we repeat the evaluation of a fixed set of selected prompts while keeping the instructions, models, inference parameters and setup unchanged. For each repository, model, and value of $k$, we identify the prompt with a Macro-F1 score closest to the median Macro-F1 across the evaluated prompts. We then evaluate this selected prompt 10 additional times. For each selected prompt, we compare the Macro-F1 scores obtained across the 10 repeated evaluations. Since one prompt is selected for each of the 12 few-shot counts $k$, each repository-model pair contains 12 selected prompt configurations. We report the following metrics:

\begin{enumerate}
\item \textbf{Median Repeat SD} (see Equation \ref{eq:median-repeat-sd}), which measures the typical run-to-run variability across the selected prompt configurations. For each selected prompt, we first compute the standard deviation of Macro-F1 across the 10 repeated evaluations. We then report the median of these standard deviations across the 12 values of $k$.

\begin{equation}
\text{Median Repeat SD} =
\text{median}(SD_1, SD_2, \ldots, SD_{12})
\label{eq:median-repeat-sd}
\end{equation}

\item \textbf{Maximum Repeat Range} (see Equation \ref{eq:max-repeat-range}), which measures the largest observed variation in Macro-F1 across the 10 repeated evaluations of any selected prompt. For each selected prompt, we first compute the difference between the highest and lowest Macro-F1 obtained across its 10 repeated evaluations (see Equation \ref{eq:repeat-range}):

\begin{equation}
R_k =
F1_{\max} - F1_{\min}
\label{eq:repeat-range}
\end{equation}

We then report the maximum repeat range across the 12 values of $k$:

\begin{equation}
\text{Maximum Repeat Range} =
\max(R_1, R_2, \ldots, R_{12})
\label{eq:max-repeat-range}
\end{equation}

\item \textbf{Zero-Variance Rate} (see Equation~\ref{eq:zero-variance-rate}), which measures the percentage of selected prompt configurations whose Macro-F1 remains unchanged across all 10 repeated evaluations.

\begin{equation}
\begin{aligned}&\text{Zero-Variance (\%)} = \\ &\quad
\frac{N_{\text{zero-variance configurations}}}
{N_{\text{configurations}}}
\times 100\end{aligned}
\label{eq:zero-variance-rate}
\end{equation}

\item \textbf{Exact Reproduction Rate} (see Equation~\ref{eq:exact-reproduction-rate}), which measures the percentage of repeated evaluations whose Macro-F1 exactly reproduces the Macro-F1 obtained in the original experiment for the corresponding prompt configuration.

\begin{equation}
\begin{aligned}&\text{Exact Reproduction (\%)} = \\ &\quad
\frac{N_{\text{exact Macro-F1 reproductions}}}
{N_{\text{repeated evaluations}}}
\times 100\end{aligned}
\label{eq:exact-reproduction-rate}
\end{equation}

\end{enumerate}

\underline{\textit{Results.}}

Table~\ref{tab:inference-variability} shows the run-to-run Macro-F1 variability across the repeated evaluations at temperature 0. Overall, the observed variability is small across repository-model pairs. The median repeat standard deviation ranges from 0 to 0.0061, indicating that repeated evaluations of the same prompt generally produce very similar Macro-F1 scores. The maximum repeat range also remains below 0.035 for 19 of the 20 repository-model pairs. The only larger variation is observed for Llama-3.1-8B on React, with a maximum repeat range of 0.0691.

The Zero-Variance Rate and Exact Original-F1 Reproduction Rate show that the frequency of obtaining exactly the same Macro-F1 differs across repository-model pairs. However, low exact reproduction does not necessarily correspond to large performance variation. For instance, in VS Code, we observe that Exact Original-F1 Reproduction rates are low across all models, while the median repeat standard deviation remains between 0.0014 and 0.0022 and the maximum repeat range remains between 0.0097 and 0.0164. Therefore, even when the exact originally reported Macro-F1 is not reproduced, the resulting differences remain small.

Overall, the magnitude of the observed run-to-run variability is limited compared with the performance differences investigated in the main RQs. These results indicate that inference variability at temperature 0 does not impact the differences in performance and findings reported in the main study.

\begin{table*}[t!]
    \centering
    \fontsize{8}{9}\selectfont
    \tabcolsep=0.12cm
    \caption{Run-to-run Macro-F1 variability across repeated evaluations at temperature $=0$. For each repository-model pair, the values summarize one selected median-performing prompt for each of the 12 few-shot counts $k$, with each prompt evaluated 10 additional times under the same inference setup.}
    \label{tab:inference-variability}
    \begin{adjustbox}{max width=\linewidth}
\begin{tabular}{llrrrr}
        \toprule
        \textbf{Repository} &
        \textbf{Model} &
        \textbf{Median Repeat SD} &
        \textbf{Max Repeat Range} &
        \textbf{Zero-Var.} &
        \textbf{Exact Orig.-F1 Repr.} \\
        \midrule
\multirow{4}{*}{React} & Llama-3.1-8B-Instruct & 0.0059 & 0.0691 & 41.67\% & 77.50\% \\
 & Mistral-7B-Instruct-v0.3 & 0.0002 & 0.0303 & 50.00\% & 53.33\% \\
 & Qwen2.5-7B-Instruct & 0.0000 & 0.0226 & 66.67\% & 90.83\% \\
 & Gemma-3-12b-it & 0.0000 & 0.0342 & 66.67\% & 66.67\% \\
\midrule
\multirow{4}{*}{Bitcoin} & Llama-3.1-8B-Instruct & 0.0000 & 0.0200 & 66.67\% & 70.83\% \\
 & Mistral-7B-Instruct-v0.3 & 0.0019 & 0.0291 & 33.33\% & 37.50\% \\
 & Qwen2.5-7B-Instruct & 0.0012 & 0.0143 & 50.00\% & 41.67\% \\
 & Gemma-3-12b-it & 0.0000 & 0.0167 & 83.33\% & 89.17\% \\
\midrule
\multirow{4}{*}{OpenCV} & Llama-3.1-8B-Instruct & 0.0061 & 0.0232 & 25.00\% & 40.00\% \\
 & Mistral-7B-Instruct-v0.3 & 0.0031 & 0.0171 & 16.67\% & 15.00\% \\
 & Qwen2.5-7B-Instruct & 0.0017 & 0.0098 & 33.33\% & 60.00\% \\
 & Gemma-3-12b-it & 0.0024 & 0.0347 & 16.67\% & 60.83\% \\
\midrule
\multirow{4}{*}{TensorFlow} & Llama-3.1-8B-Instruct & 0.0044 & 0.0192 & 33.33\% & 37.50\% \\
 & Mistral-7B-Instruct-v0.3 & 0.0030 & 0.0252 & 16.67\% & 31.67\% \\
 & Qwen2.5-7B-Instruct & 0.0029 & 0.0159 & 16.67\% & 29.17\% \\
 & Gemma-3-12b-it & 0.0028 & 0.0240 & 8.33\% & 48.33\% \\
\midrule
\multirow{4}{*}{VS Code} & Llama-3.1-8B-Instruct & 0.0021 & 0.0112 & 0.00\% & 2.50\% \\
 & Mistral-7B-Instruct-v0.3 & 0.0018 & 0.0118 & 0.00\% & 2.50\% \\
 & Qwen2.5-7B-Instruct & 0.0014 & 0.0097 & 0.00\% & 7.50\% \\
 & Gemma-3-12b-it & 0.0022 & 0.0164 & 0.00\% & 10.83\% \\
        \bottomrule
    \end{tabular}
\end{adjustbox}
\end{table*}

\section*{Acknowledgment}
This work is supported by the Natural Sciences and Engineering Research Council of Canada (NSERC).

\bibliographystyle{elsarticle-num-names}
\bibliography{sample-base}

\end{document}